\documentclass[12pt, a4paper]{article}
\usepackage{authblk}
\usepackage{hyperref}
\usepackage{ulem}
\usepackage{soul}
\usepackage{longtable}
\usepackage{setspace}
\usepackage{booktabs}
\usepackage{tabularray}
\usepackage{siunitx}
\usepackage{booktabs}
\UseTblrLibrary{siunitx}
\usepackage{bbm}
\usepackage{float}

\usepackage[justification=justified]{caption}
\usepackage[mathlines]{lineno}

\usepackage[utf8]{inputenc}
\usepackage[ngerman, english]{babel} 
\usepackage{eurosym} 
\usepackage{amsmath}
\usepackage{tabularx} 
\usepackage{threeparttable} 
\usepackage{multirow} 
\usepackage{booktabs} 
\usepackage{pdflscape}
\usepackage{lscape} 
\usepackage{longtable}
\usepackage{dcolumn}
\usepackage[rounding]{rccol} 
\usepackage{morefloats} 
\usepackage{array}
\usepackage{fltpoint}[2004/11/12]
\usepackage{dcolumn}
\usepackage{rccol}
\usepackage{numprint}
\usepackage{listings}
\usepackage{csquotes}
\usepackage{lscape}
\usepackage{longtable} 
\usepackage[T1]{fontenc}
\usepackage{adjustbox}
\usepackage{numprint}

\usepackage[font=small]{caption}
\usepackage{subcaption}
\usepackage{dsfont}

\usepackage{listings} 
\usepackage[authoryear]{natbib}

\usepackage{amsthm}
\usepackage{amsmath}
\usepackage{amsbsy}
\usepackage{amssymb}
\usepackage{comment} 

\usepackage[left=2.5cm, top=2.5cm, bottom=2.5cm, right=2.5cm]{geometry} 
\usepackage{setspace} 
\usepackage{tocloft} 
\usepackage[section]{placeins} %
\usepackage{hyperref}
\usepackage{yhmath}
\usepackage{rotating}
\usepackage{graphicx}
\usepackage{xcolor}

\usepackage{mathtools}

\usepackage{tabularx}
\usepackage{tikz}
\usetikzlibrary{arrows}

\usetikzlibrary{decorations,arrows}
\usetikzlibrary{decorations.pathmorphing}
\usepgflibrary{decorations.pathreplacing} 
\usetikzlibrary{decorations.fractals}
\usetikzlibrary{decorations.footprints}
\usetikzlibrary{decorations.shapes}
\usetikzlibrary{decorations.text}
\usetikzlibrary{decorations.pathmorphing}
\usetikzlibrary{patterns}
\usepackage{epsfig}
 \usepackage{pst-grad} 
 \usepackage{pst-plot} 

\usepackage[font=small, labelfont=bf, justification=centering, singlelinecheck=false]{caption}

\renewcommand\appendix{\par%
\setcounter{section}{0}%
\setcounter{figure}{0}%
\setcounter{table}{0}%
\counterwithin*{figure}{section}%
\counterwithin*{table}{section}%
\renewcommand\thesection{\Alph{section}}%
\renewcommand\thetable{\Alph{section}.\arabic{table}}%
\renewcommand\thefigure{\Alph{section}.\arabic{figure}}} %

\newcolumntype{M}{>{\centering\arraybackslash}m{1cm}}

\makeatletter
\def\blfootnote{\xdef\@thefnmark{}\@footnotetext} 
\makeatother

\begin{document}
\defcitealias{SVR2006}{SVR (2006)}
\addtocontents{toc}{\protect\thispagestyle{empty}}

\graphicspath{{./Figures/}}

\title{Measuring Disruptive Innovation with Semantic Links}

\author{
Christian Rutzer$^{1\ast}$, Vlad Voicu$^{1}$, Dragan Filimonovic$^{1}$ \\
$^{1}$Faculty of Business and Economics, University of Basel, Peter Merian-Weg 6, 4002 Basel, Switzerland \\
$^{\ast}$Corresponding author: \href{mailto:christian.rutzer@unibas.ch}{christian.rutzer@unibas.ch}
}

\date{December 22, 2026}

\maketitle

\begin{abstract}
\noindent
Influential studies find that small and co-located research teams produce more disruptive inventions. This evidence rests on the Consolidation--Disruption (CD) index, which is calculated from citations. Citations, however, also reflect practices unrelated to the invention, and these practices can bias the index. For example, we find that patents have a lower citation-based CD when their examiner tends to add more citations, even though applications are assigned to examiners nearly at random. To avoid such distortions, we propose semantic CD, which replaces citation links with links based on textual similarity between patents. As economic theory predicts for disruptive inventions, semantic CD is higher for more valuable patents and for patents of new firms, whereas citation-based CD is lower. Under semantic CD, the previously reported advantage of small teams reverses and the advantage of co-location disappears. Moreover, after inventors move to the United States, semantic CD rates their patents as more disruptive than before, whereas citation-based CD rates them as less disruptive. Citation practices help explain all these results. In each comparison, the group that citation-based CD rates as less disruptive has longer reference lists, and crucially, the additional references are often technologically distant from the citing patent. This indicates that the lower citation-based CD of these groups partly reflects how they cite rather than what they invent. Overall, semantic CD provides a more reliable measure of disruption, and our results caution against favoring small or co-located teams on the basis of citation-based evidence.

\end{abstract}


\newpage

\clearpage

\section{Introduction}\label{sec:intro}

How does the organization of R\&D affect whether firms produce disruptive innovations? Influential studies find that smaller \citep{wu2019} and co-located teams \citep{frey2023} produce more disruptive patents. This evidence rests on the Consolidation--Disruption (CD) index of \citet{funk2017}, which is widely used to measure disruptive innovation in patents and scientific publications \citep{park2023}. The index treats a patent as more disruptive if it redirects technological development, that is, if later work builds on it without also building on its predecessors. Crucially, standard implementations infer these relationships from citations.

However, calculating the CD index from citations assumes that they adequately capture technological relationships between earlier and later work. For patents, this assumption may not hold, since factors such as applicant strategy, examiner searches, legal requirements, and geographical location influence which inventions are cited \citep{jaffe1993,alcacer2006,bacchiocchi2010,kuhn2020}. Reference lists may therefore include patents that are only loosely related to the invention \citep{jaffe2000,kuhn2020} and omit closely related ones \citep{alcacer2006}. As a result, citation-based CD may partly reflect citation practices rather than the content of inventions. We test this directly by comparing patent examiners, who receive applications nearly at random but differ in how many citations they tend to add. We show that the more citations an examiner tends to add, the lower the citation-based CD of the patents the examiner reviews. Because this tendency is unrelated to the inventions, the difference reflects citation practices rather than the inventions themselves.

To avoid such distortions, we develop semantic CD, which infers technological relationships from the semantic similarity of patent texts instead of citations. Patent text is well suited for this purpose because it describes inventions independently of decisions about which earlier patents to cite \citep{arts2018,hain2022}. We link two patents when the embeddings of their abstracts are sufficiently similar and then apply the CD formula to these links. A patent is thus more disruptive under semantic CD if later inventions resemble it without also resembling its predecessors.

To assess how the choice of links affects measured disruption, we apply the same CD formula to the same USPTO patents using either semantic or citation links. To examine the role of the formula itself, we also compare both measures with the Embedding Disruptiveness Measure (EDM) of \citet{kim2026}, which uses citation links but a different formula. In addition, we calculate citation-based and semantic CD with common variants of the CD formula, such as leaving out later patents that are linked only to the predecessors \citep{wuyan2019} or requiring at least five predecessor links \citep{bornmann2020}. Comparing the three measures, we find that they strongly disagree on which patents are disruptive. The Spearman rank correlation between semantic and citation-based CD is 0.06, and that between semantic CD and EDM is 0.05, compared with 0.22 between the two citation-based measures. Similarly, within the same filing year and technology field, the top deciles of semantic and citation-based CD overlap by only 10\%, which is about what one would expect by chance. By contrast, the overlap between citation-based CD and EDM is 26\%.

The disagreement between the measures raises the question of which measure captures disruption better. Since disruption cannot be observed directly, we evaluate the three measures against expectations drawn from theories of creative destruction and disruptive innovation. First, inventions that displace earlier technologies should, on average, be valuable to the firms that introduce them \citep{aghion1992}. In line with this expectation, we find that semantic CD is positively associated with patent market value \citep{kogan2017}, whereas citation-based CD and EDM are negatively associated with it. Second, new firms should be more likely than established firms to introduce disruptive inventions \citep{christensen1997,akcigit2018}. Under semantic CD, patents of new firms are, as expected, more disruptive than those of established firms, whereas under citation-based CD and EDM they are less disruptive. Third, disruptive inventions redirect later technological development and hence leave more room for further work. One would therefore expect applicants to extend them more often with patents that add new subject matter, a strategy that firms use to protect pioneering inventions \citep{hegde2009continuations}. Consistent with this expectation, patents later extended by a continuation-in-part application are more disruptive under semantic CD. Under citation-based CD, by contrast, they are less disruptive. Taken together, semantic CD aligns with all three expectations, whereas citation-based CD yields the opposite pattern in each. 

These results raise the question of whether prominent findings obtained with citation-based CD also hold under semantic CD. We examine this question for R\&D organization, where prior studies find that small and co-located teams produce more disruptive work \citep{wu2019,frey2023}. Under semantic CD, by contrast, the patents of teams are more disruptive than those of single inventors, although this advantage depends on patents without semantically similar predecessors. The patents of geographically dispersed teams are about as disruptive as those of co-located teams. We also add a new analysis of inventors who move to the United States. Because inventors tend to cite prior art from the country in which they live and work \citep{jaffe1993,bacchiocchi2010}, such a move is likely to change their citation practices and lead them to list more USPTO patents. Consistent with this change, their patents become less disruptive under citation-based CD and EDM. Under semantic CD, however, they become more disruptive.

We next examine citation practices as a source of this divergence. In each comparison, applicants in the group that appears less disruptive under citation-based CD than under semantic CD cite more patents that are technologically distant and omit fewer technologically close ones. Both choices give the focal patent more predecessors, which, as the examiner test shows, tends to lower citation-based CD independently of the invention itself. The reference lists of later patents matter as well, because longer lists make it more likely that a later patent cites both the focal patent and one of its predecessors. When we randomly cap all reference lists, including those of later patents, at the same length, citation-based estimates shift toward the semantic CD estimates in every comparison. Longer reference lists can reflect both the invention itself and how applicants cite. Our findings indicate that the latter can bias citation-based CD downward for groups whose applicants cite more broadly. Results that arise from such a bias can misguide R\&D policy. For example, the apparent advantages of small and co-located teams have already informed policy discussions on how to organize research and foster innovation.\footnote{\citet{oecd2023} draws on \citet{wu2019} to identify the growing reliance on larger research teams as a potential explanation for declining scientific productivity. \citet{productivitycommission2025} draws on \citet{frey2023} to support the argument that in-person interactions facilitate idea generation.}

Our paper contributes to three strands of research. The first examines how the organization of R\&D relates to disruptive and breakthrough innovation. Unlike studies using citation-based CD, studies of breakthrough innovation find that teams produce more breakthroughs than individual inventors \citep{singh2010} and that the text-based breakthrough index of \citet{kelly2021} rises with team size and collaboration distance \citep{yang2025}. \citet{yang2025} offers two explanations for this difference. Disruption and breakthroughs are different concepts, and large teams have a lower citation-based CD partly because they cite newer and more widely cited work, which later patents are likely to cite as well. The second explanation suggests that part of the difference stems from how teams cite rather than from what they invent. Our results support this view. When we replace citation links with semantic links, much of the difference disappears. Teams then produce not only more breakthroughs but also more disruptive patents than single inventors, and dispersed teams are no less disruptive than co-located teams.

The second strand examines how well the CD index measures disruption. A first group of studies asks whether the CD index and related measures capture the concept they are intended to measure \citep{bornmann2020,leibel2024,kim2026,leibel2026covariation,liu2026}. A second group shows that findings such as the team-size effect depend on the CD formula and on analytical choices like the citation window or the minimum number of references \citep{liang2022revisiting,leibel2026multiverse}. A third group shows that incomplete citation data and growing reference lists can distort measured disruption \citep{ruan2021rethinking,macher2024,petersen2024,petersen2025inflation,holst2026,rutzer2026}. All three groups, however, keep citation links as the input for measuring disruption. We go one step further and replace this input with relationships identified from patent text, holding the CD formula fixed.\footnote{The CD index has also been calculated for songs \citep{falcao2020}, car models \citep{he2025}, and mobile devices \citep{jeong2025} by linking products with similar characteristics. Because such products do not cite each other, these studies cannot compare the index with a citation-based version for the same products.} This allows us to examine how citation practices affect measured disruption. Unlike \citet{park2023}, \citet{macher2024}, and \citet{holst2026}, we do not ask whether disruption has declined over time, because comparisons across long periods require a design of their own. Instead, we compare patents filed between 1990 and 2013, controlling for technology field and filing year, so that trends common to all patents in a field do not drive the comparison.

The third strand analyzes patents through their text rather than their citations. One approach measures the textual similarity between patents to identify technological relationships between inventions \citep{arts2018,arts2021,hain2022}. Expert assessments support this approach \citep{arts2018}. Another approach uses text to characterize individual patents, firms, or scientific publications, for example by their novelty, impact, or exposure to creative destruction \citep{kaplan2015,arts2021,kelly2021,arts2025,kakhbod2026}. We combine both approaches by calculating the CD index using text-based links between patents. This contrasts with earlier work, which has only compared the CD index with text-based measures \citep{yang2025}.

The remainder of the paper is organized as follows. Section~\ref{sec:semcd} introduces semantic CD, compares it with citation-based measures, and presents the examiner test. Section~\ref{sec:validation} examines the economic plausibility of the measures, Section~\ref{sec:revisit} analyzes R\&D organization, and Section~\ref{sec:mechanism} examines why the measures diverge. Section~\ref{sec:discussion} concludes.

\section{Semantic CD}\label{sec:semcd}
This section first presents the CD index and explains how semantic CD differs from the citation-based version. It then describes the data and compares the measures. Finally, it uses differences between patent examiners to show how citation practices affect citation-based CD.

\subsection{The CD formula}\label{sec:framework}

The CD index was originally developed by \citet{funk2017} to measure patent disruptiveness. Its formula is given by

\begin{equation}\label{cd_equ}
CD = \frac{N_F - N_B}{N_F + N_B + N_R},
\end{equation}

\noindent where $N_F$ counts later patents that are linked to the focal patent but none of its predecessors, $N_B$ counts later patents linked to both the focal patent and at least one predecessor, and $N_R$ counts later patents linked to at least one predecessor but not to the focal patent. The index is defined when $N_F+N_B+N_R>0$ and ranges from $-1$ to $+1$. Positive values arise when later patents connect more often to the focal patent alone than to both it and its predecessors, negative values when joint connections dominate. Later patents linked only to the predecessors ($N_R$) enter the denominator and pull the index toward zero. All three counts include only later patents within a forward window. In our main analysis, this window covers patents filed in the years $t+1$ to $t+5$, where $t$ is the filing year of the focal patent.

Previous studies that apply the CD index to patents \citep{funk2017,wu2019,park2023} use backward citations to define the predecessor set and forward citations to determine whether later patents are linked to the focal patent, its predecessors, or both. For semantic CD, we use the same formula but identify links through semantic similarity of patent abstracts. We use these links to define the predecessor set and to classify later patents into $N_F$, $N_B$, and $N_R$. Everything else stays the same, so that differences between the two measures reflect only the choice of the network. Semantic CD measures disruption through the technological relatedness of later inventions to the focal patent and its predecessors, but semantic links do not show whether inventors drew on the linked predecessors. Citation-based CD, by contrast, measures this relatedness through patent citations. The citation network reflects technological relatedness but also citation practices, which may have nothing to do with the invention itself.\footnote{Citations also capture only imperfectly which earlier work inventors drew on. For example, examiners add about six citations per patent, which applicants did not select (Section~\ref{sec:mechanism}).} Therefore, it is an empirical question whether citation or semantic links yield the more credible measure of disruption. We address it in Section~\ref{sec:validation}.

\subsection{Data and semantic network}\label{sec:data}

Our main data come from the Q3 2025 release of PatentsView, covering USPTO patents granted between 1976 and September 30, 2025. We calculate the CD index for patents filed between 1990 and 2013, which we call focal patents. We restrict the focal-patent sample and the citation and semantic networks to granted USPTO utility patents, which form our unit of analysis.\footnote{We use individual patents rather than patent families because the external measures we use, namely market value \citep{kogan2017}, the breakthrough index of \citet{kelly2021}, and EDM \citep{kim2026}, are available at the patent level and because the studies we revisit also work at this level \citep{funk2017,wu2019,park2023,frey2023}.} PatentsView also provides the inventor identifiers and addresses from which we construct the team and geographic variables. To anchor patents in time, we use filing years in both networks because they provide a closer approximation to the timing of invention than grant years, which also reflect differences in examination duration. To classify patents by technology, we rely on two schemes. Technology fields refer to the 35 fields of the WIPO technology classification \citep{schmoch2008}, and IPC subclasses to the four-character subclasses of the International Patent Classification (IPC). We classify each patent by its first-listed IPC code and by its primary technology field as recorded in PatentsView.

\paragraph{Semantic network}
\label{sec:semantic-net}

We construct the semantic network from text embeddings of patent abstracts (Appendix Section~\ref{app:ann-representation}).\footnote{A change in USPTO rules, effective in November 2000, lowered the maximum length of abstracts from 250 to 150 words \citep{uspto2000pbg} (Appendix Section~\ref{app:sample}). Most of our main results hold for patents filed before and after this change and for patents with abstracts of at most 150 words (Appendix Figure~\ref{fig:abstract_periods}).} Abstracts summarize an invention's technical core, and similarity based on titles and abstracts explains much of the variation in expert ratings based on full patent documents \citep{arts2018}.

We use embeddings because, unlike word-based measures \citep{arts2018,kelly2021}, they can capture related technological content even when patents describe it in different terms. To avoid semantic links that reflect citation practices rather than technological similarity, we focus on general-purpose embedding models rather than models fine-tuned on patent citations, such as PaECTER \citep{ghosh2025}.\footnote{\citet{ganguli2026} likewise prefer a general-purpose model to PaECTER, but for a different reason, namely that PaECTER was trained mainly on modern patents.} Our primary model is \texttt{gemini-embedding-001}, which performed strongly across multilingual, English, and code embedding benchmarks \citep{lee2025}.\footnote{Patent citations are not among its reported training signals, which combine retrieval, classification, and code tasks \citep{lee2025,google2026}, although patent documents may be part of its broader training corpus.}

To be able to apply the CD formula to semantic links, we classify each patent pair as either linked or unlinked. We link two patents $p$ and $p^{\ast}$ when their cosine similarity $s_{p p^{\ast}}$ exceeds a fixed threshold $\bar{s}$. \citet{bekamiri2027} use such a rule to construct networks of scientific publications for science mapping. Unlike a citation, a similarity link does not indicate which patent builds on which. We therefore treat the patent filed in the earlier year as the predecessor and do not link patents filed in the same year. To treat patent pairs alike regardless of when or in which field they were filed, we apply the same threshold to all filing years and technology fields. To limit links between nearly identical patent texts, which can occur, for example, among continuations, divisionals, and reissues, we exclude pairs with cosine similarity above 0.99.\footnote{For 11\% of focal patents, nearly all of them continuations and divisionals, the cutoff removes the link to their parent patent.} To identify patent pairs above the threshold, we use approximate nearest-neighbor search. We evaluate the accuracy of this search in Appendix~\ref{app:ann}.

As with citation-based CD, semantic CD can be positive only if some later patents are linked to the focal patent but not to any of its predecessors. With similarity links, this is possible because they are not transitive. An earlier and a later patent can both exceed the threshold relative to the focal patent but remain below it relative to each other.

Which patents are linked thus depends on the threshold $\bar{s}$. Choosing this threshold involves a trade-off between coverage and technological coherence. By coverage, we mean the share of focal patents for which semantic CD can be calculated. Coverage matters because patents without a defined score drop out of the analysis, so that low coverage restricts comparisons to a selected subset of patents. By technological coherence, we mean the share of linked pairs that share the same primary IPC subclass. Coherence matters because links should capture technological relationships. If many links connected unrelated inventions, the index would become noisy. Lower thresholds raise coverage but connect less similar patent pairs, which lowers coherence. Due to this trade-off, no threshold is uniquely optimal. One could instead choose a threshold that matches the number of links in the citation network. However, because citations may omit relevant technological relationships, this would impose citation sparsity on the semantic network.

We therefore do not rely on a single threshold but consider a range of thresholds for the Gemini model, from 0.910, at which semantic CD is defined for almost all focal patents, to 0.930, at which the semantic network contains about as many links as the citation network. Across this range, coverage falls from 97.2\% to 58.3\%, and the share of linked pairs in the same IPC subclass rises from 55.0\% to 69.1\% (Appendix Tables~\ref{tab:ipc_coclass} and~\ref{tab:anchor_coverage}). As our baseline, we choose the midpoint of this range, 0.920. At this threshold, semantic CD is defined for 85.3\% of focal patents, and 62.9\% of linked pairs share the same IPC subclass. The corresponding share is only 46.3\% for pairs linked by citations and 1.69\% for randomly drawn pairs. Our baseline thus covers most focal patents and at the same time yields links that are considerably more coherent than citation links. To examine whether our results depend on this choice, we report the main results for all thresholds in this range. The results at 0.930 also show whether our findings merely reflect the larger number of semantic links, because at this threshold, both networks contain about the same number.

Finally, because results based on patent similarity can depend on the embedding model \citep{ganguli2026}, we also construct networks using PatentSBERTa \citep{bekamiri2024}, an SBERT model adapted to patent texts, and Qwen3-Embedding-8B \citep{zhang2025qwen3}, which we refer to as SBERT and Qwen. We choose their baseline thresholds to match the coverage of the Gemini network at 0.920, because similarity scores are not directly comparable across models, and vary them around these values (Appendix Table~\ref{tab:anchor_coverage}).

\paragraph{Sample}
We begin the focal-patent sample in 1990 because abstracts are available only for patents granted from 1976 onward. The semantic predecessor sets of patents filed soon after 1976 may therefore be incomplete.\footnote{Citation-based CD is not affected by this limitation because citations to patents granted before 1976 remain observable. For semantic CD, the results for market value and R\&D organization remain similar when we restrict predecessors to a fixed 15-year lookback (Appendix Table~\ref{tab:lookback15}).} We end the sample in 2013 to allow a full five-year forward window through 2018, the last filing cohort for which grant decisions are nearly complete in our data (Appendix Figure~\ref{fig:grant_share}).\footnote{For robustness checks with a ten-year forward window, we end the focal-patent sample in 2008 so that the window also ends in 2018.}

A further decision concerns focal patents without predecessors. For such patents, $N_B$ and $N_R$ are zero, so the index equals $+1$ whenever $N_F>0$. \citet{holst2026} show that excluding such patents substantially weakens the decline in disruption reported by \citet{park2023} and attribute their empty predecessor sets largely to data artifacts, such as poor data quality, whereas \citet{park2026reply} argue that the decline persists. Patents without predecessors account for only about 1\% of focal patents under citation-based CD, compared with 6.8\% under semantic CD. Importantly, under semantic CD an empty predecessor set cannot arise from missing citation data. Instead, it means that no earlier patent has a sufficiently similar abstract. Moreover, patents without semantic predecessors have higher market values on average than other patents (Appendix Table~\ref{tab:validation_robust_appendix_zero_pred}), so excluding them would remove economically important inventions. For these two reasons, we keep them in our main analyses but also show in Sections~\ref{sec:validation} and~\ref{sec:revisit} how the results change when we exclude them.

\subsection{Coverage and (dis)agreement across measures}\label{sec:measure-coverage}

To see how semantic CD differs from existing measures, we compare it with two measures based on citations. The first is the standard CD index of \citet{funk2017}, calculated from citations between USPTO utility patents. Following \citet{macher2024}, we include references to published applications that subsequently received a USPTO grant and map each application to the corresponding granted patent.

The second is the Embedding Disruptiveness Measure (EDM) of \citet{kim2026}, which shares the citation network with citation-based CD but not its formula. To measure disruption, EDM uses random walks on the citation network to learn a vector for a patent's predecessors and one for its successors and calculates the cosine distance between them. So that the comparison relies on the measure as published and validated by its authors, we use their released scores rather than recomputing EDM. Comparing all three measures helps us assess whether differences stem from the links or from the formula. However, because the released EDM scores cover a different sample and observation window than our CD measures, differences involving EDM can also reflect these construction choices (Appendix Section~\ref{app:edm}).

If the measures largely agreed, the choice between them would matter little. We therefore first compare the size and overlap of the underlying networks, the share of patents covered, and the resulting rankings. At the baseline threshold of 0.920, the semantic network of our focal patents contains about four times as many links as the citation network (Appendix Table~\ref{tab:ipc_coclass}). Yet the two networks overlap little. Counting only predecessors that could have been cited, on average only 8.9\% of a patent's backward citations point to a semantic predecessor, and only 8.1\% of its semantic predecessors appear among its backward citations (Appendix Section~\ref{sec:recall_data}). This pattern is similar to that reported by \citet{hain2022} and shows that citation-based and semantic CD rest on largely different links.

Second, the measures differ in how many patents receive a score. As Table~\ref{tab:cd_coverage} shows, citation-based CD is defined for 98.7\% of focal patents, semantic CD at 0.920 for 85.3\%, a share that depends on the threshold, and EDM for only 46.5\%, because of the restrictions on the released scores (Appendix Section~\ref{app:edm}). Because the measures cover partly different patents, we also repeat the baseline comparisons using only patents for which both citation-based CD and semantic CD at 0.920 are defined. The disruption measures also differ in their dispersion (Table~\ref{tab:cd_coverage}, last column). To make their coefficients comparable, we standardize each measure in our analyses to mean zero and unit standard deviation.

\begin{table}[htbp]
\centering
\footnotesize
\caption{Coverage and dispersion of disruption measures}
\label{tab:cd_coverage}
\begin{tabular}{lrrrr}
\toprule
Specification & $N_{\text{valid}}$ & NA ($\%$) & Mean & Standard Deviation \\
\midrule
Citation-based CD & 4,375,756 & 1.3 & 0.048 & 0.183 \\
EDM & 2,061,742 & 53.5 & 0.924 & 0.100 \\
Semantic CD (Gemini 0.915) & 4,128,463 & 6.8 & 0.027 & 0.226 \\
Semantic CD (Gemini 0.920) & 3,780,473 & 14.7 & 0.061 & 0.302 \\
Semantic CD (Gemini 0.925) & 3,243,510 & 26.8 & 0.110 & 0.379 \\
\bottomrule
\end{tabular}
\vspace{4pt}
\begin{minipage}{\linewidth}\footnotesize \emph{Notes.} NA denotes patents for which the respective measure is unavailable. For the two CD implementations, an empty denominator leaves the index undefined when no later patent within the forward window links to the focal patent or any of its predecessors. EDM coverage is low partly because the authors released scores only for patents granted by 2016 with at least five citations. Means and standard deviations refer to the patents with a score in each row.\end{minipage}
\end{table}

\begin{figure}[ht!]
\caption{Agreement among the highest-ranked patents}\label{fig:ranking_overlap}
\centering\captionsetup{justification=centering}
\includegraphics[width=0.75\linewidth,keepaspectratio]{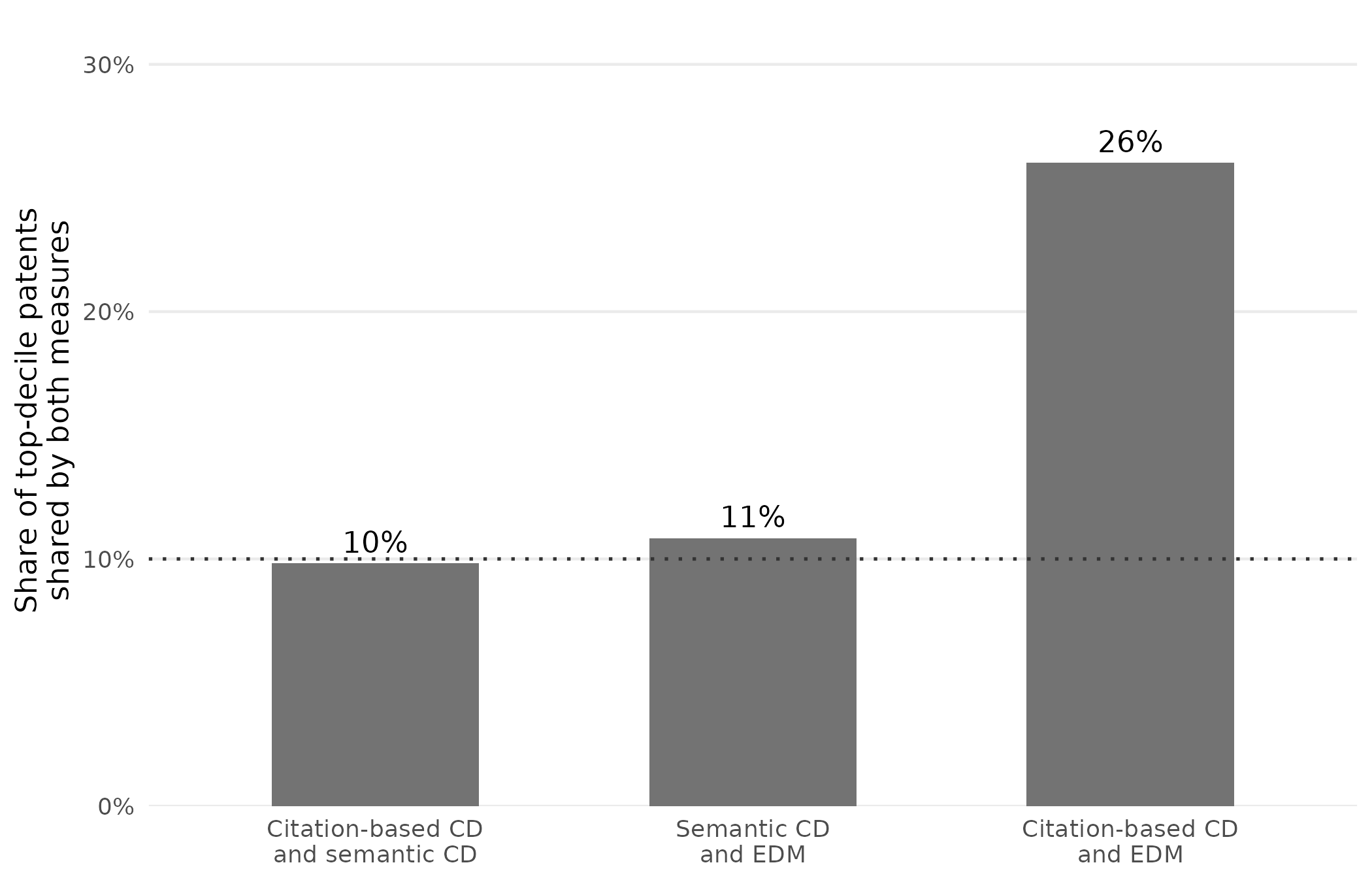}\par\vspace{0.5cm}
\begin{minipage}[b]{\textwidth}
\footnotesize
\emph{Note.} Pairwise overlap among patents in the top decile of citation-based CD, semantic CD, and EDM. Deciles are defined within filing year and technology field. The dotted line marks the 10\% overlap one would expect under independent rankings.
\end{minipage}
\end{figure}

Finally, we examine how closely the measures agree in ranking patents. The Spearman rank correlation between semantic and citation-based CD is 0.06, and between semantic CD and EDM 0.05, compared with 0.22 between citation-based CD and EDM (Appendix Table~\ref{tab:valid_corr}). To see whether the measures also identify the same patents as highly disruptive, we select for each measure the highest-ranked 10\% of patents within each filing year and technology field and calculate the pairwise overlap (Figure~\ref{fig:ranking_overlap}). Under independent rankings, the overlap would be 10\%. The overlap between citation-based CD and EDM is 26\%, compared with 11\% for EDM and semantic CD and 10\% for citation-based and semantic CD, both close to the overlap expected by chance. Both the rank correlations and the top-decile overlaps thus show that citation-based CD and EDM, despite their different formulas, agree more closely with each other than either does with semantic CD. Which patents rank as highly disruptive therefore depends more on the links than on the formula.

\subsection{How examiner citation practices affect citation-based CD independently of the invention}\label{sec:examiner}

The measures diverge strongly. One possible explanation is that citation-based CD partly reflects citation practices unrelated to the invention. Because the index is computed entirely from reference lists, an additional reference gives the focal patent another predecessor. This raises the likelihood that a later patent citing the focal patent also cites one of its predecessors and thus counts toward $N_B$ rather than $N_F$ in Equation~\eqref{cd_equ}, which, all else equal, lowers CD.

We isolate one practice that is unrelated to the invention, namely how many citations the reviewing examiner tends to add, and investigate whether a patent's citation-based CD depends on this citation propensity. Examiners differ systematically in how much prior art they add \citep{lemley2012}. The USPTO routes each application to an art unit, a group of examiners responsible for a narrow set of related technologies, and in many art units, supervisory examiners assign applications to individual examiners by the last digit of their serial number rather than by their content \citep{lemley2012,feng2020}. \citet{feng2020} therefore use differences between examiners in the same art unit and year to study the effects of examination and also report sizable examiner effects on citation-based CD, without examining their direction or source. Because examiners nonetheless partly specialize in particular technologies \citep{righi2019}, we compare only patents within the same cell, defined by art unit, grant year, and IPC main group, so that differences between technologies do not drive the comparison.

For patents granted from 2002 onward, the USPTO records whether each citation was added by the applicant or the examiner.\footnote{The sample covers 1.5 million patents filed 1990--2013 and granted from 2002 onward, examined by 5,315 examiners in 13,492 cells. It includes only examiners with at least ten patents in a cell, so that each propensity rests on several patents, and only cells with at least two such examiners (Appendix Section~\ref{app:examiner}).} This allows us to measure the citation propensity of a patent's examiner as the average number of citations the examiner added to all other patents they examined in the same cell. Because this average is computed from other patents, it reflects the examiner's practice rather than the invention under review.\footnote{As intended, a one-standard-deviation higher propensity increases examiner-added citations by 3.4, compared with an average of 5.7, but leaves applicant-added citations unchanged (0.17, not significant, Appendix Table~\ref{tab:examiner_first_stage}). The propensity is also unrelated to a patent's market value and number of semantic predecessors and only negligibly related to team size.}

Formally, we estimate
\begin{equation}\label{eq:examiner}
D_{p} = \beta\, T_{p} + \gamma' S_{p} + \lambda_{c} + \varepsilon_{p},
\end{equation}
where $D_{p}$ is the standardized disruption score of patent $p$, $T_{p}$ is the standardized citation propensity of its examiner as defined above, and $\lambda_{c}$ denotes cell fixed effects. Because examiners may differ in how often they receive applications from crowded or sparse neighborhoods, the vector $S_{p}$ controls for how crowded the patent's technological neighborhood is, measured by its number of semantic predecessors.\footnote{We use two variables, $\log(1+n_p)$ and an indicator for $n_p=0$, where $n_p$ is the number of semantic predecessors at the 0.920 threshold, so that patents without semantic predecessors are not treated like patents with few. Because $n_p$ is computed from patent texts, it does not depend on the references in the patent.} The coefficient of interest is $\beta$. If the examiner's practice distorts citation-based CD, $\beta$ should be negative, because additional references lower citation-based CD. For semantic CD, by contrast, $\beta$ should be close to zero, because semantic links are based on patent text, which the examiner's citation propensity should not affect.

\begin{figure}[ht!]\caption{Examiner citation propensity and measured disruption}\label{fig:examiner}
\centering
\includegraphics[width=0.75\linewidth,keepaspectratio]{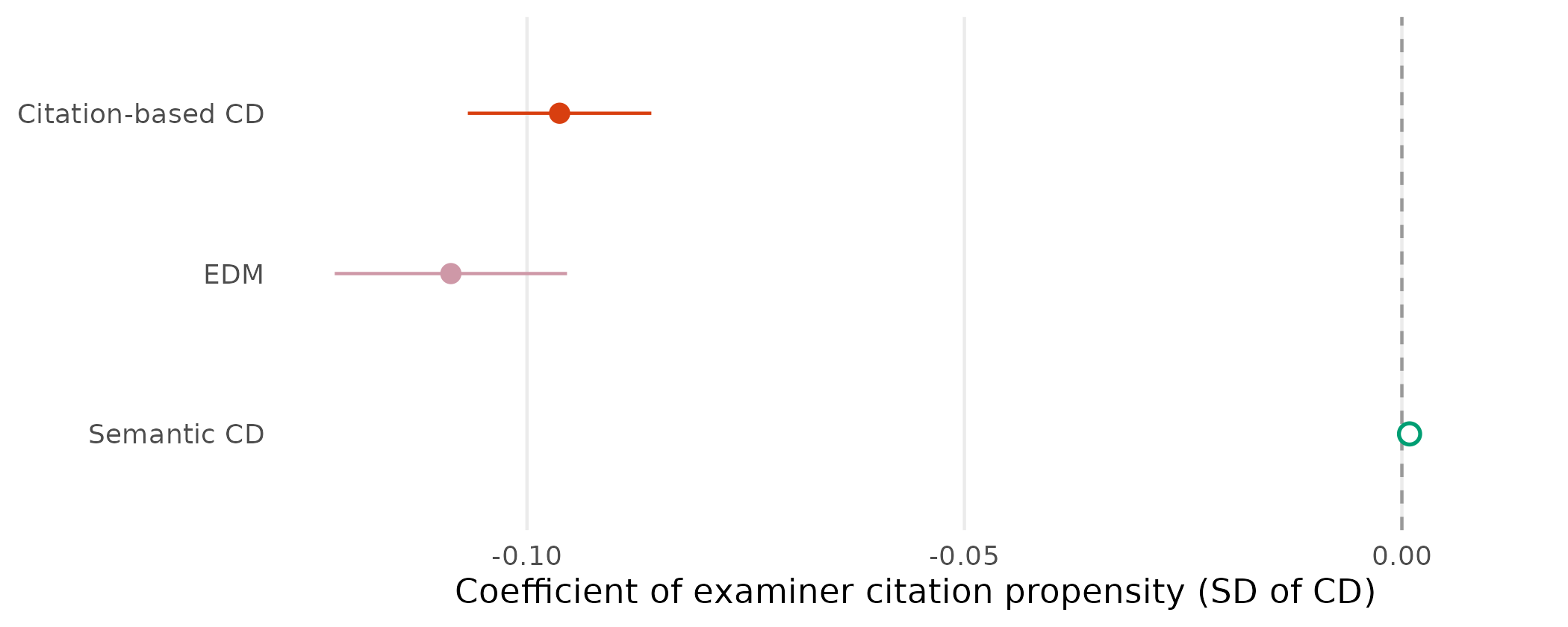}\par\vspace{0.5cm}
\begin{minipage}[b]{\textwidth}
\footnotesize
\emph{Notes.} The figure shows estimates of $\beta$ from Equation~\eqref{eq:examiner}, which captures the effect of the examiner's citation propensity, for each disruption measure. Error bars show 95\% confidence intervals based on standard errors clustered by examiner. The confidence interval for semantic CD is narrower than its marker and therefore not visible. Filled points are statistically significant at the 5\% level, hollow points are not.
\end{minipage}
\end{figure}

As Figure~\ref{fig:examiner} shows, a one-standard-deviation higher citation propensity of the examiner lowers citation-based CD by 0.096 standard deviations and EDM by 0.109, and both effects are statistically significant.\footnote{As we show in Appendix~\ref{app:examiner}, these results hold when we define cells by art unit and grant year only, as is common in the literature, when we restrict the sample to patents with at least five applicant-added citations or to first patents, for other implementations of citation-based CD that include examiner-added citations, and for other embedding models.} To put this effect into perspective, a patent reviewed by an examiner at the 90th percentile of citation propensity has a citation-based CD about 0.13 standard deviations lower than one reviewed by an examiner at the 10th percentile of the same cell. This shows that citation-based CD depends on who examines a patent, independently of the invention itself. This is in line with earlier work showing that citations reflect factors unrelated to the invention \citep{jaffe1993,alcacer2006,bacchiocchi2010,kuhn2020}, and it extends this evidence to the CD index.

Semantic CD, by contrast, is not affected. Its coefficient is close to zero and not statistically significant, and across all variants it lies within a few thousandths of a standard deviation of zero (Appendix~\ref{app:examiner}). The examiner test thus isolates one way in which citation practices distort citation-based CD, namely through the number of references. Controlling for the length of reference lists would not solve this problem, because length does not distinguish references that reflect the content of an invention from those that reflect citation practices. Citation practices can also leave out closely related prior art, as the small overlap between the networks in Section~\ref{sec:measure-coverage} suggests, and such a control cannot address these omissions either, because missing links are not observed. Together, both may explain part of the divergence between the measures. Semantic CD avoids both distortions because it does not rely on reference lists. This alone, however, does not show that it measures disruption better, since text-based links have limitations of their own. Section~\ref{sec:validation} therefore examines which measure better captures disruption.

\section[]{Testing the measures against theoretical expectations}\label{sec:validation}

There is no widely accepted independent benchmark for technological disruption across a large sample of patents. We therefore compare how closely semantic CD and the citation-based measures align with three expectations from theories of creative destruction and disruptive innovation. Inventions that displace existing technologies should, on average, generate greater private value for their owners \citep{aghion1992,aghion2015}. New firms should be more likely than established firms to introduce such inventions \citep{christensen1997,akcigit2018}. Because inventions that open new technological directions create opportunities for further development, we expect applicants to extend them more often through continuations-in-part, which add new subject matter to an earlier application \citep{hegde2009continuations}. We also examine how the measures rank inventions recognized by the National Inventors Hall of Fame. A measure that consistently contradicts these expectations would raise concerns about how well it captures disruption. Nevertheless, these comparisons are only plausibility checks rather than a validation of the measures.

\paragraph{Market value.} To test the first expectation, we examine how the measures relate to the private value of patents, using the market-value measure of \citet{kogan2017}, which infers this value from the stock-market reaction to a patent's grant.\footnote{We use the updated version provided by the authors, which covers patents granted through 2024. Market values are available only for patents of publicly listed firms, which account for just over a third of our focal patents. The measure is well suited for our comparison because it is based on stock-market reactions and thus does not depend on the citation and semantic links used to calculate the disruption measures.}

To relate each disruption measure to market value, we estimate

\begin{equation}\label{eq:econ}
Y_{p} = \beta D_{p} + \lambda_{ft} + \varepsilon_{p},
\end{equation}

where $Y_{p}$ is the log of the real market value of patent $p$. On the right-hand side, $D_{p}$ is the standardized disruption score of patent $p$, and $\lambda_{ft}$ denotes technology-field-by-filing-year fixed effects. Standard errors are two-way clustered by the first-listed assignee, identified using standardized-name identifiers from PATSTAT (Appendix Section~\ref{sec:assignee_data}), and filing year.\footnote{We cluster at these levels because patents of the same assignee may be affected by common firm-level factors and because residuals of patents filed in the same year may remain correlated across technology fields, even after the fixed effects remove field-specific year averages. Each patent without an assignee identifier forms its own cluster.}

\begin{figure}[ht!]\caption{Market value}\label{fig_validation}
\centering\captionsetup{justification=centering}
\includegraphics[width=0.85\linewidth,keepaspectratio]{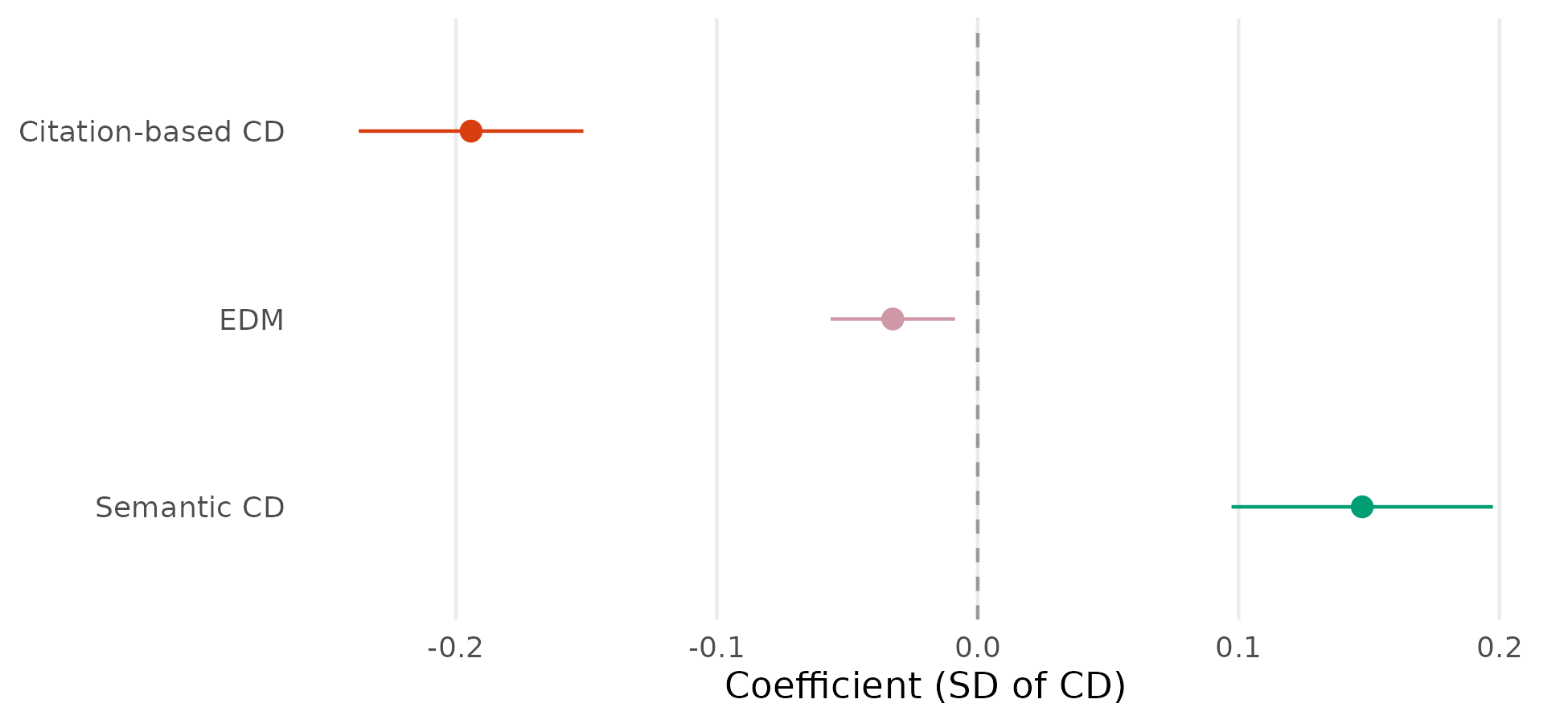}\par\vspace{0.5cm}
\begin{minipage}[b]{\textwidth}
\footnotesize
\emph{Notes.} The figure shows estimates of $\beta$ from Equation~\eqref{eq:econ}, which captures the association between disruption and log market value, for each disruption measure. Error bars show 95\% confidence intervals based on standard errors two-way clustered by first-listed assignee and filing year. Each disruption measure is standardized to mean zero and unit standard deviation across all focal patents with a defined score. Filled points are statistically significant at the 5\% level, hollow points are not.
\end{minipage}
\end{figure}

As Figure~\ref{fig_validation} shows, a one-standard-deviation increase in citation-based CD is associated with significantly lower market value ($\beta=-0.194$, $p<0.001$), whereas the same increase in semantic CD is associated with significantly higher market value ($\beta=0.147$, $p<0.001$).\footnote{When we restrict the analysis to patents for which both measures are defined, the two associations still have opposite signs. This shows that the difference does not arise from differences in sample composition. Moreover, a test that estimates both coefficients jointly on this common sample rejects their equality ($p<0.001$, Appendix Table~\ref{tab:coefficient_gaps_econ}; Appendix Section~\ref{sec:inference} describes the test).} For EDM, we also find a significantly negative association with market value. As the rank correlations in Section~\ref{sec:measure-coverage} already suggested, EDM is closer to citation-based CD than to semantic CD. Earlier work also finds a negative association between citation-based CD and market value, together with a positive association for text-based measures of novelty or breakthroughs \citep{zhang2024thesis,yang2025}. \citet{yang2025} interprets the negative association as a higher value of consolidating inventions. Our results suggest a different explanation. Semantic CD applies the same formula, yet its association with market value is positive. The negative association may therefore reflect, at least in part, citation practices that bias citation-based CD (Section~\ref{sec:mechanism}) rather than a higher value of consolidating inventions.

As we report in Appendix Section~\ref{app:market_value}, the positive association between market value and semantic CD holds across embedding models and similarity thresholds. It also holds when we require, in separate tests, a minimum number of successors or at least one predecessor in both networks. The negative association between market value and citation-based CD holds with a ten-year forward window, without $N_R$, with patents dated by grant year, and when we calculate CD from applicant-added citations only. Both associations also hold when we control for firm size, when we control for the average age of a patent's predecessors, and when we compare the top-decile patents of each measure with the remaining patents.\footnote{Because \citet{kogan2017} assign the same value to all patents granted to a firm on the same day, the measure varies little within firms. We therefore do not include firm fixed effects, which would absorb most of the variation in market value (87\% in our data). When we add them, neither association remains statistically significant. The associations thus reflect differences between firms rather than differences between patents of the same firm.}

The two networks also differ in size. Unlike in Section~\ref{sec:examiner}, the concern here is not the number of references of individual patents but the size of the whole network. The semantic network contains about four times as many links as the citation network, so the opposite signs could reflect the number of links rather than which patents they connect. To examine this, we add to the citation network either all semantic links that are not already citation links or about the same number of randomly reassigned links. The random links push the association toward zero, as one would expect from adding noise, whereas the semantic links make it positive (Appendix Table~\ref{tab:quantity_pooled}). Moreover, as Appendix Figure~\ref{fig:quantity_quality} shows, when we compare only patents that receive a similar number of added links, the semantic links still make the association positive from about ten added links onward, whereas the random links leave it negative. This shows that the positive sign depends on which patents the semantic links connect, not merely on the number of links. In addition, the CD index may largely reflect how many predecessors a patent has. The more predecessors there are, the more likely it is that a later patent linked to the focal patent is also linked to at least one of them and therefore counts as $N_B$. The opposite signs of citation-based and semantic CD persist, however, when we require a later patent to be linked to at least five predecessors to count as $N_B$ \citep{bornmann2020}, as we show in Appendix Section~\ref{app:market_value}.

\paragraph{New firms.} We next test our second expectation, namely that patents of new firms are, on average, more disruptive than those of established firms. To derive firm age, we take the founding year of each patent's assignee from the dataset of \citet{ewens2023} and subtract it from the filing year. The dataset covers only US-based firms and provides the founding year for 41\% of all firm-assigned focal patents, which form the sample for this test. To compare the patents of new and established firms, we estimate

\begin{equation}
D_{p}
=
\sum_{k} \beta_k \, \mathbbm{1}\{\text{FirmAge}_{p} \in k\}
+
\gamma \log(\text{TeamSize}_{p})
+
\lambda_{ft}
+
\varepsilon_{p},
\label{eq:firm_age}
\end{equation}

where \(D_{p}\) is the standardized disruption score and \(k\) covers four age classes, namely 0--2, 3--5, 6--10, and 11--20 years, with firms older than 20 years as the reference group. We control for log team size because young firms in our sample have smaller inventor teams than established firms and team size is associated with measured disruption (Section~\ref{sec:teamsize}).\footnote{Patents of firms founded at most two years before filing list 2.2 inventors on average, compared with 2.7 for firms older than 20 years. Without the team-size control, the estimates for the youngest firms change only slightly, to 0.142 for semantic CD, $-0.050$ for citation-based CD, and $-0.077$ for EDM, so our results do not depend on this control. The results for market value and continuations-in-part also remain virtually unchanged when we control for log team size.} As in the market-value analysis, we include technology-field-by-filing-year fixed effects and two-way cluster standard errors by the first-listed assignee and filing year.

\begin{figure}[ht!]\caption{Firm age and disruption across measurement approaches}\label{fig:firm_age}
\centering\captionsetup{justification=centering}
\includegraphics[width=0.75\linewidth,keepaspectratio]{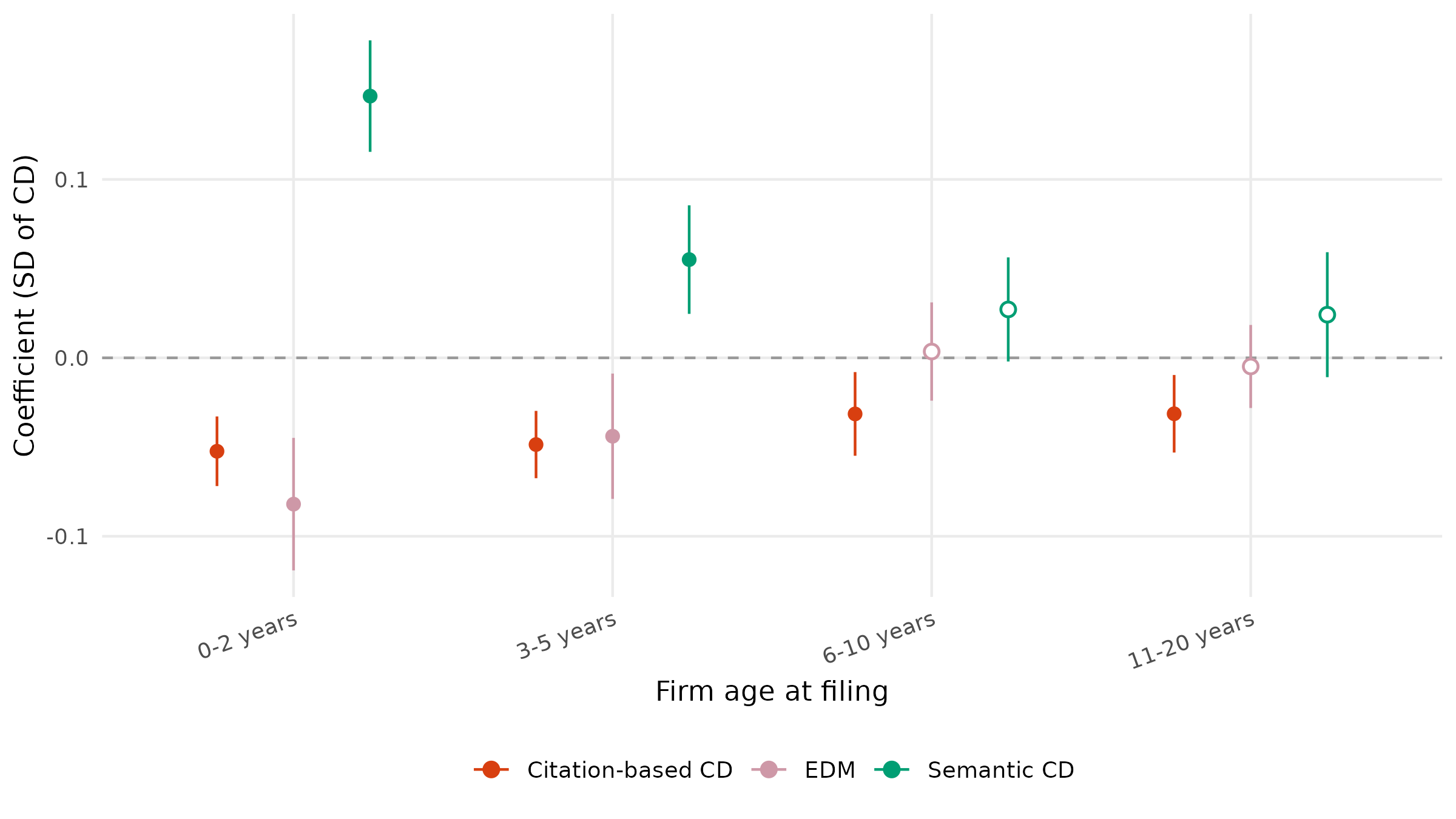}\par\vspace{0.5cm}
\begin{minipage}[b]{\textwidth}
\footnotesize
\emph{Notes.} The figure shows estimates of $\beta_k$ from Equation~\eqref{eq:firm_age}, which capture differences in disruption between patents of firms in each age class and patents of firms older than 20 years, for each disruption measure. Error bars show 95\% confidence intervals based on standard errors two-way clustered by first-listed assignee and filing year. For patents with several assignees, we use the earliest founding year. Each disruption measure is standardized to mean zero and unit standard deviation within its own estimation sample. Filled points are statistically significant at the 5\% level, hollow points are not. The sample covers those firm-assigned patents filed 1990--2013 for which we have founding-year data.
\end{minipage}
\end{figure}

As Figure~\ref{fig:firm_age} shows, patents of firms founded at most two years before filing have, on average, a semantic CD that is 0.15 standard deviations higher than that of patents of firms older than 20 years. The difference shrinks for older age classes, which are closer in age to the reference group, and is no longer statistically significant for the classes of 6--10 and 11--20 years. By contrast, the citation-based CD and EDM of patents of the youngest firms are significantly lower than those of patents of firms older than 20 years, by 0.05 and 0.08 standard deviations, respectively. A direct test on patents for which both measures are defined rejects that the coefficients of citation-based and semantic CD are equal for the youngest firms ($p<0.001$, Appendix Table~\ref{tab:coefficient_gaps_econ}).

These differences between the youngest firms and firms older than 20 years are robust to alternative specifications. Under semantic CD, the difference remains positive and statistically significant for every embedding model and similarity threshold. Under citation-based CD, it remains negative and statistically significant when we use only citations added by applicants. The patterns for both measures persist with a ten-year forward window, without $N_R$, and when a later patent must be linked to at least five predecessors to count as linked to both \citep{bornmann2020} (Appendix Figure~\ref{fig:firm_age_robust}). They also persist without fixed effects, when we compare patents that the same firm filed at different ages, and, for citation-based and semantic CD, in each of three filing periods (Appendix Figure~\ref{fig:firm_age_fe_periods}).\footnote{When we include firm fixed effects, the comparison relies only on firms with patents in more than one age class, that is, firms that survive and continue to patent. Since the age of a firm rises one for one with the filing year, in this specification, a linear age effect cannot be separated from time effects. The differences between age classes are identified only under the assumption that the age effect is constant within each class. Moreover, our second expectation concerns differences between new and established firms, not changes within a firm as it ages. We therefore report the specification with firm fixed effects only as a robustness check.} For patents with at least one predecessor in the respective network, they persist as well, although the difference under semantic CD becomes smaller. Finally, as in the market-value analysis, we add all semantic links to the citation network and recalculate the CD index. The difference between the youngest firms and firms older than 20 years then becomes significantly positive, whereas adding about the same number of randomly reassigned links moves it only toward zero (Appendix Figure~\ref{fig:added_links}).

\paragraph{Continuations-in-part.}\label{sec:cip} To test the third expectation, we examine whether patents that are later extended by a continuation-in-part application (CIP) are, on average, more disruptive than patents that are not. A CIP adds subject matter that the original application did not disclose. To be granted, claims based on this new subject matter must be novel and non-obvious at the time the CIP is filed. By contrast, the other two types of continuing applications, continuations and divisionals, add no new subject matter. They are often associated with less important patents and defensive strategies \citep{hegde2009continuations}. For our test, we focus on first patents, that is, patents that do not themselves stem from a continuing application but may be extended by one later. We compare those that are extended by at least one granted CIP with those that are never extended by a granted continuing application. Because CIPs and other continuing applications build on the original application and are often filed within a few years of it, the resulting patents typically fall within the five-year forward window used to calculate the CD index of the first patent. This is problematic because the applicant's own follow-on patents would then directly affect the CD index of the patents we compare. To avoid this, we recompute both measures without links between a patent and members of its own continuation family, that is, all granted US patents connected to it through continuations, continuations-in-part, or divisionals.\footnote{To identify continuation families, we use PATSTAT. For consistency with our other analyses, we include patents filed from 1990 onward, although PATSTAT records continuing applications only incompletely for US applications filed before 1993. Some patents filed 1990--1992 that we classify as first patents may therefore stem from a continuing application. However, the results remain virtually unchanged when we start the sample in 1993. When we exclude links within continuation families, the CD values of about 14\% of focal patents change, for both citation-based and semantic CD.} To compare first patents with and without later extensions, we estimate 
\begin{equation}\label{eq:cip}
D_{p} = \beta_1\, \text{CIP}_{p} + \beta_2\, \text{Cont}_{p} + \lambda_{ft} + \varepsilon_{p},
\end{equation}
where $D_{p}$ is the standardized disruption score of first patent $p$, calculated without family links. The indicator $\text{CIP}_{p}$ equals one if $p$ is later extended by at least one CIP, and $\text{Cont}_{p}$ equals one if it is extended only by continuations or divisionals. First patents without any later extension form the reference group. As in the previous two tests, we include technology-field-by-filing-year fixed effects, $\lambda_{ft}$, and two-way cluster standard errors by the first-listed assignee and filing year.

As Figure~\ref{fig:cip} shows, first patents that are later extended by a CIP have, on average, a semantic CD that is 0.11 standard deviations higher than that of first patents without later extensions. For first patents extended only by continuations or divisionals, the difference is 0.07 standard deviations.\footnote{We do not include EDM, because we use the scores released by \citet{kim2026} rather than recomputing them, and we therefore cannot exclude family links.} By contrast, the citation-based CD of both groups is significantly lower than that of first patents without later extensions, by 0.15 and 0.06 standard deviations, respectively. When we compare first patents extended only by CIPs directly with those extended only by continuations or divisionals, semantic CD is higher by 0.02 standard deviations ($p=0.06$) and citation-based CD is lower by 0.08 standard deviations ($p<0.001$, Appendix~\ref{app:cip}). A direct test on first patents for which both measures are defined rejects that the coefficients of citation-based and semantic CD are equal ($p<0.001$, Appendix Table~\ref{tab:coefficient_gaps_econ}). This pattern holds with SBERT instead of Gemini and across similarity thresholds. It also holds when we compare patents of the same assignee, for patents with at least one predecessor, without $N_R$, with at least five predecessor links \citep{bornmann2020}, and in filing periods before and after the 1995 patent reform, which reduced the use of continuing applications \citep{hegde2009continuations} (1990--1994, 1995--2001, and 2002--2013, Appendix~\ref{app:cip}).\footnote{Unlike for market value and firm age, adding the semantic links to the citation network moves this association toward zero by about as much as adding a similar number of randomly reassigned links (Appendix Figure~\ref{fig:added_links}). A possible reason is that first patents later extended by a CIP cite particularly many patents that are not semantic predecessors (Figure~\ref{fig:citation_lists}), and adding links does not remove these citations. When we instead cap all reference lists at five citations, the association becomes significantly positive (Appendix Figure~\ref{fig:capped_lists}).} 

\begin{figure}[ht!]\caption{Continuations-in-part and disruption}\label{fig:cip} \centering\captionsetup{justification=centering} \includegraphics[width=0.85\linewidth,keepaspectratio]{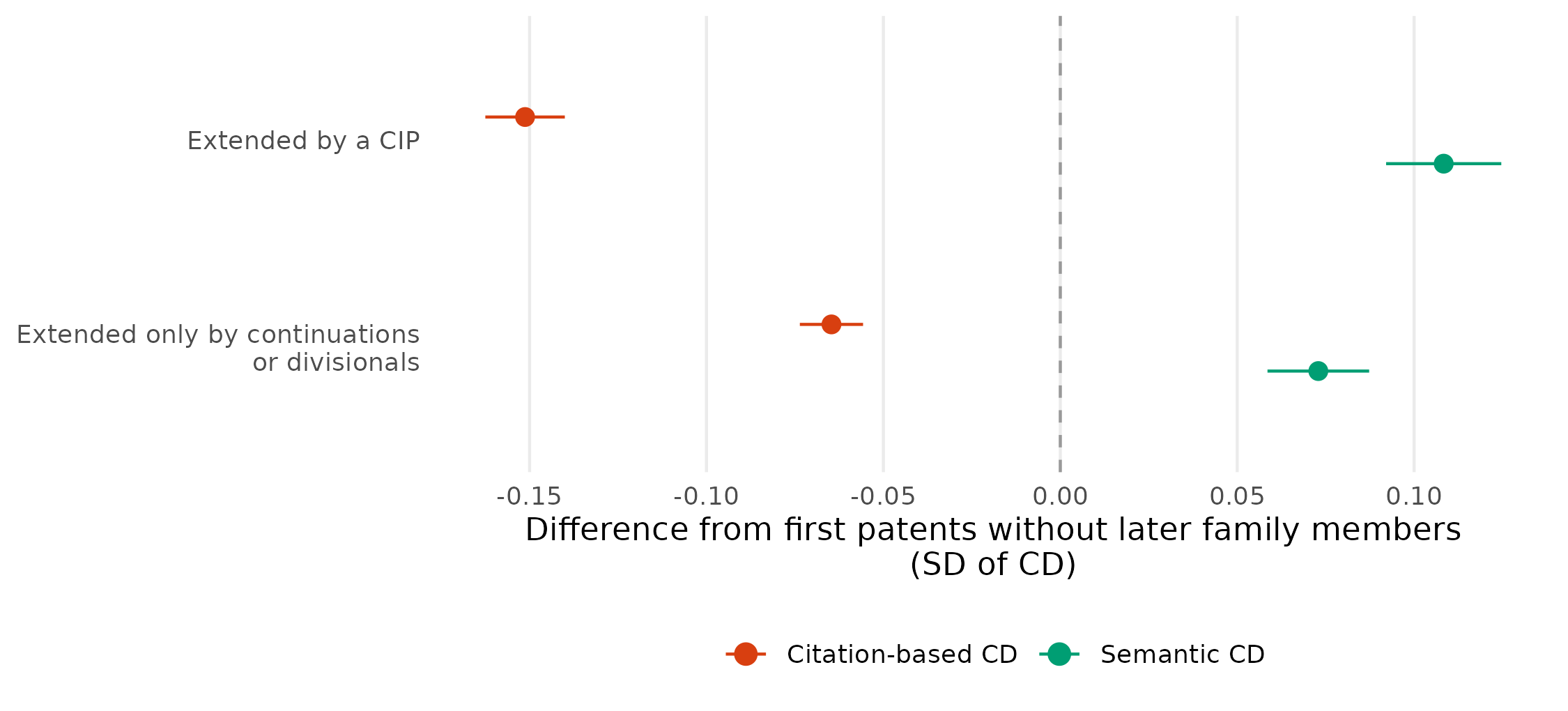}\par\vspace{0.5cm} \begin{minipage}[b]{\textwidth} \footnotesize \emph{Notes.} The figure shows estimates of $\beta_1$ and $\beta_2$ from Equation~\eqref{eq:cip} for each measure. The coefficient $\beta_1$ captures the difference in disruption between first patents later extended by at least one granted CIP and first patents without later extensions. The coefficient $\beta_2$ captures the corresponding difference for first patents extended only by continuations or divisionals. Error bars show 95\% confidence intervals based on standard errors two-way clustered by first-listed assignee and filing year. First patents are patents filed 1990--2013 that do not themselves stem from a continuing application. Both measures are recomputed without links between a patent and members of its own continuation family. Filled points are statistically significant at the 5\% level, hollow points are not. \end{minipage} \end{figure}

In sum, semantic CD meets all three expectations. It is positively associated with market value, it rates patents of new firms as more disruptive than those of established firms, and it rates patents later extended by a CIP as more disruptive than patents without later extensions. Citation-based CD yields the opposite pattern in all three comparisons, as does EDM in the two we can assess.

\begin{figure}[ht!]\caption{Rankings of honored inventions}\label{fig:nihf}
\centering\captionsetup{justification=centering}
\includegraphics[width=0.65\linewidth,keepaspectratio]{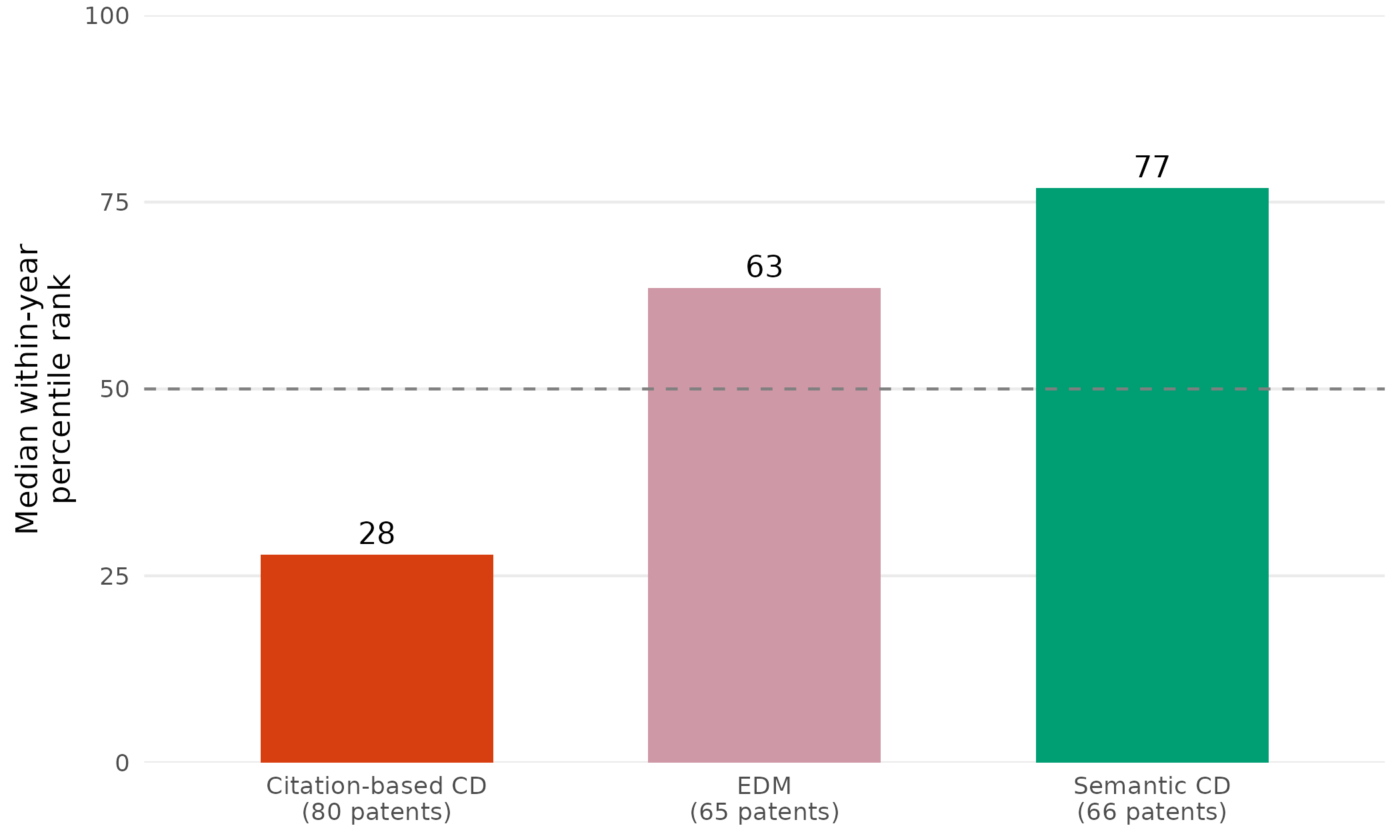}\par\vspace{0.5cm}
\begin{minipage}[b]{\textwidth}
\footnotesize
\emph{Note.} The figure reports the median within-year percentile ranks of the patents that the National Inventors Hall of Fame (NIHF) lists for its inductees, as compiled by \citet{guo2026}, under citation-based CD, semantic CD, and EDM. The sample contains 80 utility patents filed 1990--2013, with defined scores for 66 under semantic CD, 65 under EDM, and 80 under citation-based CD.
\end{minipage}
\end{figure}

\paragraph{Honored inventions.} As a complementary check, we examine whether the measures recognize inventions that are widely regarded as important. For this, we use the patents that the National Inventors Hall of Fame (NIHF) lists for its inductees, as compiled by \citet{guo2026}.\footnote{We use release v1.2.0 from \url{https://doi.org/10.5281/zenodo.22157727}.} Restricting this list to utility patents filed between 1990 and 2013 leaves 80 patents. For each measure, we compute the percentile rank of these patents among all focal patents filed in the same year. As Figure~\ref{fig:nihf} shows, the median percentile rank is 77 under semantic CD, 63 under EDM, and 28 under citation-based CD. Thus, in line with the three previous tests, the NIHF patents rank high under semantic CD and low under citation-based CD. However, given the small and selective set of inventions, we treat this comparison as an indication rather than as sufficient evidence.

\paragraph{Relationship with the Kelly breakthrough index.} Finally, we turn from plausibility to a more general concern. Because semantic CD is built from patent text, it could largely capture the same information as existing text-based measures. A comparison with the text-based breakthrough index of \citet{kelly2021} shows that the two measures differ substantially.\footnote{For this comparison, we use our baseline Gemini model. Appendix~\ref{sec:kelly} reports the full estimates and discusses the conceptual differences in more detail. It also shows that semantic CD is only weakly associated with the Kelly index for all embedding models and similarity thresholds, and it reports the corresponding associations for citation-based CD and EDM.} Conceptually, the Kelly index aims to identify breakthrough inventions by combining novelty relative to earlier inventions with subsequent technological influence. Semantic CD instead asks whether an invention redirects subsequent technological development away from its predecessors. Because an invention can be influential and still reinforce existing technological trajectories, the two measures capture different aspects of technological change.

The question is, however, whether this conceptual difference is also reflected in the data. We first compare how the two measures rank patents. Their Spearman rank correlation is only 0.09 (Appendix Table~\ref{tab:valid_corr}). In addition, we examine whether semantic CD explains patent market value beyond the Kelly index. All market-value regressions use the same patents, namely those for which market value and all three measures are available. On its own, the Kelly index is positively and significantly associated with market value. When we add semantic CD, the coefficient of the Kelly index becomes smaller and is no longer statistically significant. The coefficient of semantic CD, by contrast, is almost the same as without the Kelly index and remains statistically significant. Lastly, we also add citation-based CD, which on its own is negatively associated with market value. With all three measures included, the coefficients of citation-based CD and semantic CD are almost the same as when each is included alone (Appendix Table~\ref{tab:horserace}). This shows that semantic CD contains information about patent value that the Kelly index does not capture, consistent with the conceptual difference described above.

\section{R\&D organization and disruptiveness}\label{sec:revisit}

The results in Section~\ref{sec:validation} suggest that semantic CD is the more plausible measure of disruption, because it meets all three expectations that we test and citation-based CD meets none of them. This raises the question of whether findings obtained with citation-based CD also hold under semantic CD. We examine this question for two prominent findings on the organization of R\&D. Studies using citation-based CD find that small and co-located teams produce more disruptive inventions \citep{wu2019,frey2023}. Unlike for the three expectations in Section~\ref{sec:validation}, theory makes no clear prediction on how team size or collaboration distance relates to disruption. The results in this section therefore show whether conclusions change with the measure, not which measure is more plausible. We also add a new analysis of inventors who move between countries, in particular into the United States, for two reasons. First, the international mobility of inventors is itself an aspect of how R\&D is organized. Second, because inventors tend to cite prior art from the country in which they live and work \citep{jaffe1993,bacchiocchi2010}, they may change their citation practices after a move. This allows us to observe how citation-based and semantic CD respond to such a change for the same inventors. Unlike examiners, who are often assigned by serial number rather than by content, inventors choose whether and when to move, so this analysis complements rather than replaces the examiner analysis in Section~\ref{sec:examiner}.\footnote{Appendix Figure~\ref{fig:with_predecessors} repeats all analyses for patents with at least one predecessor in the respective network. Patents without predecessors receive a CD value of $+1$ as soon as a later patent is linked to them. In each subsection, we briefly discuss whether the results change without these patents.}

\subsection{Team size}\label{sec:teamsize}

\citet{wu2019} calculate the CD index for patents using only applicant-added citations and find a negative association between team size and disruption. To keep our setup as close as possible to theirs, we also show citation-based CD calculated only from applicant-added citations (Appendix Section~\ref{sec:team_size_data}). To compare patents of the same inventor across different team sizes, we estimate

\begin{equation}
D_{pi} = \sum_{k=2}^{10} \beta_k\, \mathbbm{1}\{\text{TeamSize}_p = k\}
          + \alpha_i + \lambda_{ft} + \varepsilon_{pi},\label{eq:team}
\end{equation}

where $D_{pi}$ is the standardized disruption score of patent $p$ associated with inventor $i$. The indicators $\mathbbm{1}\{\text{TeamSize}_p=k\}$ represent team-size categories from two to ten inventors. Single-inventor patents form the reference group. The terms $\alpha_i$ and $\lambda_{ft}$ denote inventor and technology-field-by-filing-year fixed effects, respectively. Because each inventor-patent pair is one observation, a patent with $k$ inventors enters the sample $k$ times. We therefore cluster standard errors in two ways, by inventor and by patent.

\begin{figure}[!ht]\caption{Team size and disruption}\label{team_size_main}
\centering\captionsetup{justification=centering}
\includegraphics[width=0.65\linewidth,keepaspectratio]{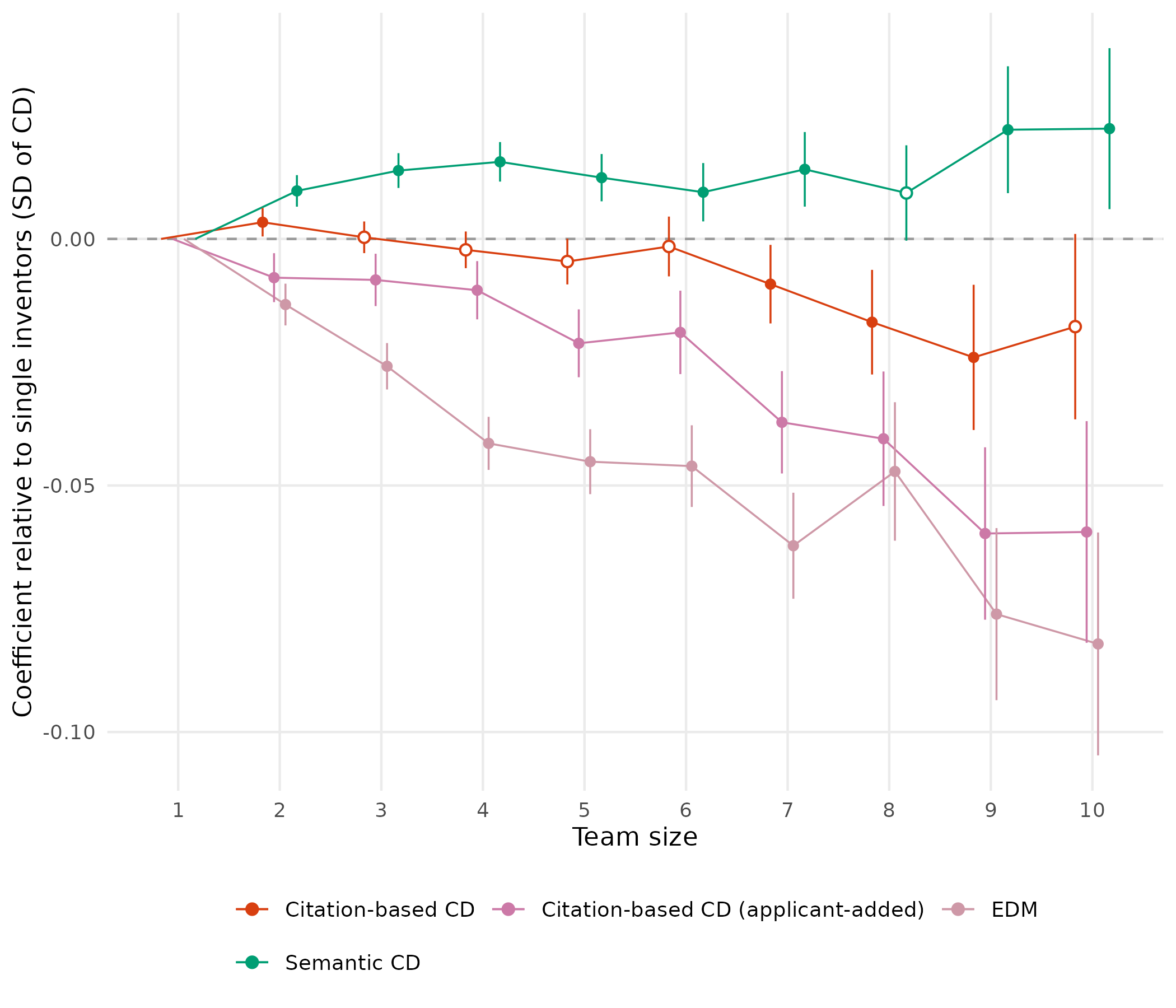}\par\vspace{0.5cm}
\begin{minipage}[b]{\textwidth}
\footnotesize
\emph{Notes.} The figure shows estimates of $\beta_k$ from Equation~\eqref{eq:team} for each disruption measure. For the same inventor, $\beta_k$ captures the difference in disruption between patents filed in a team of $k$ inventors and patents filed alone. Error bars show 95\% confidence intervals based on standard errors two-way clustered by inventor and patent. Each disruption measure is standardized to mean zero and unit standard deviation within its estimation sample. Filled points are statistically significant at the 5\% level, hollow points are not. The applicant-only citation series covers filing years 2002--2013.
\end{minipage}
\end{figure}

As Figure~\ref{team_size_main} shows, under citation-based CD, both with applicant-only and with all citations, as well as under EDM, disruption generally declines as team size increases, although only weakly when all citations are used. By contrast, under semantic CD, team patents are more disruptive than patents filed alone. As we discuss at the end of this subsection, this advantage depends on patents without semantic predecessors. The difference between the measures also holds when we take into account only inventor--patent observations for which both measures are defined (Appendix Table~\ref{tab:common_sample_revisit}), and joint tests on these observations reject equality of the nine team-size coefficients between semantic CD and both versions of citation-based CD ($p<0.001$, Appendix Table~\ref{tab:coefficient_gaps_revisit}). 

To check whether this difference is robust, we vary the citation measure (all citations), the embedding model (SBERT and Qwen), the Gemini threshold, and, with applicant-added citations, the forward window (ten years), the CD formula (without $N_R$), and the number of predecessor links required (at least five) (Appendix Figure~\ref{team_size_robust}). Under semantic CD, no specification shows a statistically significant penalty for larger teams, and in most specifications, team patents are significantly more disruptive than patents filed alone, although not always for the largest teams. By contrast, under citation-based CD, the large-team penalty depends mainly on which citations enter the index. With applicant-added citations, it is pronounced for both forward windows and even larger for the other variants of the formula, namely about twice as large when at least five predecessor links are required and about three times as large without $N_R$. With all citations, that is, including those added by examiners, the large-team penalty is instead weak.

Research on breakthrough innovation, which measures a related but distinct concept, also finds an advantage for teams. It shows that teams are more likely than single inventors to produce breakthroughs \citep{singh2010} and that their patents rank higher on the text-based breakthrough index of \citet{kelly2021} \citep{yang2025}. In contrast, the negative association under citation-based CD may reflect citation practices that are unrelated to the invention, which we discuss further in Section~\ref{sec:mechanism}.

The advantage of teams under semantic CD, however, depends on patents without semantic predecessors. Larger teams file such patents more often, also when we compare patents of the same inventor.\footnote{In the team-size sample, 6.9\% of inventor--patent observations have no semantic predecessor. For the same inventor, this share is about one percentage point higher for teams of ten than for single inventors.} When we restrict the sample to patents with at least one predecessor in the respective network, the semantic CD coefficients are close to zero for small teams and negative for some larger teams (Appendix Figure~\ref{fig:with_predecessors}). Even so, the large-team penalty remains considerably weaker under semantic CD than under applicant-only citation-based CD, with coefficients about half as large.

\subsection{Collaboration distance}\label{sec:distance}

\citet{frey2023} find that geographically dispersed teams, which they call remote, produce less disruptive work than co-located teams, which they call on-site. We use their terms in the following analyses. Following their design, we classify a patent as on-site when all inventors are located in the same city and country, and as remote when inventor locations span multiple cities (Appendix Section~\ref{sec:distance_data}). Unlike \citet{frey2023}, whose main analysis uses an indicator for whether CD is positive, we follow our other analyses and use standardized CD values. We report results with their indicator as a robustness check. To compare remote and on-site patents of the same inventor, we estimate

\begin{equation}
D_{pi} = \beta\,Remote_{p} + \alpha_i + \lambda_{ft} + \varepsilon_{pi},\label{eq:remote}
\end{equation}

where $D_{pi}$ is the standardized disruption score of patent $p$ associated with inventor $i$. $Remote_p$ equals one for remote collaboration and zero for on-site collaboration. Single-inventor patents are excluded. The terms $\alpha_i$ and $\lambda_{ft}$ denote inventor and technology-field-by-filing-year fixed effects, respectively. As in the team-size analysis, each inventor-patent pair is one observation, and we cluster standard errors in two ways, by inventor and by patent.

\begin{figure}[ht!]\caption{Remote collaboration and disruption}\label{dist_coarse_main}
\centering\captionsetup{justification=centering}
\includegraphics[width=0.75\linewidth,keepaspectratio]{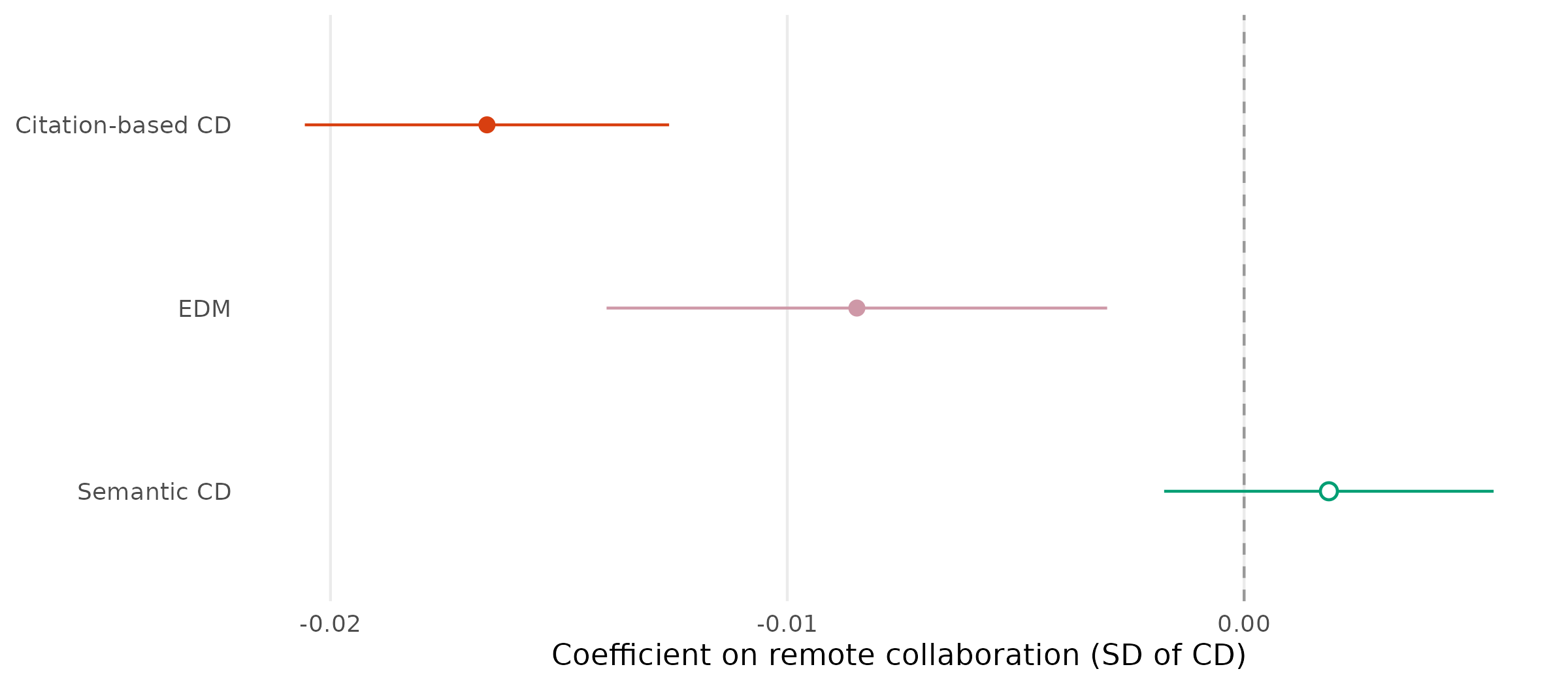}\par\vspace{0.5cm}
\begin{minipage}[b]{\textwidth}
\footnotesize
\emph{Notes.} The figure shows estimates of $\beta$ from Equation~\eqref{eq:remote} for each disruption measure. For the same inventor, $\beta$ captures the difference in disruption between remote and on-site patents. Error bars show 95\% confidence intervals based on standard errors two-way clustered by inventor and patent. Each disruption measure is standardized to mean zero and unit standard deviation within its estimation sample. Filled points are statistically significant at the 5\% level, hollow points are not.
\end{minipage}
\end{figure}

As Figure~\ref{dist_coarse_main} shows, citation-based CD and EDM are significantly negatively associated with remote collaboration, whereas the semantic CD estimate is statistically indistinguishable from zero. This distinct pattern also holds when we take into account only inventor--patent observations for which both measures are defined (Appendix Table~\ref{tab:common_sample_revisit}), where a direct test rejects equality of the citation-based and semantic CD coefficients ($p<0.001$, Appendix Table~\ref{tab:coefficient_gaps_revisit}).\footnote{Following \citet{frey2023}, we also account for team size by adding the number of inventors. Then, the citation-based and semantic CD coefficients keep the signs and significance levels of the baseline estimates, but the EDM coefficient is no longer statistically significant (Appendix Figure~\ref{fig:distance_robust}).}

To check whether these diverging results are robust, we vary the citation measure (applicant-only citations), the embedding model (SBERT and Qwen), the Gemini threshold, the forward window (ten years), the CD formula (without $N_R$), and the number of predecessor links required (at least five, \citealp{bornmann2020}). Across these specifications, citation-based CD remains significantly negatively associated with remote collaboration, whereas semantic CD shows no significant negative association in 13 of the 14 specifications (Appendix Figure~\ref{fig:distance_robust}). The exception is semantic CD calculated with Gemini embeddings at a threshold of 0.910, with a statistically significant negative coefficient of $-0.003$, compared with $-0.017$ under citation-based CD. However, this estimate should be interpreted with caution, because the threshold of 0.910 produces our least technologically coherent network and links many patents that are only loosely related (Appendix Table~\ref{tab:ipc_coclass}). In contrast, the Qwen specifications even show significantly positive associations.
The contrast between citation-based and semantic CD also holds when we restrict the sample to patents with at least one predecessor in the respective network (Appendix Figure~\ref{fig:with_predecessors}).\footnote{When we use an indicator for whether a patent has a positive CD, as \citet{frey2023} do in their main analysis, citation-based CD is negatively associated with remote collaboration in all four specifications (Appendix Table~\ref{tab:distance_binary}). The association is statistically significant in three of them, the exception being the full sample without the team-size control. Semantic CD shows no statistically significant association in any of the four specifications.}

Beyond the binary distinction between on-site and remote collaboration, we also analyze whether the distance between inventors matters (Appendix Figure~\ref{fig:distance_bins}). Using distance classes confirms the pattern. Under citation-based CD, the association is significantly negative for teams whose inventors are up to 200~km or more than 600~km apart, and it is largest beyond 1,500~km. Under semantic CD, no distance class shows a significantly negative coefficient.
Without inventor fixed effects, the associations become much larger for both measures. Citation-based CD is then significantly negative and semantic CD significantly positive in every distance class, and the semantic association even increases with distance. Because inventor fixed effects account for stable differences between inventors, much of the association without them appears to reflect who collaborates remotely rather than the effect of remote collaboration itself.

\subsection{International mobility of inventors}\label{sec:movers}

Our third analysis concerns inventors who move between countries.\footnote{Many of these moves are transfers within multinational firms. Among inventors with patents both before and after their move, about 28\% patent for the same firm on both sides of the move.} \citet{prato2025} shows that inventors who move between Europe and the United States patent more after the move. She uses patent counts rather than citations as her main measure, arguing that citations may be collected differently in different locations. The same concern applies to citation-based CD. Among USPTO patents with semantic predecessors, inventor teams located entirely in the United States list 28.1 backward citations on average, compared with 10.4 for teams located entirely outside it, and their citations capture 11.1\% rather than 5.2\% of their semantic predecessors (Appendix Section~\ref{sec:recall_data}). As Appendix Table~\ref{tab:tech_recall} and Appendix Figure~\ref{source_geo} show, the latter difference appears in every technology field and for both applicant-added and examiner-added citations. We therefore ask whether inventors produce more disruptive inventions after they move, and whether the answer depends on the measure.

Moves into the United States are the clearest test of whether citation practices affect citation-based CD. Because inventors tend to cite prior art from the country in which they live and work, they are likely to list more USPTO patents after such a move, even for comparable inventions. This increase stems from citation practices rather than from the inventions themselves, and it lowers citation-based CD, as the examiner analysis shows. A move can also change the inventions themselves, for example through new colleagues, employers, or resources. Such changes affect both measures. A change in citation practices, by contrast, affects only citation-based CD. We therefore expect citation-based CD to rise less or fall more than semantic CD after a move into the United States.

For each inventor who moves, we use the first observed international move and compare patents filed within five years before and after it, dating the move by the filing date of the inventor's first patent in the destination country. We keep only patents on which the inventor's own address lies in the origin country before the move and in the destination country after it (Appendix Section~\ref{sec:mover_data}).\footnote{When we use all observed international moves of each inventor, the coefficients for moves into the United States remain negative for citation-based CD and EDM and positive for semantic CD (Appendix Section~\ref{sec:mover_data}).} We distinguish moves into the United States, out of the United States, and between non-US countries. To compare the same inventors' patents before and after a move, we estimate

\begin{equation}
D_{pi} =
\sum_{d \in \mathcal{D}} \gamma_d
\bigl(\text{Post}_{pi} \times \mathbbm{1}\{\text{MoveType}_i=d\}\bigr)
+ \alpha_i + \lambda_{ft} + \varepsilon_{pi},\label{eq:mover}
\end{equation}

where \(\mathcal{D}\) contains these three move directions. Within the event window, \(\text{Post}_{pi}\) equals one for patents filed on or after the move date and zero for patents filed before it. Because the model includes inventor fixed effects, each coefficient $\gamma_d$ compares patents of the same inventors before and after a move in direction $d$. As in the team-size and distance analyses, each inventor--patent pair is one observation, and the outcome, the fixed effects, and the clustering of standard errors are the same. A move may coincide with changes in research topics, collaborators, or institutional affiliation, so the estimates do not isolate the causal effect of relocation.
 
\begin{figure}[ht!]\caption{Within-inventor disruption changes after cross-border moves}\label{fig:mover_results_plot_main}
\centering\captionsetup{justification=centering}
\includegraphics[width=0.8\linewidth,keepaspectratio]{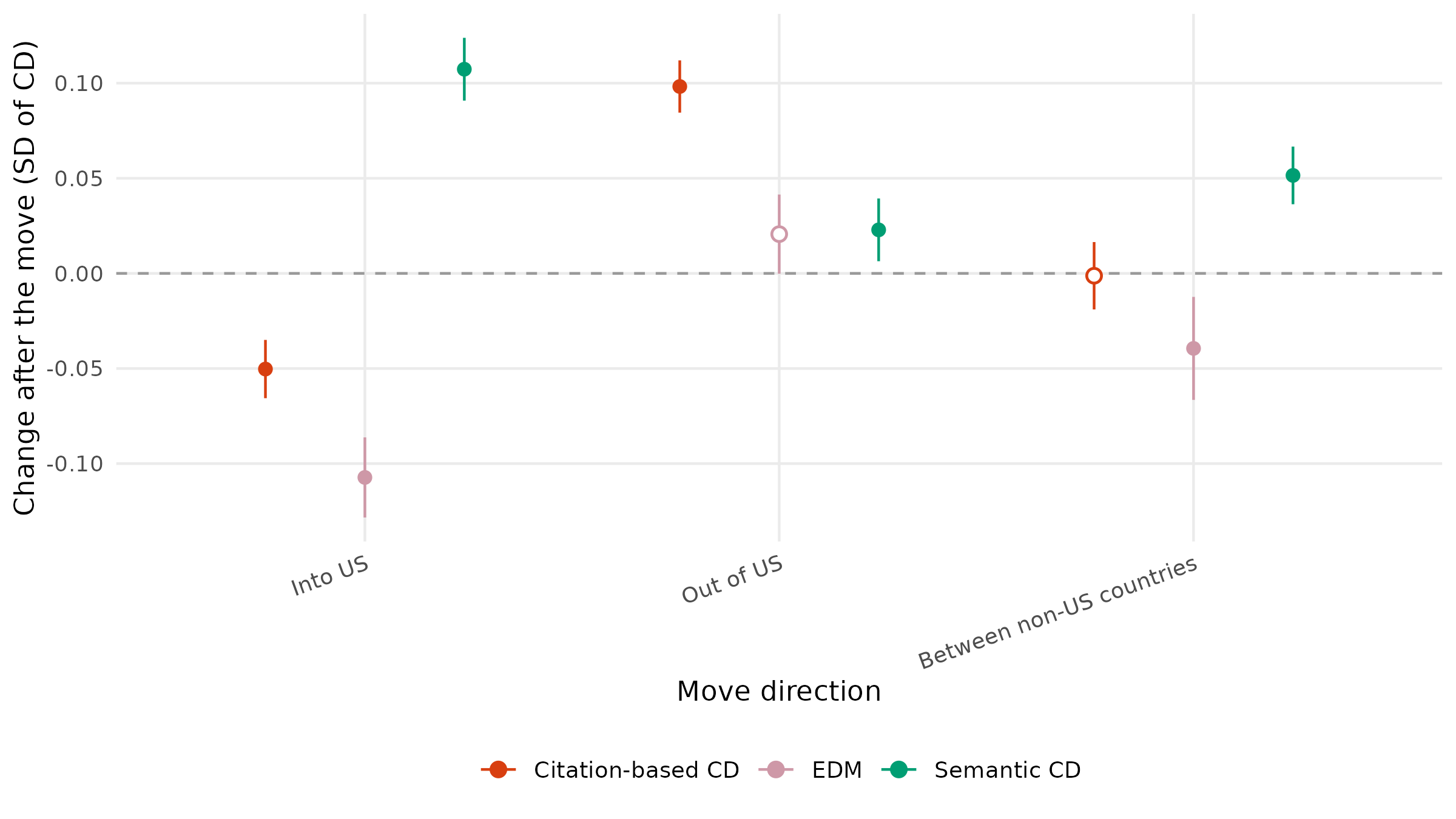}\par\vspace{0.5cm}
\begin{minipage}[b]{\textwidth}
\footnotesize
\emph{Notes.} The figure shows estimates of $\gamma_d$ from Equation~\eqref{eq:mover} for each disruption measure. For the same inventor, $\gamma_d$ captures the change in disruption after a move in direction $d$. Error bars show 95\% confidence intervals based on standard errors two-way clustered by inventor and patent. The sample includes patents filed within five years before and after the inventor's first observed cross-border move. Each disruption measure is standardized to mean zero and unit standard deviation within its estimation sample. Filled points are statistically significant at the 5\% level, hollow points are not.
\end{minipage}
\end{figure}

Figure~\ref{fig:mover_results_plot_main} reports the results. After international moves in all three directions, the semantic CD of an inventor's patents increases. For patents with at least one semantic predecessor, the increase remains statistically significant only after moves into the United States (Appendix Figure~\ref{fig:with_predecessors}). In contrast, citation-based CD declines after moves into the United States, increases after moves out, and shows no statistically significant change after moves between non-US countries. Like citation-based CD, EDM declines after moves into the United States. It also declines after moves between non-US countries and shows no significant change after moves out. After moves into the United States, both citation-based measures fall and semantic CD rises, as we expect if citation practices change with the move.\footnote{Direct tests confirm that the change in semantic CD exceeds the change in citation-based CD after moves into the United States and is smaller after moves out of the United States (Appendix Table~\ref{tab:coefficient_gaps_revisit}).} The answer to our question thus depends on the measure. Semantic CD suggests that inventors produce more disruptive inventions after moving into the United States, whereas citation-based CD suggests the opposite.

In the appendix, we report robustness tests. They show that the opposite changes in semantic and citation-based CD after moves into the United States persist across alternative specifications and with event windows of three, five, and seven years, although their magnitudes and precision vary. By contrast, the increase in semantic CD is smaller after moves out of the United States. Nevertheless, it remains positive across these specifications and event windows, although it is statistically significant in only some of them.\footnote{We examine applicant-only citation CD, ten-year forward windows, the specification without $N_R$, at least five predecessor links, alternative embedding models, and nearby Gemini thresholds (Appendix Figures~\ref{fig:mover_robust} and~\ref{fig:mover_window}). The opposite changes also persist for inventor--patent observations for which both measures are defined (Appendix Table~\ref{tab:common_sample_revisit}), when we use all observed moves of each inventor, and when we exclude the move year (Appendix Section~\ref{sec:mover_data}).}

Taken together, citation-based and semantic CD disagree on all three aspects of R\&D organization we examine. Part of the semantic CD results depends on patents without semantic predecessors, but the difference to citation-based CD still persists when we exclude them, most clearly after moves into the United States (Appendix Figure~\ref{fig:with_predecessors}). As the results in this section already suggest, the disagreement may reflect citation practices that differ across these groups but are unrelated to the inventions themselves. In the next section, we examine this possibility more directly.

\let\keptbarrier\FloatBarrier\let\FloatBarrier\relax
\section{Citation practices as a source of divergence}\label{sec:mechanism}
\let\FloatBarrier\keptbarrier

Section~\ref{sec:examiner} shows that citation practices can affect measured disruption independently of the invention itself. We now examine whether systematic differences in how applicants cite prior work help explain why citation-based and semantic CD yield different conclusions in Sections~\ref{sec:validation} and~\ref{sec:revisit}. Applicants may cite patents that are technologically distant from the focal invention or omit technologically close ones. Both choices matter because citation-based CD counts a later patent as consolidating if it cites both the focal patent and at least one patent on its reference list \citep{funk2017}. Applicants who cite more distant patents or omit fewer close ones give later patents more opportunities to meet this condition, potentially lowering citation-based CD for groups that cite more broadly.

To examine this, consider an ideal reference list that contains all earlier patents one would cite if citations captured only technological closeness to the focal patent. An actual reference list can deviate from it in two ways. It may include patents that are not technologically close, and it may leave out patents that are. We approximate the ideal list by the focal patent's semantic predecessors, that is, earlier patents whose abstracts reach our baseline similarity threshold of 0.920 with that of the focal patent. Because applicants can only cite patents that are already public, we keep only those first published at the USPTO before the focal patent's grant date (Appendix Section~\ref{sec:recall_data}). We measure the first deviation (including patents that are not technologically close) by the number of citations added by the applicant that are not semantic predecessors. We measure the second (leaving out patents that are close) by the share of semantic predecessors that the applicant cites. A higher share thus means that fewer close patents are left out. We focus here on citations added by applicants, because examiners receive applications nearly at random (Section~\ref{sec:examiner}), so systematic differences in citation practices between the groups we compare should arise from applicants rather than from examiners. Consistent with this, the number of citations added by examiners differs little between these groups.\footnote{On average, examiners add about six citations per patent and applicants between 10 and 28, depending on the sample. Between the groups we compare, the number of citations added by examiners differs by at most about half a citation, whereas the number added by applicants differs by 2.3 to 19.4 citations.} This analysis uses only patents granted from 2002 onward, because only since then does the USPTO provide information on who added a citation. We regress both measures on the group variables of Sections~\ref{sec:validation} and~\ref{sec:revisit}, using the same fixed effects as there. We add examiner fixed effects, so that the comparisons hold the examiner's own citation practice constant.

\begin{figure}[ht!]\caption{Reference lists and semantic predecessors across groups}\label{fig:citation_lists} \centering\captionsetup{justification=centering} \includegraphics[width=0.95\linewidth,keepaspectratio]{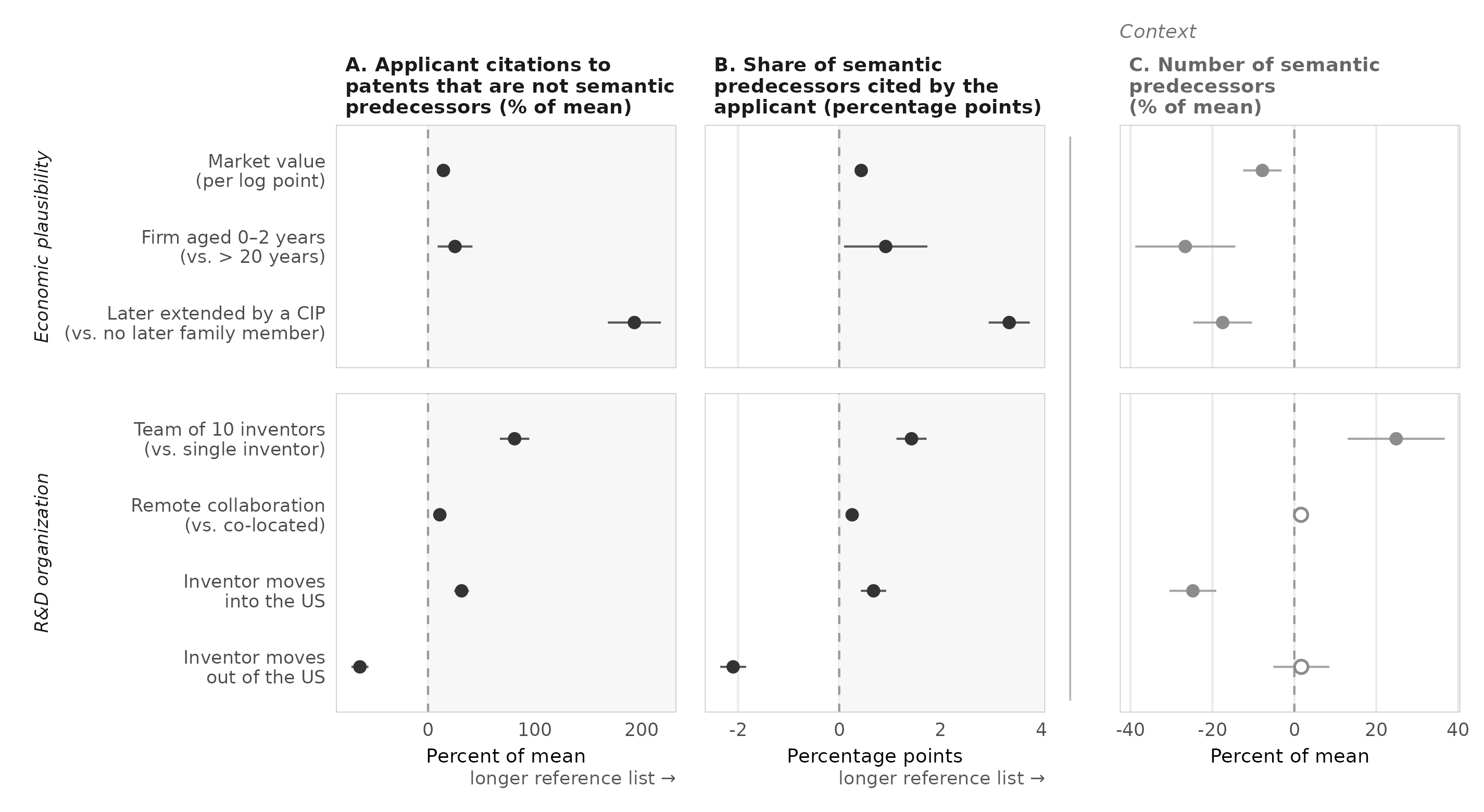}\par\vspace{0.5cm} \begin{minipage}[b]{\textwidth} \footnotesize \emph{Notes.} The figure shows coefficients from regressions of three outcomes on the group variables of Sections~\ref{sec:validation} (upper block) and~\ref{sec:revisit} (lower block), with 95\% confidence intervals. Some confidence intervals are narrower than the markers. The outcomes are the number of citations added by the applicant to patents that are not semantic predecessors of the focal patent (Panel A), the share of the focal patent's semantic predecessors that the applicant cites (Panel B), and the number of semantic predecessors (Panel C). Semantic predecessors are patents first published at the USPTO before the focal patent's grant date whose abstracts reach a Gemini similarity of at least 0.920 with that of the focal patent. The label of each row gives the comparison group in parentheses. For moves, the comparison is between patents of the same inventor before and after the move, and for market value, the coefficient refers to one log point. Because the comparisons differ in scale, magnitudes can be compared within but not across rows. All models use the fixed effects of the respective section and add examiner fixed effects. Standard errors are clustered in the same way as in Sections~\ref{sec:validation} and~\ref{sec:revisit}. Of our patents filed 1990--2013, the sample includes only those granted from 2002 onward, because only for these does the USPTO record whether the applicant or the examiner added a citation. Filled points are statistically significant at the 5\% level, hollow points are not. \end{minipage} \end{figure}

Figure~\ref{fig:citation_lists} shows that both deviations differ systematically between the groups we compare. As Panel A shows, applicants cite more patents that are not semantic predecessors if their patents have a higher market value, come from young firms, are later extended by a CIP, are filed by larger or remote teams, or are filed after a move into the United States. As one would expect if citation practices contribute to the divergence, these are exactly the patents that, relative to their comparison groups, appear less disruptive under citation-based CD than under semantic CD. As Panel B shows, these applicants also cite a larger share of the semantic predecessors and thus leave out fewer close patents. All of these differences are statistically significant. These differences likely reflect how applicants search for and cite prior art. For example, applicants may cite more patents that are not technologically close because their inventors have broader knowledge, and they may leave out fewer close patents because they search more extensively. Strategic considerations can affect both deviations as well \citep{sampat2010}. Both differences give the focal patent more predecessors and therefore tend to lower citation-based CD. If an invention builds on more prior work, a lower value is informative. If applicants merely search or cite differently, however, it reflects a bias, as the examiner test in Section~\ref{sec:examiner} shows for citations that are unrelated to the invention. One objection is that these differences only reflect how crowded the technological neighborhood of a patent is. Panel C shows that this is unlikely. Patents with higher market value, patents of young firms, patents later extended by a CIP, and patents filed after a move into the United States have fewer semantic predecessors than their comparison patents, yet their applicants cite more patents that are not semantic predecessors. Only patents of larger teams have significantly more semantic predecessors, so for them, a more crowded neighborhood may explain part of the difference.

The reverse holds for inventors who move out of the United States, whose patents show a higher citation-based CD after the move. In line with our reasoning, their reference lists contain 64\% fewer patents that are not semantic predecessors and cite a 2.1 percentage points smaller share of the semantic predecessors, as the last rows of Panels A and B show.

The evidence in Figure~\ref{fig:citation_lists} relies on semantic predecessors and is thus not independent of semantic CD. We therefore add an exercise that does not use semantic links. We randomly cap all reference lists, including those of later patents, at the same length and recompute citation-based CD on the capped lists.\footnote{A similar question arises for scientific papers, where recent work debates whether the negative association between team size and citation-based disruption reflects the length of reference lists \citep{huang2026,lin2026teams}.} If longer lists in some groups reflect citation practices, capping removes these differences and should move citation-based CD toward semantic CD. As Appendix Figure~\ref{fig:capped_lists} shows, this is the case in every comparison, and the tighter the cap, the stronger the shift. At a cap of five citations, the associations with team size, remote collaboration, firm age, and extension by a CIP reverse sign. The association with market value shrinks from $-0.19$ without a cap to $-0.07$ with a cap of five but remains negative. In every comparison, the shift is larger when we cap the lists of all patents than when we cap only those of the focal patents. This indicates that the reference lists of later patents matter as well, because longer lists make it more likely that a later patent cites both the focal patent and one of its predecessors. The exercise has two limitations. First, list length may also reflect the invention itself, for example how much it builds on earlier patents, and capping removes this information as well. This may explain why, for teams of ten, the estimate with a cap of five (0.13) even exceeds the one under semantic CD (0.02). Second, capping removes citations at random, including those that belong on the ideal list. Despite these limitations, the exercise shows that the results under citation-based CD depend strongly on the length of reference lists. However, it does not show how much of this dependence reflects citation practices rather than the inventions themselves.

Semantic CD is not affected by either deviation from the ideal list, because it identifies the predecessors and later patents of a focal patent from patent texts rather than from the references that applicants and examiners choose to list. However, this does not make semantic CD free of measurement error. Patent texts are also written by applicants and their attorneys, and drafting practices may affect semantic similarity, for example through standardized language in some fields or the translation of texts by applicants outside the United States. Nevertheless, such effects do not seem to drive our results, because the findings of Section~\ref{sec:revisit} persist under semantic CD when we compare only patents filed by the same law firm, which takes drafting practices into account.\footnote{Appendix Table~\ref{tab:lawfirm_fe} repeats these analyses with fixed effects for the first-listed law firm. As in Figure~\ref{fig:citation_lists}, the sample includes only patents granted from 2002 onward. Semantic CD remains significantly higher for teams of ten inventors and after moves into the United States and shows no significant association with remote collaboration.}

\section{Discussion and Conclusion}\label{sec:discussion}

Influential studies using citation-based CD find that small and co-located teams produce more disruptive inventions. We show that this conclusion depends on how the CD index identifies technological relationships between patents. To examine this, we propose semantic CD, which keeps the CD formula but replaces citation links with links based on the semantic similarity of patent abstracts. Our results indicate that semantic CD is a more credible measure of disruption than citation-based CD, because it behaves as theories of creative destruction and disruptive innovation predict. In particular, semantic CD is higher for more valuable patents, for patents of new firms, and for patents later extended by a continuation-in-part. Citation-based CD yields the opposite pattern in all three comparisons. We therefore re-examine the findings on small and co-located teams under semantic CD. Disruption is then higher for teams than for single inventors and does not differ significantly between geographically dispersed and co-located teams. In a new analysis, we also examine inventors who move to the United States, because such a move is likely to change their citation practices. After the move, their patents are more disruptive than before under semantic CD but less disruptive under citation-based CD. Together with our examiner and applicant analyses, this indicates that citation practices contribute to the differences between the measures.

For research that uses the CD index, our results offer two lessons. First, results based on the CD index depend strongly on the technological relationships used to calculate it. Variants of the formula, such as dropping $N_R$ or requiring at least five predecessor links \citep{bornmann2020}, do not change the direction of the differences between citation-based and semantic CD. Even EDM \citep{kim2026}, which calculates disruption in an entirely different way but also relies on citations, behaves mostly like citation-based CD. Second, patents without predecessors, for which CD equals $+1$ whenever they have at least one successor, can strongly affect results. In our analysis, they drive the positive association between team size and semantic CD. How to interpret such patents depends on the links. Under citation-based CD, the absence of predecessors often reflects missing data \citep{holst2026}. Under semantic CD, by contrast, it means that no earlier patent is sufficiently similar, so the index captures the novelty of an invention rather than the displacement of its predecessors. Whether such novel inventions should receive the maximum disruption value of $+1$ remains an open question. Until this question is resolved, we recommend that studies using the CD index report results with and without such patents. More generally, the number of predecessors affects both measures but has a different meaning. Under citation-based CD, it can reflect both the invention itself and how applicants and examiners cite. By contrast, under semantic CD, it shows how many similar patents already existed, regardless of how applicants and examiners cite.

Patents without predecessors also matter for the debate over whether technological disruption has declined over time \citep{park2023}. \citet{holst2026} show that excluding them substantially weakens the estimated decline, and \citet{macher2024} also find a much weaker decline once gaps in citation data are accounted for, but \citet{park2026reply} defend the original finding. Because semantic CD does not depend on citations, it could provide evidence that is not affected by gaps in citation data. However, long-run comparisons using patent text face challenges of their own. For example, patent texts can change over time for reasons unrelated to technology, as when a USPTO rule change in 2000 shortened abstracts \citep{uspto2000pbg}. Most of our main results hold before and after this change (Appendix Figure~\ref{fig:abstract_periods}), but a credible study of the decline would have to find a way to account for such changes. In addition, a growing stock of earlier patents makes similar predecessors more likely, even if the underlying rate of disruption stays constant. Our analyses control for technology field and filing year, which limits the influence of both issues but also removes the time trends that a study of the decline would examine. We therefore leave the investigation of a potential decline to future work.

We point to three main limitations of our approach. First, similarity between patent abstracts may partly reflect shared terminology or drafting conventions rather than technological relationships. The comparison within law firms in Section~\ref{sec:mechanism} suggests that this does not drive our results, but we cannot rule out that some semantic links reflect shared language rather than technological content. Second, applying semantic CD requires a similarity threshold that determines which pairs of patents count as linked. For our baseline analysis, we choose a threshold of 0.920, which balances coverage and technological coherence, and our main conclusions hold for nearby thresholds. Future research could examine whether an optimal threshold can be identified and whether, and if so how, it should vary across settings. Third, like the studies we revisit, our analyses of R\&D organization identify associations rather than causal effects. This limits what our results imply for how firms should organize R\&D, but not the comparison of the measures.

Despite these limitations, our findings have implications for the design and evaluation of R\&D policies. Consider a funding program that encourages collaboration across locations. Because applicants of geographically dispersed teams cite more broadly, an evaluation using citation-based CD could conclude that the program discourages disruptive innovation even if it has no such effect. Because semantic CD avoids this source of bias and agrees more closely with the predictions of economic theory, we recommend semantic CD as the main measure of patent disruptiveness and citation-based CD mainly to make results comparable with earlier studies. This applies especially when the characteristics under investigation, such as team size and inventor location, are likely to be systematically related to citation practices.

\clearpage
\noindent\textbf{Acknowledgments.} This research was supported by general funding from the Claudine und Hans-Heiner Zaeslin-Bustany-Stiftung. We used Claude and ChatGPT for coding and writing assistance.

\bigskip
\bibliographystyle{agsm}
\bibliography{literature}

@article{park2026reply,
  title={Reply to: Dataset artefacts can partially drive the measured decline in disruption},
  author={Park, Michael and Leahey, Erin and Funk, Russell J.},
  journal={Nature},
  volume={656},
  number={8127},
  pages={E14--E21},
  year={2026}}

@article{jaffe2000,
  title={Knowledge spillovers and patent citations: Evidence from a survey of inventors},
  author={Jaffe, Adam B and Trajtenberg, Manuel and Fogarty, Michael S},
  journal={American Economic Review},
  volume={90},
  number={2},
  pages={215--218},
  year={2000},
  publisher={American Economic Association}
}

@article{kim2026,
  title={Uncovering simultaneous breakthroughs with a robust measure of disruptiveness},
  author={Kim, Munjung and Kojaku, Sadamori and Ahn, Yong-Yeol},
  journal={Science Advances},
  volume={12},
  number={14},
  pages={eadx3420},
  year={2026}
}

@article{kuhn2020,
  title={Patent citations reexamined},
  author={Kuhn, Jeffrey and Younge, Kenneth and Marco, Alan},
  journal={The RAND Journal of Economics},
  volume={51},
  number={1},
  pages={109--132},
  year={2020},
  publisher={Wiley Online Library}
}

@article{aghion1992,
  title={A Model of Growth Through Creative Destruction},
  author={Aghion, Philippe and Howitt, Peter},
  journal={Econometrica},
  volume={60},
  number={2},
  pages={323--351},
  year={1992}
}

@article{aghion2015,
  title={Lessons from {Schumpeterian} Growth Theory},
  author={Aghion, Philippe and Akcigit, Ufuk and Howitt, Peter},
  journal={American Economic Review},
  volume={105},
  number={5},
  pages={94--99},
  year={2015},
  doi={10.1257/aer.p20151067}
}

@article{lee2025,
  title={Gemini embedding: Generalizable embeddings from {Gemini}},
  author={Lee, Jinhyuk and Chen, Feiyang and Dua, Sahil and Cer, Daniel and Shanbhogue, Madhuri and Naim, Iftekhar and {\'A}brego, Gustavo Hern{\'a}ndez and Li, Zhe and Chen, Kaifeng and Vera, Henrique Schechter and others},
  journal={arXiv preprint arXiv:2503.07891},
  year={2025}
}

@techreport{ganguli2026,
 title = "Spreading Out Across Expanding Idea Space",
 author = "Ganguli, Ina and Lin, Jeffrey and Meursault, Vitaly and Reynolds, Nicholas F",
 institution = "National Bureau of Economic Research",
 type = "Working Paper",
 series = "Working Paper Series",
 number = "35499",
 year = "2026",
 month = "July"
 }

@article{arts2018,
  title={Text matching to measure patent similarity},
  author={Arts, Sam and Cassiman, Bruno and Gomez, Juan Carlos},
  journal={Strategic Management Journal},
  volume={39},
  number={1},
  pages={62--84},
  year={2018},
  publisher={Wiley Online Library}
}

@article{funk2017,
  title={A dynamic network measure of technological change},
  author={Funk, Russell J and Owen-Smith, Jason},
  journal={Management Science},
  volume={63},
  number={3},
  pages={791--817},
  year={2017},
  publisher={INFORMS}
}

@article{park2023,
  title={Papers and patents are becoming less disruptive over time},
  author={Park, Michael and Leahey, Erin and Funk, Russell J},
  journal={Nature},
  volume={613},
  number={7942},
  pages={138--144},
  year={2023},
  publisher={Nature Publishing Group UK London}
}

@article{wu2019,
  title={Large teams develop and small teams disrupt science and technology},
  author={Wu, Lingfei and Wang, Dashun and Evans, James A},
  journal={Nature},
  volume={566},
  number={7744},
  pages={378--382},
  year={2019},
  publisher={Nature Publishing Group UK London}
}

@article{frey2023,
  title={Remote collaboration fuses fewer breakthrough ideas},
  author={Lin, Yiling and Frey, Carl Benedikt and Wu, Lingfei},
  journal={Nature},
  volume={623},
  number={7989},
  pages={987--991},
  year={2023}
}

@article{leibel2024,
  author   = {Leibel, Christian and Bornmann, Lutz},
  title    = {What do we know about the disruption index in scientometrics? {An} overview of the literature},
  journal  = {Scientometrics},
  doi      = {10.1007/s11192-023-04873-5},
  issn     = {1588-2861},
  number   = {1},
  pages    = {601--639},
  volume   = {129},
  year     = {2024},
}

@article{jaffe1993,
  title={Geographic Localization of Knowledge Spillovers as Evidenced by Patent Citations},
  author={Jaffe, Adam B and Trajtenberg, Manuel and Henderson, Rebecca},
  journal={The Quarterly Journal of Economics},
  volume={108},
  number={3},
  pages={577--598},
  year={1993},
  publisher={MIT Press}
}

@article{alcacer2006,
  title={Patent citations as a measure of knowledge flows: The influence of examiner citations},
  author={Alcacer, Juan and Gittelman, Michelle},
  journal={The Review of Economics and Statistics},
  volume={88},
  number={4},
  pages={774--779},
  year={2006},
  publisher={MIT Press}
}

@article{bacchiocchi2010,
  title={International Knowledge Diffusion and Home-bias Effect: Do {USPTO} and {EPO} Patent Citations Tell the Same Story?},
  author={Bacchiocchi, Emanuele and Montobbio, Fabio},
  journal={Scandinavian Journal of Economics},
  volume={112},
  number={3},
  pages={441--470},
  year={2010},
  doi={10.1111/j.1467-9442.2010.01614.x}
}

@article{hain2022,
  title={A text-embedding-based approach to measuring patent-to-patent technological similarity},
  author={Hain, Daniel and Jurowetzki, Roman and Buchmann, Tobias and Wolf, Patrick},
  journal={Technological Forecasting and Social Change},
  volume={177},
  pages={121559},
  year={2022},
  publisher={Elsevier}
}

@article{macher2024,
  title={Is there a secular decline in disruptive patents? {Correcting} for measurement bias},
  author={Macher, Jeffrey T and Rutzer, Christian and Weder, Rolf},
  journal={Research Policy},
  volume={53},
  number={5},
  pages={104992},
  year={2024},
  publisher={Elsevier}
}

@article{petersen2024,
  title={The disruption index is biased by citation inflation},
  author={Petersen, Alexander M and Arroyave, Felber and Pammolli, Fabio},
  journal={Quantitative Science Studies},
  volume={5},
  number={4},
  pages={936--953},
  year={2024}
}

@article{holst2026,
  title={Dataset artefacts can partially drive the measured decline in disruption},
  author={Holst, Vincent and Algaba, Andres and Tori, Floriano and Wenmackers, Sylvia and Ginis, Vincent},
  journal={Nature},
  volume={656},
  number={8127},
  pages={E7--E13},
  year={2026}}

@article{rutzer2026,
  title={Towards Measuring Disruptive Innovation Across Countries},
  author={Rutzer, Christian and Filimonovic, Dragan and Macher, Jeffrey T and Weder, Rolf},
  journal={arXiv preprint arXiv:2603.17881},
  year={2026}
}

@article{kaplan2015,
  title={The double-edged sword of recombination in breakthrough innovation},
  author={Kaplan, Sarah and Vakili, Keyvan},
  journal={Strategic Management Journal},
  volume={36},
  number={10},
  pages={1435--1457},
  year={2015},
  publisher={Wiley Online Library}
}

@article{kogan2017,
  title={Technological innovation, resource allocation, and growth},
  author={Kogan, Leonid and Papanikolaou, Dimitris and Seru, Amit and Stoffman, Noah},
  journal={The Quarterly Journal of Economics},
  volume={132},
  number={2},
  pages={665--712},
  year={2017},
  publisher={Oxford Academic}
}

@article{kelly2021,
  title={Measuring Technological Innovation over the Long Run},
  author={Kelly, Bryan and Papanikolaou, Dimitris and Seru, Amit and Taddy, Matt},
  journal={American Economic Review: Insights},
  volume={3},
  number={3},
  pages={303--320},
  year={2021}
}

@article{arts2021,
  title={Natural language processing to identify the creation and impact of new technologies in patent text: Code, data, and new measures},
  author={Arts, Sam and Hou, Jianan and Gomez, Juan Carlos},
  journal={Research Policy},
  volume={50},
  number={2},
  pages={104144},
  year={2021},
  publisher={Elsevier}
}

@article{arts2025,
  title={Beyond Citations: Measuring Novel Scientific Ideas and their Impact in Publication Text},
  author={Arts, Sam and Melluso, Nicola and Veugelers, Reinhilde},
  journal={The Review of Economics and Statistics},
  year={2025},
  note={Advance publication}
}

@article{yang2025,
  title={Text vs.\ citations: A comparative analysis of breakthrough and disruption metrics in patent innovation},
  author={Yang, Alex J},
  journal={Research Policy},
  volume={54},
  number={8},
  pages={105295},
  year={2025},
  publisher={Elsevier},
  doi={10.1016/j.respol.2025.105295}
}

@article{ghosh2025,
  title={{PaECTER}: Patent-level Representation Learning using Citation-informed Transformers},
  author={Ghosh, Mainak and Rose, Michael E and Erhardt, Sebastian and Buunk, Erik and Harhoff, Dietmar},
  journal={PLOS One},
  volume={21},
  number={10},
  pages={e0358188},
  year={2026}
}

@article{jegou2011product,
  title   = {Product quantization for nearest neighbor search},
  author  = {J{\'e}gou, Herv{\'e} and Douze, Matthijs and Schmid, Cordelia},
  journal = {IEEE Transactions on Pattern Analysis and Machine Intelligence},
  volume  = {33},
  number  = {1},
  pages   = {117--128},
  year    = {2011},
  doi     = {10.1109/TPAMI.2010.57}
}

@article{douze2024faiss,
  title         = {The {Faiss} library},
  author        = {Douze, Matthijs and Guzhva, Alexandr and Deng, Chengqi and Johnson, Jeff and Szilvasy, Gergely and Mazar{\'e}, Pierre-Emmanuel and Lomeli, Maria and Hosseini, Lucas and J{\'e}gou, Herv{\'e}},
  journal       = {IEEE Transactions on Big Data},
  volume        = {12},
  number        = {2},
  pages         = {346--361},
  year          = {2026}
}

@article{aumuller2020ann,
  title   = {{ANN-Benchmarks}: A benchmarking tool for approximate nearest neighbor algorithms},
  author  = {Aum{\"u}ller, Martin and Bernhardsson, Erik and Faithfull, Alexander},
  journal = {Information Systems},
  volume  = {87},
  pages   = {101374},
  year    = {2020}
}

@misc{google2026,
  author       = {{Google Cloud}},
  title        = {{Choose an embeddings task type}},
  year         = {2026},
  howpublished = {\url{https://docs.cloud.google.com/vertex-ai/generative-ai/docs/embeddings/task-types}},
  note         = {Accessed: 30 June 2026}
}

@article{wuyan2019,
  title={Solo citations, duet citations, and prelude citations: New measures of the disruption of academic papers},
  author={Wu, Qiang and Yan, Zhaoyang},
  journal={arXiv preprint arXiv:1905.03461},
  year={2019}
}

@article{bornmann2020,
  title={Are disruption index indicators convergently valid? {The} comparison of several indicator variants with assessments by peers},
  author={Bornmann, Lutz and Devarakonda, Sitaram and Tekles, Alexander and Chacko, George},
  journal={Quantitative Science Studies},
  volume={1},
  number={3},
  pages={1242--1259},
  year={2020}
}

@techreport{ewens2023,
  author      = {Ewens, Michael and Marx, Matt},
  title       = {Firm Age and Invention: An Open Access Dataset},
  institution = {Columbia Business School and Cornell University},
  type        = {Working Paper},
  year        = {2023},
  note        = {Available at \url{https://foundingpatents.com}}
}

@article{ruan2021rethinking,
  title={Rethinking the disruption index as a measure of scientific and technological advances},
  author={Ruan, Xuanmin and Lyu, Dongqing and Gong, Kaile and Cheng, Ying and Li, Jiang},
  journal={Technological Forecasting and Social Change},
  volume={172},
  pages={121071},
  year={2021},
  publisher={Elsevier}
}

@article{liang2022revisiting,
  title={Revisiting the disruptive index: Evidence from the {Nobel Prize}-winning articles},
  author={Liang, Guoqiang and Lou, Ying and Hou, Haiyan},
  journal={Scientometrics},
  volume={127},
  number={10},
  pages={5721--5730},
  year={2022},
  publisher={Springer}
}

@article{guo2026,
  note = {Available at \url{https://www.nature.com/articles/s41597-026-08324-7}},
  author = {Guo, Jianming and Gao, Mengting and Yang, Yue and Hu, Haotian and Kong, Jia and Yang, Alex Jie and Deng, Sanhong},
  title = {A {U.S.} inventor--patent linkage dataset for {National Inventors Hall of Fame} inductees},
  journal = {Scientific Data},
  year = {2026},
  doi = {10.1038/s41597-026-08324-7},
}

@article{leibel2026covariation,
  title={Is groundbreaking research disruptive? {The} covariation of disruption indices with researchers' self-assessments},
  author={Leibel, Christian and Tekles, Alexander and Aksnes, Dag W. and Bornmann, Lutz},
  journal={Quantitative Science Studies},
  volume={7},
  pages={521--542},
  year={2026},
  doi={10.1162/QSS.a.462}
}

@article{petersen2025inflation,
  title={The disruption index suffers from citation inflation: Re-analysis of temporal {CD} trend and relationship with team size reveal discrepancies},
  author={Petersen, Alexander Michael and Arroyave, Felber J. and Pammolli, Fabio},
  journal={Journal of Informetrics},
  volume={19},
  number={1},
  pages={101605},
  year={2025},
  doi={10.1016/j.joi.2024.101605}
}

@article{leibel2026multiverse,
  title={Introducing multiverse analysis to bibliometrics: The case of team size effects on disruptive research},
  author={Leibel, Christian and Bornmann, Lutz},
  journal={Quantitative Science Studies},
  volume={7},
  pages={695--716},
  year={2026},
  doi={10.1162/QSS.a.475}
}

@article{bekamiri2027,
  author={Bekamiri, Hamid and {\O}stergaard, Christian R. and Timmermans, Bram},
  title={Semantic similarity score: A new method for mapping intellectual structures in business research},
  journal={Journal of Business Research},
  volume={219},
  pages={116582},
  year={2027},
  doi={10.1016/j.jbusres.2026.116582}
}

@article{singh2010,
  title   = {Lone Inventors as Sources of Breakthroughs: Myth or Reality?},
  author  = {Singh, Jasjit and Fleming, Lee},
  journal = {Management Science},
  volume  = {56},
  number  = {1},
  pages   = {41--56},
  year    = {2010},
  doi     = {10.1287/mnsc.1090.1072}
}

@article{gelman2006,
  title={The Difference Between ``Significant'' and ``Not Significant'' is not Itself Statistically Significant},
  author={Gelman, Andrew and Stern, Hal},
  journal={The American Statistician},
  volume={60},
  number={4},
  pages={328--331},
  year={2006},
  doi={10.1198/000313006X152649}
}

@unpublished{kakhbod2026,
  title={Measuring Creative Destruction},
  author={Kakhbod, Ali and Kogan, Leonid and Li, Peiyao and Papanikolaou, Dimitris},
  note={Working paper},
  year={2026}
}

@book{christensen1997,
  title={The Innovator's Dilemma: When New Technologies Cause Great Firms to Fail},
  author={Christensen, Clayton M.},
  publisher={Harvard Business School Press},
  address={Boston, MA},
  year={1997}
}

@article{akcigit2018,
  title={Growth through heterogeneous innovations},
  author={Akcigit, Ufuk and Kerr, William R.},
  journal={Journal of Political Economy},
  volume={126},
  number={4},
  pages={1374--1443},
  year={2018}
}

@techreport{schmoch2008,
  author      = {Schmoch, Ulrich},
  title       = {Concept of a Technology Classification for Country Comparisons},
  institution = {Fraunhofer Institute for Systems and Innovation Research (ISI)},
  type        = {Final Report to the World Intellectual Property Organisation (WIPO)},
  address     = {Karlsruhe},
  year        = {2008}
}

@article{lemley2012,
  author  = {Lemley, Mark A. and Sampat, Bhaven},
  title   = {Examiner Characteristics and Patent Office Outcomes},
  journal = {The Review of Economics and Statistics},
  volume  = {94},
  number  = {3},
  pages   = {817--827},
  year    = {2012}
}

@article{righi2019,
  author  = {Righi, Cesare and Simcoe, Timothy},
  title   = {Patent Examiner Specialization},
  journal = {Research Policy},
  volume  = {48},
  number  = {1},
  pages   = {137--148},
  year    = {2019}
}

@article{feng2020,
  author  = {Feng, Josh and Jaravel, Xavier},
  title   = {Crafting Intellectual Property Rights: Implications for Patent Assertion Entities, Litigation, and Innovation},
  journal = {American Economic Journal: Applied Economics},
  volume  = {12},
  number  = {1},
  pages   = {140--181},
  year    = {2020},
  doi     = {10.1257/app.20180361}
}

@article{sampat2010,
  author  = {Sampat, Bhaven N.},
  title   = {When Do Applicants Search for Prior Art?},
  journal = {Journal of Law and Economics},
  volume  = {53},
  number  = {2},
  pages   = {399--416},
  year    = {2010}
}

@article{hegde2009continuations,
  author  = {Hegde, Deepak and Mowery, David C. and Graham, Stuart J. H.},
  title   = {Pioneering Inventors or Thicket Builders: Which {U.S.} Firms Use Continuations in Patenting?},
  journal = {Management Science},
  volume  = {55},
  number  = {7},
  pages   = {1214--1226},
  year    = {2009}
}

@misc{huang2026,
  author = {Huang, Junming and Xie, Yu},
  title  = {Large Scientific Teams Are More, Not Less, Disruptive},
  year   = {2026},
  note   = {arXiv:2610.07329}
}

@misc{lin2026teams,
  author = {Lin, Yiling and Yang, Lulin and Wu, Lingfei},
  title  = {Large Teams Consistently Develop Science},
  year   = {2026},
  note   = {arXiv:2610.27649}
}

@misc{uspto2000pbg,
  author       = {{United States Patent and Trademark Office}},
  title        = {Changes To Implement the {Patent Business Goals}; Final Rule},
  howpublished = {Federal Register 65, 54604},
  year         = {2000}
}

@article{prato2025,
  author  = {Prato, Marta},
  title   = {The Global Race for Talent: Brain Drain, Knowledge Transfer, and Growth},
  journal = {The Quarterly Journal of Economics},
  volume  = {140},
  number  = {1},
  pages   = {165--238},
  year    = {2025}
}

@inproceedings{falcao2020,
  note = {Available at \url{https://program.ismir2020.net/static/final_papers/61.pdf}},
  author    = {Falc{\~a}o, Felipe and Andrade, Nazareno and Figueiredo, Fl{\'a}vio and Silva, Diego and Morais, Fabio},
  title     = {Measuring Disruption in Song Similarity Networks},
  booktitle = {Proceedings of the 21st International Society for Music Information Retrieval Conference ({ISMIR})},
  address   = {Montr{\'e}al, Canada},
  pages     = {30--37},
  year      = {2020},
}

@article{he2025,
  author  = {He, Youwei and Lee, Jeong-Dong},
  title   = {Small but not least changes: The art of creating disruptive innovations},
  journal = {Journal of Informetrics},
  volume  = {19},
  number  = {3},
  pages   = {101703},
  year    = {2025},
  doi     = {10.1016/j.joi.2025.101703}
}

@article{jeong2025,
  author  = {Jeong, Dawoon and Lee, Jeong-Dong},
  title   = {Mapping product development trajectories: product citation network},
  journal = {Scientometrics},
  volume  = {130},
  number  = {8},
  pages   = {4667--4696},
  year    = {2025},
  doi     = {10.1007/s11192-025-05395-y}
}

@phdthesis{zhang2024thesis,
  author = {Zhang, Jia},
  title  = {Social Network and Radical Innovation: Evidence from the {U.S.} Pharmaceutical and Biotechnology Industry},
  school = {Leiden University},
  year   = {2024},
  note   = {Chapter 4 with J. Wang and S. Jong. Available at \url{https://hdl.handle.net/1887/3748535}},
}

@article{liu2026,
  author  = {Liu, Jinchang and Zhou, Qingshan and Chen, Hongkan and Bu, Yi},
  title   = {A semantic geometry for uncovering paradigm dynamics via scientific publications},
  journal = {Journal of the Association for Information Science and Technology},
  volume  = {77},
  number  = {10},
  pages   = {1354--1369},
  year    = {2026},
  doi     = {10.1002/asi.70111}
}

@article{bekamiri2024,
  author={Bekamiri, Hamid and Hain, Daniel S. and Jurowetzki, Roman},
  title={{PatentSBERTa}: A deep {NLP} based hybrid model for patent distance and classification using augmented {SBERT}},
  journal={Technological Forecasting and Social Change},
  volume={206},
  pages={123536},
  year={2024}
}

@article{zhang2025qwen3,
  author={Zhang, Yanzhao and Li, Mingxin and Long, Dingkun and Zhang, Xin and Lin, Huan and Yang, Baosong and Xie, Pengjun and Yang, An and Liu, Dayiheng and Lin, Junyang and Huang, Fei and Zhou, Jingren},
  title={{Qwen3 Embedding}: Advancing Text Embedding and Reranking Through Foundation Models},
  journal={arXiv preprint arXiv:2506.05176},
  year={2025}
}

@book{oecd2023,
  note = {Available at \url{https://doi.org/10.1787/a8d820bd-en}},
  author    = {{OECD}},
  title     = {Artificial Intelligence in Science: Challenges,
               Opportunities and the Future of Research},
  year      = {2023},
  publisher = {OECD Publishing},
  address   = {Paris},
  doi       = {10.1787/a8d820bd-en},
}

@techreport{productivitycommission2025,
  note = {Available at \url{https://www.pc.gov.au/inquiries-and-research/productivity-before-after-covid/}},
  author      = {{Productivity Commission}},
  title       = {Productivity before and after {COVID-19}},
  year        = {2025},
  month       = may,
  institution = {Australian Government Productivity Commission},
  type        = {Research Paper},
  address     = {Canberra},
}

\clearpage
\appendix

\section{Approximate nearest-neighbor construction of the semantic network}
\label{app:ann}

This section documents the patent representation, approximate search procedure, and accuracy evaluation used to construct the semantic network. The accuracy evaluation measures the share of patent pairs above the similarity threshold that the approximate search recovers.

\subsection{Vector representation and approximate search}
\label{app:ann-representation}

Applying \texttt{gemini-embedding-001} to each abstract represents patent $p$ as an $e$-dimensional dense vector $\mathbf{v}_p \in \mathbb{R}^{e}$, where $e$ is the embedding dimension. We request vectors with $e=256$ dimensions directly from the API. We normalize every vector to unit length and measure similarity between patents $p$ and $p^{\ast}$ using cosine similarity,

\begin{equation}
  s_{p p^{\ast}}
  \;=\;
  \cos\!\bigl(\mathbf{v}_p, \mathbf{v}_{p^{\ast}}\bigr)
  \;=\;
  \frac{\mathbf{v}_p^{\top}\mathbf{v}_{p^{\ast}}}
       {\lVert \mathbf{v}_p \rVert \, \lVert \mathbf{v}_{p^{\ast}} \rVert }.
  \label{eq:cosine}
\end{equation}

The semantic network links two patents when $\bar{s} < s_{p p^{\ast}} \leq 0.99$. The lower threshold restricts links to patents with sufficiently similar abstracts. The upper cutoff excludes pairs with nearly identical texts, which can occur among continuations, divisionals, and reissues.

For a corpus of $N$ patents, exhaustive comparison of all patent pairs requires $\mathcal{O}(N^{2})$ similarity calculations and is computationally costly at this scale. We therefore use approximate nearest-neighbor search \citep{aumuller2020ann,hain2022} with an inverted-file index \citep{jegou2011product} implemented in Faiss \citep{douze2024faiss}.

The search proceeds in two stages. We split the corpus of about 8.4 million patents into 17 parts of about 492,000 patents each and build one index per part. Within each index, $k$-means clustering partitions the embedding vectors into \texttt{nlist}$\,=2{,}805$ Voronoi cells represented by centroids. For each query, the search then considers vectors in the \texttt{nprobe}$\,=100$ nearest cells of each index rather than the full corpus. Within those cells, flat and uncompressed storage permits exact inner-product calculations, which equal the cosine similarities in Equation~\eqref{eq:cosine} because the vectors are normalized. The search is therefore approximate only because a relevant neighbor may lie in a cell that is not searched, and increasing \texttt{nprobe} reduces this risk at additional computational cost.

\subsection{Search accuracy}
\label{app:ann-accuracy}

To evaluate the accuracy of the approximate search, we draw a uniform random sample of $m=10{,}000$ query patents and calculate their similarities to every patent in the corpus by exhaustive search. This yields, for each query patent, all patents whose similarity exceeds the threshold, which serve as the benchmark. We then check how many of these pairs the inverted-file index returns. At the baseline threshold of 0.920, the approximate search recovers more than $99.99\%$ of them. We run this evaluation for the Gemini network at its baseline threshold only. This recall should not be confused with citation recall in Section~\ref{sec:recall_data}, which compares predecessor sets across the two networks.

\section{Data and measures}\label{app:data_measures}

This appendix reports additional exhibits for Sections~\ref{sec:data} to~\ref{sec:examiner}.

\subsection{Sample and abstract length}\label{app:sample}

\begin{figure}[ht!]\caption{Main results before and after the 2000 change in abstract length}\label{fig:abstract_periods}
\centering\captionsetup{justification=centering}
\includegraphics[width=1\linewidth,keepaspectratio]{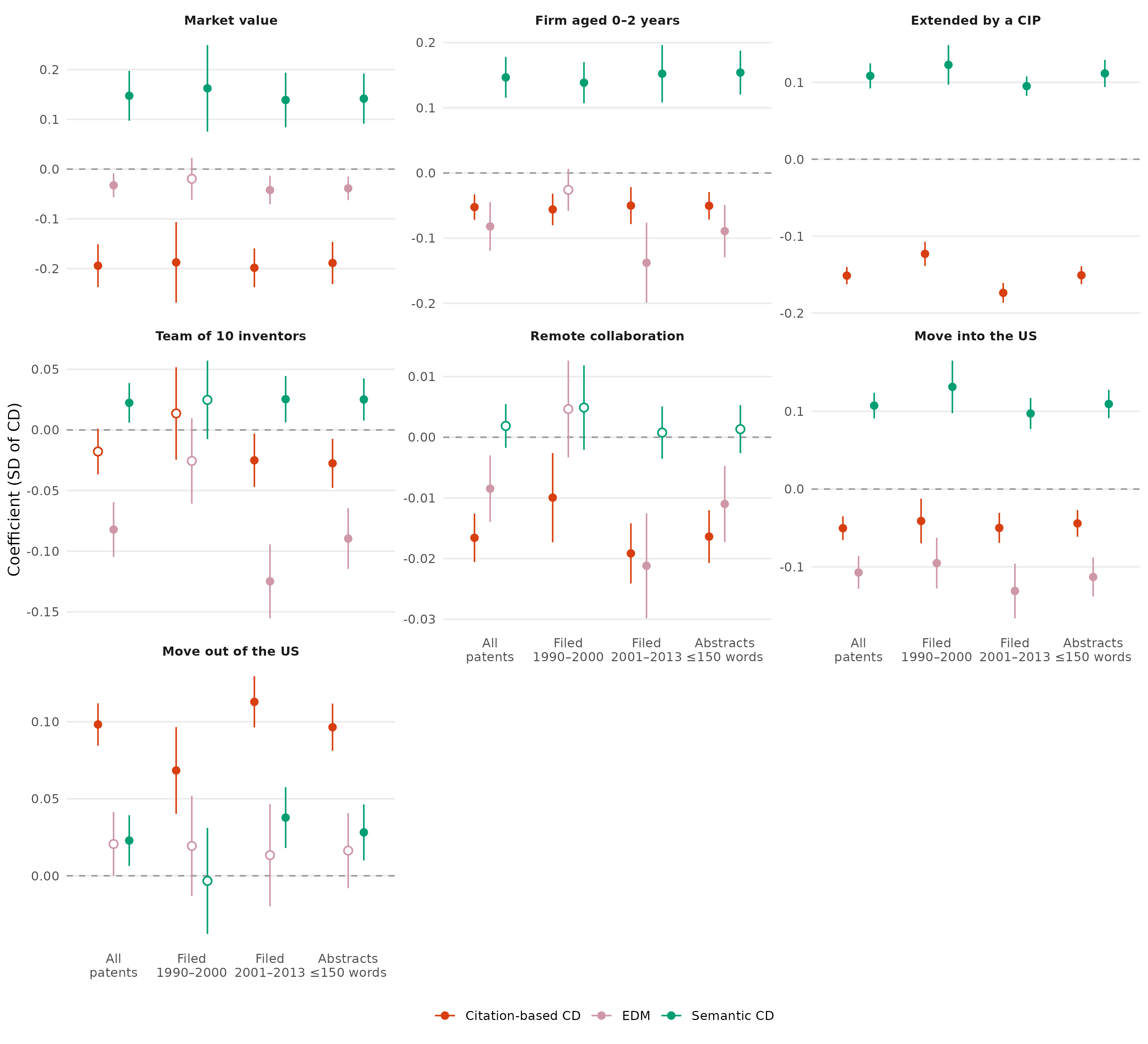}\par\vspace{0.5cm}
\begin{minipage}[b]{\textwidth}
\footnotesize
\emph{Notes.} The figure shows the main estimates of Sections~\ref{sec:validation} and~\ref{sec:revisit} for each disruption measure, for all patents, separately for patents filed 1990--2000 and 2001--2013, and for patents with abstracts of at most 150 words in all filing years. The split follows the USPTO rule change of November 2000 that lowered the maximum length of abstracts to 150 words (Section~\ref{sec:data}). Specifications, fixed effects, and standard errors follow the respective figures in the main text, except that citation-based CD for team size uses all citations, because applicant-added citations are recorded only for patents granted from 2002 onward. The CIP panel uses the sample and the measures of Figure~\ref{fig:cip} and therefore does not include EDM. Each measure is standardized within each sample. Error bars show 95\% confidence intervals, and filled markers indicate statistical significance at the 5\% level.
\end{minipage}
\end{figure}

The share of abstracts exceeding 150 words fell from about 30\% for applications filed until 2000 to below 20\% in 2001 and continued to decline thereafter. As Figure~\ref{fig:abstract_periods} shows, our main results hold for patents filed before and after this change. For patents filed 1990--2000, however, some results are weaker. The difference between teams of ten and single inventors is not statistically significant under any measure, although the coefficient for semantic CD is about as large as in the full sample. The increase in semantic CD after moves out of the United States disappears, and the associations of EDM with market value, new firms, and remote collaboration are not statistically significant. To check the influence of potentially incomplete predecessor sets of early focal patents, we restrict semantic predecessors to patents filed at most 15 years before the focal patent, so that all focal cohorts have the same 15-year lookback (Table~\ref{tab:lookback15}). The results are similar, although the coefficient for teams of ten is smaller and significant only at the 10\% level. Our robustness analyses use the thresholds in Table~\ref{tab:anchor_coverage}.

\begin{table}[htbp]
\footnotesize
\centering
\caption{Number of links and IPC agreement of semantically linked patents}
\label{tab:ipc_coclass}
\begin{tabular}{lrrrr}
\toprule
Network & Links (millions) & Share same IPC subclass & Lift over chance & Relative to citations \\
\midrule
Semantic, $\bar{s} = 0.910$ & 1{,}204.1 & 55.0\% & 32.6$\times$ & 15.9$\times$ \\
Semantic, $\bar{s} = 0.915$ & 620.1 & 59.2\% & 35.1$\times$ & 8.2$\times$ \\
Semantic, $\bar{s} = 0.920$\textsuperscript{$\dagger$} & 312.6 & 62.9\% & 37.3$\times$ & 4.1$\times$ \\
Semantic, $\bar{s} = 0.925$ & 155.1 & 66.2\% & 39.2$\times$ & 2.1$\times$ \\
Semantic, $\bar{s} = 0.930$ & 76.7 & 69.1\% & 40.9$\times$ & 1.0$\times$ \\
\midrule
Citations & 75.5 & 46.3\% & 27.4$\times$ & --- \\
\bottomrule
\end{tabular}
\par\vspace{0.4em}
\begin{minipage}{\linewidth}
\footnotesize \emph{Notes.} The sample comprises all focal patents filed 1990--2013, oriented so that each link runs from the newer patent to an older predecessor. Links between patents with the same filing year are discarded. The first five rows report the semantic network at one cosine similarity threshold each. The final row reports unique US-to-US backward citation links constructed under the same orientation and focal window. IPC subclass agreement indicates that both patents have the same primary four-character IPC subclass. Lift is this share divided by the chance baseline of 1.69\%, calculated as the sum of squared primary IPC subclass shares among patents with valid classifications in subclasses containing at least 100 patents. This analytical baseline is not conditioned on filing year. Relative to citations divides the semantic link count by the 75.5 million citation links. Pairs for which either patent lacks valid IPC subclass information are excluded from the share and lift. This concerns fewer than 0.5\% of semantic links and 3.5\% of citation links. $^{\dagger}$ marks the baseline specification.
\end{minipage}
\end{table}

\begin{table}[htbp]
\footnotesize
\centering
\caption{Coverage of semantic CD across embedding models and similarity thresholds}
\label{tab:anchor_coverage}
\begin{tabular}{lr}
\toprule
Specification & Share with defined CD \\
\midrule
\multicolumn{2}{l}{\textit{Gemini (semantic)}} \\
\quad Semantic CD (Gemini 0.910) & 97.2\% \\
\quad Semantic CD (Gemini 0.915) & 93.2\% \\
\quad \textbf{Semantic CD (Gemini 0.920)}$^{\dagger}$ & 85.3\% \\
\quad Semantic CD (Gemini 0.925) & 73.2\% \\
\quad Semantic CD (Gemini 0.930) & 58.3\% \\
\addlinespace
\multicolumn{2}{l}{\textit{SBERT (semantic)}} \\
\quad Semantic CD (SBERT 0.70) & 90.5\% \\
\quad \textbf{Semantic CD (SBERT 0.71)}$^{\dagger}$ & 86.6\% \\
\quad Semantic CD (SBERT 0.72) & 81.8\% \\
\addlinespace
\multicolumn{2}{l}{\textit{Qwen (semantic)}} \\
\quad Semantic CD (Qwen 0.76) & 90.9\% \\
\quad \textbf{Semantic CD (Qwen 0.77)}$^{\dagger}$ & 85.9\% \\
\quad Semantic CD (Qwen 0.78) & 79.5\% \\
\addlinespace
\midrule
Citation-based CD & 98.7\% \\
\bottomrule
\end{tabular}
\par\vspace{0.4em}
\begin{minipage}{\linewidth}
\footnotesize \emph{Notes.} Cosine similarity values produced by different embedding models are not on a common scale, so a threshold cannot be transferred across models by its numerical value. The baseline threshold of each model is therefore selected so that the three semantic networks leave a comparable share of focal patents without a defined CD value. Share with defined CD is one minus the share of focal patents filed 1990--2013 for which the measure is undefined. The number of links and the IPC agreement at the Gemini thresholds are reported in Table~\ref{tab:ipc_coclass}, and the market-value associations at all thresholds in Figure~\ref{fig:threshold_sweep_all_families}. $^{\dagger}$ marks the baseline specification of each model.
\end{minipage}
\end{table}

\begin{table}[htbp]
\centering
\caption{Semantic CD with a fixed 15-year lookback for predecessors}
\label{tab:lookback15}
\begingroup
\footnotesize
\setstretch{1.0}
\setlength{\tabcolsep}{5pt}
\begin{tabular}{lcc}
\toprule
 & Baseline & 15-year lookback \\
\midrule
Market value & $0.147^{***}$ (0.024) & $0.153^{***}$ (0.025) \\
Moves into the United States & $0.107^{***}$ (0.008) & $0.111^{***}$ (0.008) \\
Remote collaboration & $0.0019$ (0.0018) & $0.0007$ (0.0018) \\
Team size, two inventors & $0.0097^{***}$ (0.0016) & $0.0090^{***}$ (0.0016) \\
Team size, ten inventors & $0.0224^{**}$ (0.0083) & $0.0154^{+}$ (0.0082) \\
\bottomrule
\end{tabular}
\par\medskip
\begin{minipage}{\textwidth}
\emph{Notes.} Each row reports the semantic CD coefficient from one of the main analyses, with Gemini at a similarity threshold of 0.920. The rows correspond to the market-value association in Section~\ref{sec:validation}, the moves into the United States in Figure~\ref{fig:mover_results_plot_main}, and the revisited findings in Figures~\ref{dist_coarse_main} and~\ref{team_size_main}. The baseline column uses all semantic predecessors, which are limited to patents granted from 1976 onward. The second column restricts semantic predecessors to patents filed at most 15 years before the focal patent, so that all focal cohorts from 1990 onward have the same lookback. Specifications, fixed effects, and standard errors (in parentheses) follow the respective main-text analyses. Each measure is standardized within its estimation sample. The restriction reduces the number of patents with a defined semantic CD by less than 1\% in every analysis. Significance levels are $^{+}p<0.1$, $^{*}p<0.05$, $^{**}p<0.01$, and $^{***}p<0.001$.
\end{minipage}
\endgroup
\end{table}

\begin{figure}[!ht]
\caption{Grant rate of published applications by filing year}
\label{fig:grant_share}
\centering
\captionsetup{justification=centering}
\includegraphics[width=1\linewidth,keepaspectratio]{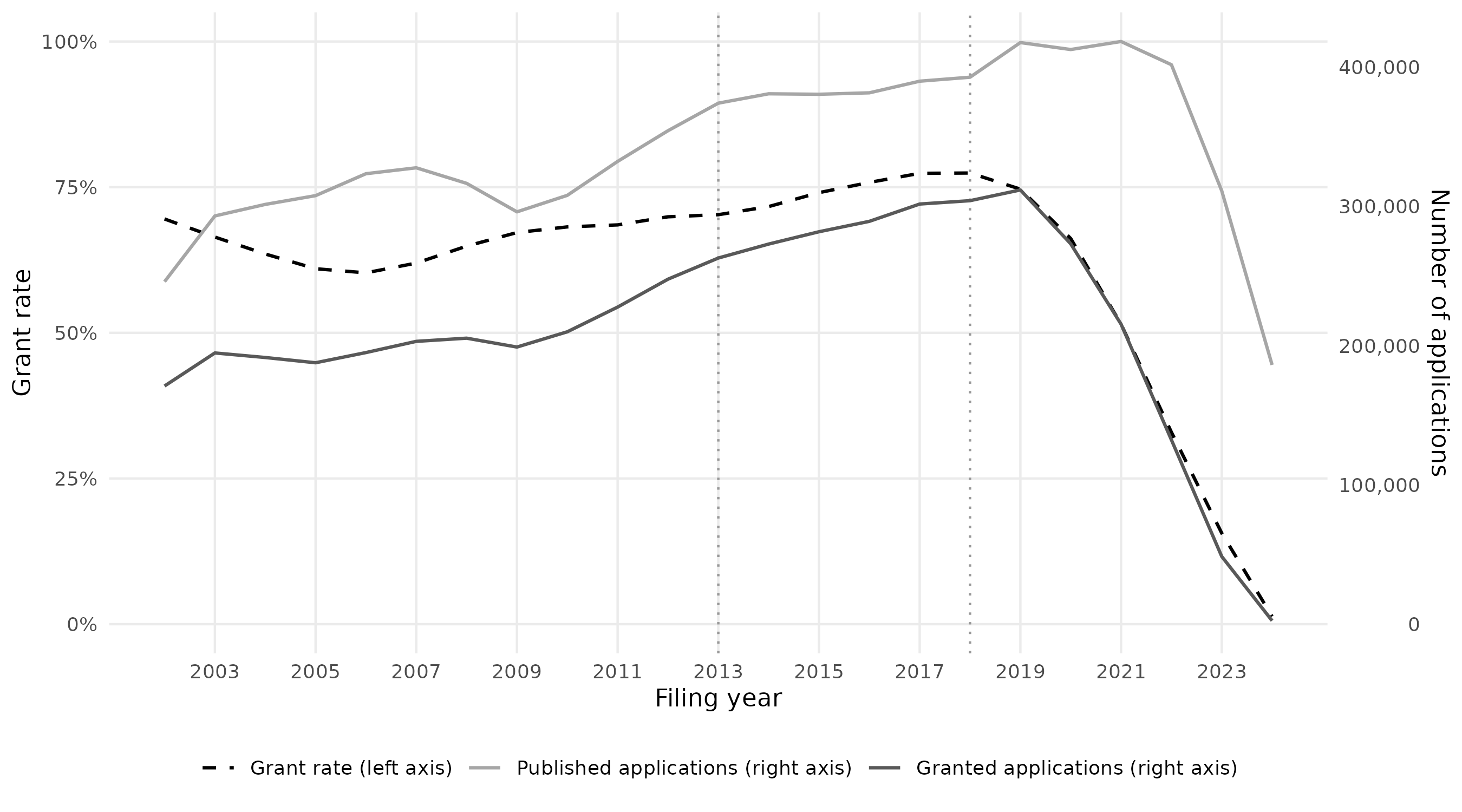}
\par\vspace{0.5cm}
\begin{minipage}[b]{\textwidth}
\footnotesize
\emph{Notes.} The figure shows the grant rate of published applications (left axis) and the numbers of published and granted applications (right axis) by filing year, based on PatentsView pre-grant files through September 2025. The dotted line at 2018 marks the last filing cohort with nearly complete grant decisions. Because the CD index is computed on the filing-year axis with a five-year forward window, the dotted line at 2013 marks the last focal cohort whose entire citing environment is free of grant censoring.
\end{minipage}
\end{figure}

\begin{table}[htbp]
\centering
\footnotesize
\caption{Spearman rank correlations among disruption measures and related outcomes\label{tab:valid_corr}}
\setlength{\tabcolsep}{4pt}
\begin{tabular}{lrrrrrr}
\toprule
 & (1) & (2) & (3) & (4) & (5) & (6) \\
\midrule
(1) Citation-based CD & 1.00 & & & & & \\
(2) Citation-based CD (applicant-added) & 0.64 & 1.00 & & & & \\
(3) EDM & 0.22 & 0.06 & 1.00 & & & \\
(4) Semantic CD & 0.06 & 0.06 & 0.05 & 1.00 & & \\
(5) Kelly index & 0.10 & 0.05 & 0.25 & 0.09 & 1.00 & \\
(6) Market value & $-0.12$ & $-0.11$ & 0.01 & 0.07 & 0.07 & 1.00 \\
\bottomrule
\end{tabular}
\par\vspace{0.4em}
\begin{minipage}{\linewidth}
\footnotesize \emph{Notes.} Spearman rank correlations for USPTO patents filed 1990--2013, pooled across filing years and technology fields without fixed effects. Each correlation uses all patents for which both variables are observed, so coverage differs across pairs. Citation-based CD (applicant-added) is available for patents filed from 2002 onward and EDM for patents covered by the authors' released data. Market value is the measure of \citet{kogan2017} and the Kelly index is the five-year measure of \citet{kelly2021}.
\end{minipage}
\end{table}

\FloatBarrier
\subsection{Embedding Disruptiveness Measure}\label{app:edm}

We use the EDM scores released by \citet{kim2026} rather than recomputing them. Unlike CD, which follows deterministically from the links, EDM requires training an embedding model on random walks, which involves stochastic sampling and hyperparameter choices. Recomputed scores would therefore reflect our own implementation choices as well as the measure itself. Using the released scores avoids this. Differences involving EDM can, however, also reflect how these scores were constructed. \citet{kim2026} compute them from citations among patents granted 1976--2020 and release them only for patents granted by 2016 that receive at least five citations and cite at least one earlier patent. This means that older and more frequently cited patents are more likely to have a score. In addition, the authors count all later citations through 2020 rather than those within five years, so the forward window is longer for older patents and shorter for recent ones.

\subsection{Examiners and citation-based CD}\label{app:examiner}

We take the primary examiner of each patent from PatentsView. Because examiner names are not disambiguated, we identify an examiner by last name and first given name. For each patent, we count the citations recorded as added by the examiner, which the USPTO reports for patents granted from 2002 onward. An examiner's citation propensity is the average number of examiner-added citations on all other patents the examiner reviewed in the same art unit, grant year, and IPC main group. We keep examiners with at least ten patents in such a cell and cells with at least two examiners. Because cells are defined by grant year, patents within a cell may differ in their filing year. Results are unchanged when we add filing-year fixed effects or restrict each cell to patents filed in the same year.

Table~\ref{tab:examiner_first_stage} shows that a higher citation propensity raises the number of examiner-added citations but not the number of applicant-added citations, and that it is unrelated to the market value and the semantic density of the patent, and only negligibly related to team size.

\begin{table}[ht!]\caption{Examiner citation propensity, citations, and patent characteristics}\label{tab:examiner_first_stage}
\centering\small
\begin{tabular}{lccc}
\toprule Outcome & Citation propensity & Mean & $N$ \\
\midrule \multicolumn{4}{l}{\emph{Citations}} \\
Examiner-added citations & $3.36^{***}$ (0.02) & 5.66 & 1,525,905 \\
Applicant-added citations & $0.17$ (0.21) & 16.8 & 1,525,905 \\
All citations & $3.52^{***}$ (0.21) & 22.4 & 1,525,905 \\
\multicolumn{4}{l}{\emph{Patent characteristics}} \\
Log market value & $-0.003$ (0.004) & 0.62 & 672,926 \\
Log team size & $0.002^{*}$ (0.001) & 0.77 & 1,517,759 \\
Log (1 + semantic predecessors) & $-0.005$ (0.003) & 2.58 & 1,525,905 \\
\bottomrule
\end{tabular}
\begin{minipage}{\linewidth}\footnotesize \emph{Notes.} Each row reports the coefficient of the standardized citation propensity of the patent's primary examiner from a separate regression with fixed effects for each combination of art unit, grant year, and IPC main group. Standard errors in parentheses are clustered by examiner. Significance levels are $^{+}p<0.1$, $^{*}p<0.05$, $^{**}p<0.01$, and $^{***}p<0.001$.\end{minipage}
\end{table}

\begin{figure}[ht!]\caption{Examiner citation propensity across implementations and samples}\label{fig:examiner_robust}
\centering
\includegraphics[width=\linewidth,keepaspectratio]{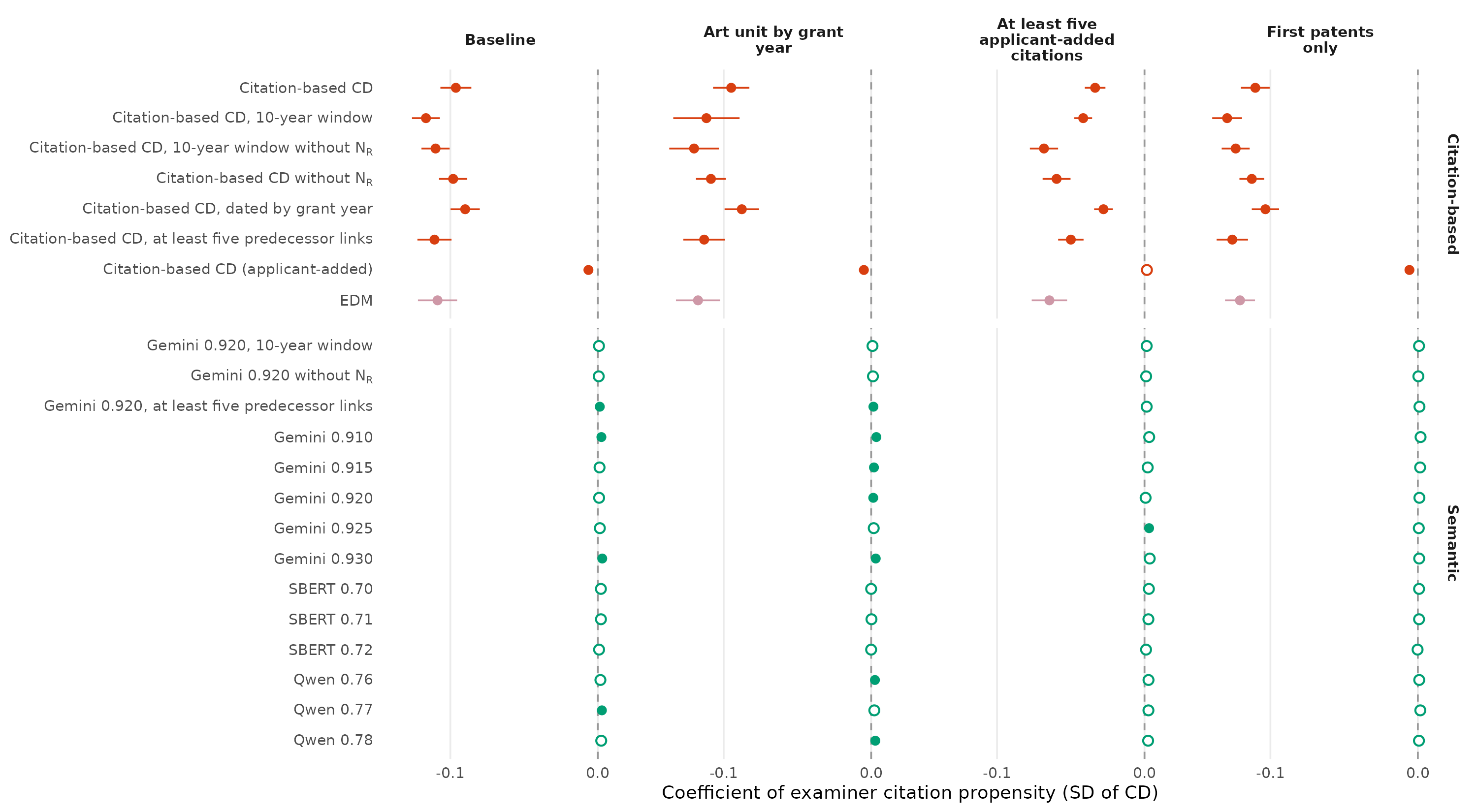}\par\vspace{0.5cm}
\begin{minipage}[b]{\textwidth}
\footnotesize
\emph{Notes.} The figure shows coefficients of the standardized citation propensity of the patent's primary examiner for the implementations of citation-based CD (top) and semantic CD (bottom) used in the other robustness analyses, with 95\% confidence intervals. Baseline uses fixed effects for each combination of art unit, grant year, and IPC main group as in Figure~\ref{fig:examiner}. The other columns use art-unit-by-grant-year fixed effects, restrict the sample to patents with at least five applicant-added citations, or restrict it to patents that do not continue an earlier application. We restrict by applicant-added rather than all citations because the number of all citations depends on the examiner. One specification calculates citation-based CD with patents dated by grant year instead of filing year. All models control for the number of semantic predecessors. Standard errors are clustered by examiner. Filled points are statistically significant at the 5\% level, hollow points are not.
\end{minipage}
\end{figure}

Figure~\ref{fig:examiner_robust} shows that citation-based CD falls with the examiner's citation propensity in all implementations that include examiner-added citations and in all samples, whereas the coefficients for all semantic variants remain close to zero. A few of them are statistically significant, but all are below 0.004 standard deviations. As expected, citation-based CD from applicant-added citations, which excludes the examiner's references, changes little, with small coefficients whose sign varies across specifications.

\section{Variable construction and inference}\label{app:estimation}

This section documents how we construct the variables and samples used in our analyses and how we conduct inference.

\subsection[Network overlap and recall by inventor location]{Network overlap and recall by inventor location}\label{sec:recall_data}\label{sec:recall}

\begingroup

In the following, we describe overlap between the citation and semantic networks using citation recall and precision. Citation recall is the share of citable semantic predecessors that appear among a focal patent's backward citations. Citation precision is the share of backward citations that also qualify as citable semantic predecessors. The semantic predecessor set uses the baseline similarity threshold of 0.920. Importantly, these statistics describe agreement between the networks, rather than the accuracy of either network.

We count a semantic predecessor as citable if it was first published at the USPTO before the focal patent's grant date. For applications filed from November 2000 onward, the first publication is usually the pre-grant publication of the application. For earlier predecessors, and for applications not published before grant, it is the grant itself.\footnote{Among the 4.43 million links shared by our citation and semantic networks, 2.5\% would be classified as unavailable using grant dates alone, although the focal patent cites them. Using the first publication leaves no such links.} For focal patent $p$, let $P^{\text{sem,citable}}_p$ denote the set of its citable semantic predecessors and let $P^{\text{cit}}_p$ denote the set of granted patents it cites. Recall is then

\begin{equation}\label{eq:recall}
\text{Recall}_p =
\frac{\left|P^{\text{sem,citable}}_p \cap P^{\text{cit}}_p\right|}
{\left|P^{\text{sem,citable}}_p\right|}.
\end{equation}

Recall is defined for patents with at least one citable semantic predecessor, because its denominator is otherwise zero. Precision is

\begin{equation}\label{eq:precision}
\text{Precision}_p =
\frac{\left|P^{\text{sem,citable}}_p \cap P^{\text{cit}}_p\right|}
{\left|P^{\text{cit}}_p\right|}.
\end{equation}

Precision is defined for patents with at least one backward citation to a granted patent, for the same reason. Across focal patents at the baseline threshold, the average precision is 8.9\% and the average recall is 8.1\%.
\endgroup

We calculate recall and precision for each focal patent and then average these patent-level values within groups of focal patents, such as US and non-US inventor teams. Each patent thus receives equal weight. Pooling all predecessor links across patents would instead give greater weight to patents with larger predecessor sets and answer a different question.

We also compare recall between US and non-US inventors to see whether citations capture their semantic predecessors equally well. For this comparison, we classify each focal patent by the location of its inventor team.\footnote{We do not classify predecessors by origin because both networks contain only USPTO patents, which include nearly all US prior art but only the part of non-US prior art also filed at the USPTO.} Pure US teams have only US-addressed inventors, and pure non-US teams have no US-addressed inventor.

The USPTO has recorded whether the applicant or the examiner added a citation only for patents granted from 2002 onward. For focal patents filed from 2002 onward, we therefore also calculate recall separately for applicant-added and examiner-added citations. The two components are not independent because examiners may add prior art omitted by applicants.

\begingroup

\begin{figure}[ht!]
\caption{Citation recall of semantic predecessors by share of US-based inventors}
\label{fig:recall}
\centering
\captionsetup{justification=centering}
\includegraphics[width=0.52\linewidth,keepaspectratio]{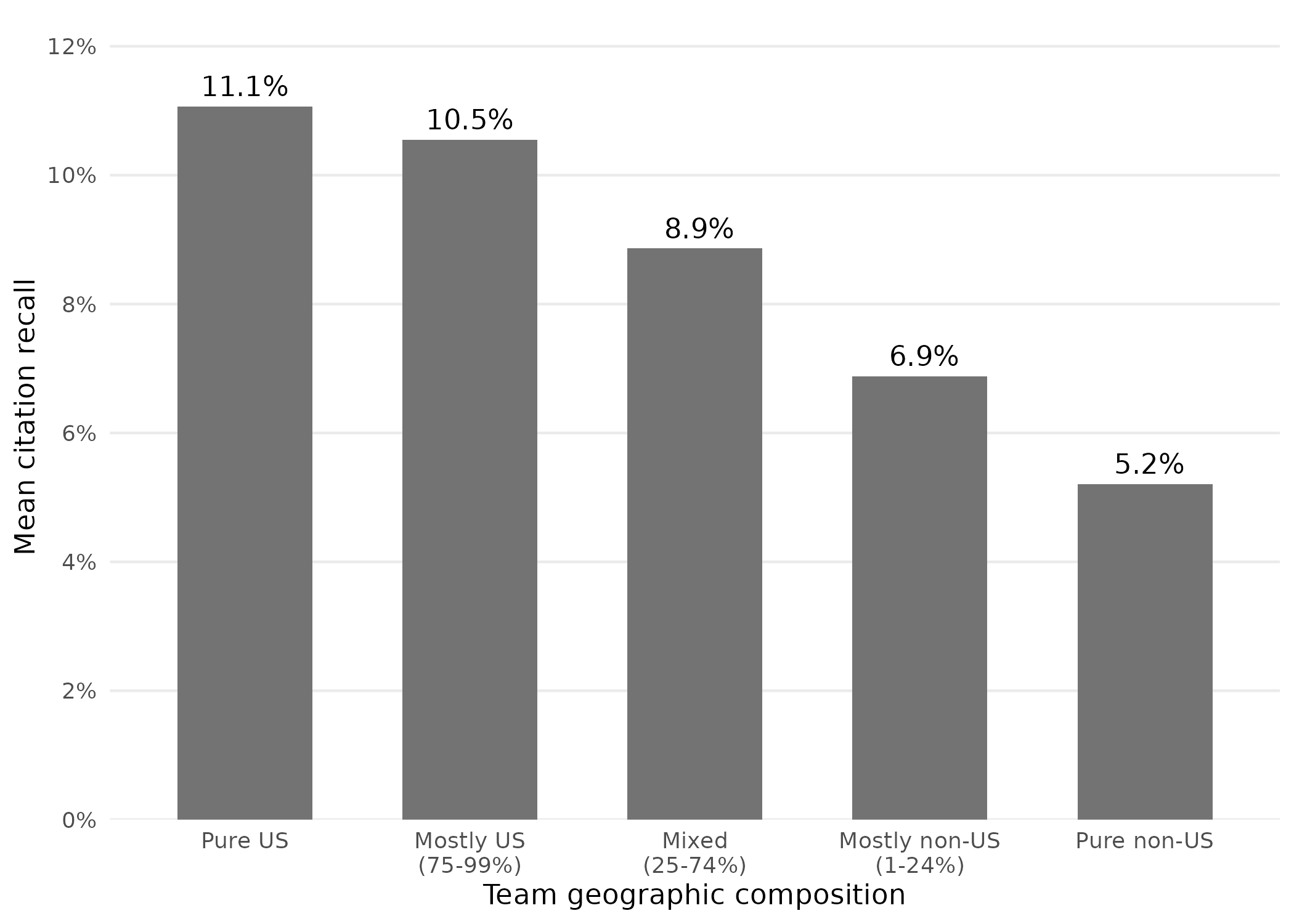}
\par\vspace{0.5cm}
\begin{minipage}[b]{\textwidth}
\footnotesize
\emph{Notes.} The figure shows mean citation recall for US utility patents filed 1990--2013, grouped by the share of US-addressed inventors on the focal patent's team. A semantic predecessor counts as citable if it was first published at the USPTO before the focal patent's grant date. Recall is computed for each patent with at least one citable semantic predecessor and then averaged within groups.
\end{minipage}
\end{figure}

\begin{table}[htbp]
  \centering
  \caption{Citation recall for pure US and pure non-US inventor teams within the 35 WIPO technology fields}
  \label{tab:tech_recall}
\footnotesize
\begin{tabular}{llllll}
  \toprule
Technology field & Pure US & Pure non-US & N US & N non-US & Gap \\ 
  \midrule
IT methods for management & 20.4\% & 11.1\% &  16,413 &   4,053 & 9.3 pp \\ 
  Control & 16.4\% & 8.4\% &  26,330 &  18,691 & 8.0 pp \\ 
  Materials, metallurgy & 15.9\% & 8.6\% &  18,109 &  27,419 & 7.3 pp \\ 
  Basic materials chemistry  & 13.3\% & 6.3\% &  29,787 &  29,435 & 7.0 pp \\ 
  Environmental technology & 14.1\% & 7.2\% &  18,016 &  14,895 & 6.9 pp \\ 
  Other special machines & 16.4\% & 9.9\% &  53,626 &  37,366 & 6.4 pp \\ 
  Medical technology & 14.5\% & 8.2\% & 149,086 &  64,743 & 6.3 pp \\ 
  Other consumer goods & 15.1\% & 8.8\% &  32,461 &  23,240 & 6.3 pp \\ 
  Textile and paper machines & 11.8\% & 5.6\% &  22,816 &  48,601 & 6.2 pp \\ 
  Chemical engineering & 13.7\% & 7.9\% &  36,938 &  32,904 & 5.8 pp \\ 
  Civil engineering & 13.5\% & 7.7\% &  53,077 &  29,552 & 5.8 pp \\ 
  Surface technology, coating & 12.2\% & 6.5\% &  20,509 &  22,699 & 5.7 pp \\ 
  Optics & 9.1\% & 3.4\% &  54,047 & 133,091 & 5.7 pp \\ 
  Furniture, games & 13.8\% & 8.1\% &  57,732 &  26,742 & 5.7 pp \\ 
  Measurement & 13.1\% & 7.6\% &  77,396 &  77,602 & 5.5 pp \\ 
  Thermal processes and apparatus & 11.9\% & 6.4\% &  16,781 &  16,219 & 5.5 pp \\ 
  Computer technology & 10.3\% & 4.9\% & 134,913 & 124,674 & 5.4 pp \\ 
  Telecommunications & 9.6\% & 4.3\% &  52,424 &  69,628 & 5.3 pp \\ 
  Handling & 11.4\% & 6.2\% &  40,405 &  36,042 & 5.2 pp \\ 
  Audio-visual technology & 8.7\% & 3.6\% &  68,192 & 139,005 & 5.1 pp \\ 
  Transport & 10.7\% & 5.6\% &  69,830 &  78,425 & 5.1 pp \\ 
  Machine tools & 13.2\% & 8.1\% &  35,974 &  38,515 & 5.0 pp \\ 
  Analysis of biological materials & 14.3\% & 9.4\% &   8,668 &   5,246 & 4.9 pp \\ 
  Digital communication & 9.0\% & 4.5\% &  89,643 &  83,346 & 4.5 pp \\ 
  Electrical machinery, apparatus, energy & 8.6\% & 4.1\% &  98,489 & 154,510 & 4.5 pp \\ 
  Macromolecular chemistry, polymers & 9.1\% & 4.7\% &  25,099 &  35,546 & 4.4 pp \\ 
  Pharmaceuticals & 9.3\% & 5.2\% &  58,167 &  45,972 & 4.1 pp \\ 
  Micro-structural and nano-technology & 7.9\% & 4.0\% &   2,047 &   2,225 & 3.9 pp \\ 
  Engines, pumps, turbines & 9.0\% & 5.1\% &  42,269 &  57,658 & 3.9 pp \\ 
  Mechanical elements & 8.5\% & 4.6\% &  40,884 &  53,396 & 3.8 pp \\ 
  Organic fine chemistry & 7.5\% & 4.1\% &  42,312 &  51,405 & 3.4 pp \\ 
  Semiconductors & 4.3\% & 1.9\% &  79,613 & 145,989 & 2.4 pp \\ 
  Basic communication processes & 4.9\% & 2.8\% &  33,071 &  39,149 & 2.0 pp \\ 
  Biotechnology & 9.8\% & 8.1\% &  33,772 &  21,374 & 1.7 pp \\ 
  Food chemistry & 14.0\% & 13.4\% &  13,101 &   5,728 & 0.6 pp \\ 
   \bottomrule
\end{tabular}
\par\vspace{0.4em}
\begin{minipage}{\linewidth}
\footnotesize \emph{Notes.} The table reports mean recall of citable semantic predecessors for teams whose inventors are all based in the United States (pure US) and teams with no US-based inventors (pure non-US), for patents filed 1990--2013. The recall gap is positive in all 35 fields and ranges from 0.6 to 9.3 percentage points. The columns N US and N non-US report the number of patents in each group and field.
\end{minipage}
\end{table}

\begin{figure}[ht!]\caption{Recall rate by citation source and share of US-based inventors}\label{source_geo}
\centering\captionsetup{justification=centering}
\includegraphics[width=0.68\linewidth,keepaspectratio]{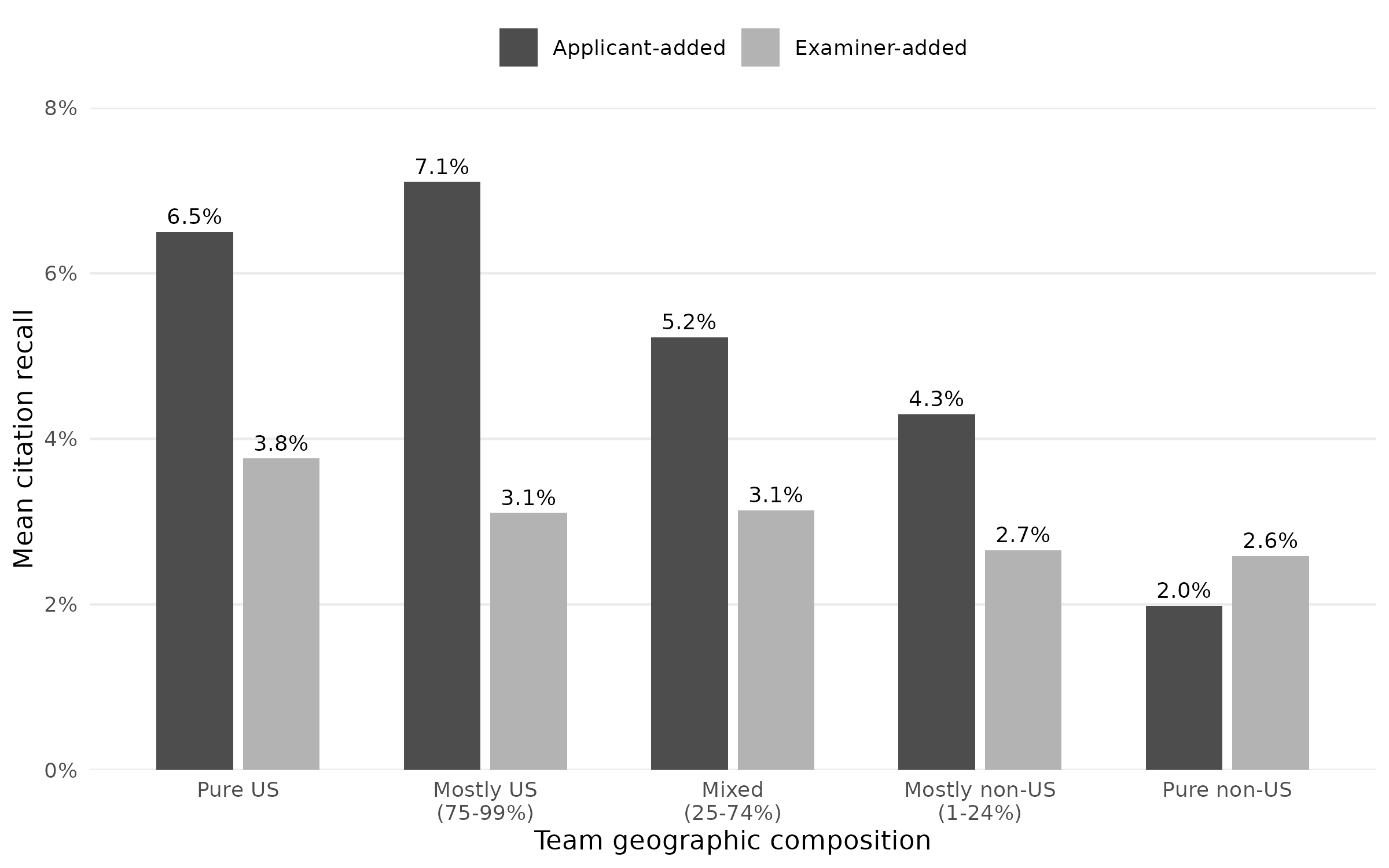}\par\vspace{0.5cm}
\begin{minipage}[b]{\textwidth}
\footnotesize
\emph{Notes.} The figure shows mean citation recall, calculated separately for applicant-added and examiner-added citations, grouped by the share of US-addressed inventors on the focal patent's team. The sample covers USPTO patents filed between 2002 and 2013, a period in which the USPTO records the source of each citation. Both rates use the same denominator, the focal patent's citable semantic predecessors. Because each cited predecessor is added either by the applicant or by the examiner, the two rates sum to the overall recall of each group.
\end{minipage}
\end{figure}

Figure~\ref{fig:recall} shows that backward citations include only a small share of semantically related predecessors for both US and non-US inventor teams. Recall averages 11.1\% for pure US teams and 5.2\% for pure non-US teams, a gap of 5.9 percentage points. Precision differs in the opposite direction. Among the backward citations of pure non-US teams, 10.8\% point to a citable semantic predecessor, compared with 7.3\% for pure US teams. The recall gap appears within every one of the 35 WIPO technology fields and ranges from 0.6 to 9.3 percentage points (Table~\ref{tab:tech_recall}). The gap is widest in the WIPO fields of IT methods for management and control, and narrowest in biotechnology and food chemistry.\footnote{One might worry that the gap reflects differences in the share of patents with an undefined CD value. This is not the case. Citation-based CD is undefined for only one to two percent of patents in every geography group. Semantic CD is undefined more often, but less so for pure non-US teams than for pure US teams, at 12\% and 18\% at the baseline threshold. In addition, the undefined shares vary across thresholds and embedding models, but they are lower for pure non-US teams in every specification. The recall gap therefore does not stem from a higher rate of undefined semantic CD among non-US teams.}

The lower recall of non-US teams is not solely a consequence of their larger semantic predecessor sets. Pure US teams cite on average 1.53 of their citable semantic predecessors and pure non-US teams 0.94, although their neighborhoods average 59 and 113 predecessors. The groups also differ substantially in the number of recorded references. Pure US teams report on average 28.1 backward citations and pure non-US teams 10.4, giving 0.48 and 0.09 recorded references per citable semantic predecessor. These counts are part of the citation practices under study, so we describe them rather than control for them. For patents filed 2002--2013, applicant-added citations recover 6.5\% of semantic predecessors for pure US teams and 2.0\% for pure non-US teams. The corresponding examiner-added rates are 3.8\% and 2.6\% (Figure~\ref{source_geo}). This pattern need not indicate that non-US applicants know less relevant prior art. They may cite a corresponding family member filed at another patent office, which our US-to-US citation graph does not capture. Importantly, for the CD calculation, it does not matter why a link is missing from the observed network.

Recall varies substantially across patents. In both groups, at least half of patents with citable semantic predecessors have zero recall, and these zeros enter the group averages. Disagreement between the networks is consistent with evidence that many patent pairs with high textual similarity are not linked by citations and that many citation-linked pairs show little textual similarity \citep{hain2022}. Lower overlap alone does not determine whether citation-based CD is higher or lower. This also depends on whether later patents link to the focal patent, its predecessors, or both.
\endgroup

\subsection{Assignee classification}\label{sec:assignee_data}

To identify firm-assigned patents, we use the harmonized person-sector codes in PATSTAT. A patent is firm-assigned when at least one assignee is a company and none is a university, government, or non-profit organization. This excludes joint firm-university patents, patents involving government or non-profit assignees, individual-only patents, and ambiguous cases.

In the analyses of Section~\ref{sec:validation}, we use standard errors clustered by first-listed assignee and filing year. This requires one assignee identifier per patent. We use the standardized-name identifier from PATSTAT (\texttt{doc\_std\_name\_id}) of the first-listed applicant. Patents without an assignee identifier form their own cluster. Importantly, these identifiers standardize names but do not fully disambiguate firms, so one firm can be split across several identifiers.

\subsection{Tests of coefficient differences}\label{sec:inference}

A statistically significant coefficient for one measure and an insignificant coefficient for the other do not by themselves show that the two coefficients differ \citep{gelman2006}. We therefore test differences between semantic and citation-based CD directly on a common estimation sample for each comparison, standardizing each measure within that sample (Tables~\ref{tab:coefficient_gaps_econ} and~\ref{tab:coefficient_gaps_revisit}). For market value, we stack the two regressions and allow both the slopes and fixed effects to differ by measure. For all other comparisons, where the disruption score is the outcome, we test whether the difference between the two standardized scores varies with the explanatory variables, using the same fixed effects. All tests account for the dependence between the two measures using the clustering dimensions of the corresponding main specification. These tests establish differences in associations, not which measure more accurately captures disruption.

\subsection{Team size}\label{sec:team_size_data}

Team size is the number of distinct inventors listed on a patent. Following \citet{wu2019}, we consider teams of one to ten inventors. Patents with more than ten inventors, 0.45\% of the sample, are not included in the team-size specifications. That group is small and heterogeneous, and putting it into the top category would mix ordinary large teams with filings that list dozens of inventors.

\citet{wu2019} compute CD from applicant-added citations only. To match their design, we construct for the team-size analysis a CD measure that uses only applicant-added predecessor and successor links. This measure rests entirely on applicant choices and omits related prior art that only examiners added. Such citations account for more than a third of the recall of pure US teams and for more than half of that of pure non-US teams (Figure~\ref{source_geo}). The measure also covers fewer and later patents than CD based on all citations. The USPTO records the source of a citation only for patents granted from 2002 onward (Section~\ref{sec:recall_data}), so the applicant-only measure is defined for 1,875,676 patents filed 2002--2013, compared with 4,375,756 patents filed 1990--2013 for CD based on all citations. Technology-field-by-filing-year fixed effects absorb level differences between filing years, but the applicant-only results rest on a later and smaller sample.

\subsection{Remote collaboration}\label{sec:distance_data}

For the analysis of remote collaboration, we follow \citet{frey2023} and include only patents with at least two inventors. We classify a patent as on-site when all inventors list the same city in the same country in PatentsView, and as remote when they list different cities. Duplicate inventor-location records are removed, and patents with missing or invalid locations are excluded. For the distance classes in Figure~\ref{fig:distance_bins}, we use the latitude and longitude of each inventor address to calculate the mean pairwise great-circle distance between inventors.

\subsection{Within-inventor mover analysis}\label{sec:mover_data}

We identify cross-border moves using disambiguated inventor identifiers and the inventor addresses recorded on each patent in PatentsView. We define an inventor as a mover if their patents list addresses in at least two countries. We order each inventor's patents by filing year and, within a year, by application filing date. The origin is the country listed on the inventor's first patent. The destination is the first different country listed on a later patent, and the move date is the filing date of the first patent listing that destination.

Patents filed before the move date list the origin by construction. After the move, we keep only patents that list the destination (Section~\ref{sec:movers}). This requirement drops 26\% of the movers' inventor-patent observations within the five-year windows, for example due to patents filed after a return to the origin. The definition of moves is unaffected.

As a robustness check, we use all observed international moves of each inventor rather than only the first. Each move then receives its own fixed effect, which nests the inventor fixed effect. Each move is thus compared with the same inventor's patents before and after that move. The window, the country requirement, and the technology-field-by-filing-year fixed effects are unchanged. The coefficients for moves into the United States keep their signs, negative for citation-based CD and EDM and positive for semantic CD. The semantic CD coefficient for moves out of the United States is no longer significantly different from zero. Excluding the move year leaves the coefficients for moves into the United States unchanged in sign and significance, and the semantic CD coefficient for moves out of the United States becomes small and insignificant.

\section{Economic plausibility}\label{app:economic}

This appendix reports additional exhibits for Section~\ref{sec:validation}.

 \FloatBarrier
\subsection{Association with patent market value}
\label{app:market_value}

This section examines whether the opposite market-value associations of citation-based and semantic CD in Section~\ref{sec:validation} reflect particular measurement choices rather than the choice of links. We address four concerns, namely the embedding model and similarity threshold, patents with few successors or without predecessors, the larger number of semantic links, and the focus on average associations rather than the most disruptive patents. We also report alternative citation-based specifications, a control for firm size, and a check on the age of predecessors.

\begin{figure}[ht!]
\caption{Market-value associations across embedding models and similarity thresholds}
\label{fig:threshold_sweep_all_families}
\centering
\captionsetup{justification=centering}
\includegraphics[width=1\linewidth,keepaspectratio]{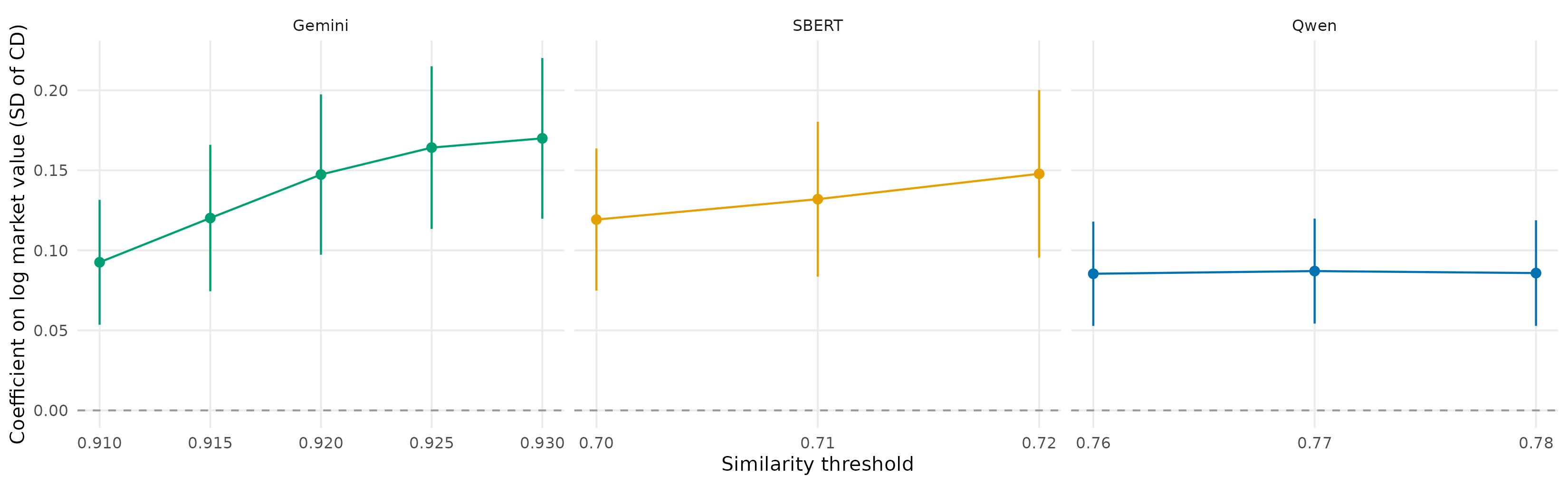}
\par\vspace{0.5cm}
\begin{minipage}[b]{\textwidth}
\footnotesize
\emph{Notes.} The figure shows coefficients with 95\% confidence intervals from separate regressions of log patent market value on standardized semantic CD. Each semantic CD measure is standardized to mean zero and unit standard deviation across all focal patents with a defined score. Columns report the Gemini, SBERT, and Qwen embedding models using the thresholds of Table~\ref{tab:anchor_coverage}. Market value does not depend on citations or patent text. Regressions include technology-field-by-filing-year fixed effects. Standard errors are two-way clustered by first-listed assignee and filing year. Filled points are statistically significant at the 5\% level, hollow points are not.
\end{minipage}
\end{figure}

First, the results for semantic CD could depend on a particular embedding model or similarity threshold. We therefore examine whether these results persist across embedding models and similarity thresholds (Figure~\ref{fig:threshold_sweep_all_families}). Across all 11 model--threshold specifications, the semantic market-value coefficient is positive and statistically significant, ranging from 0.085 to 0.170. The baseline threshold of 0.920 does not yield the largest market-value coefficient, which is 0.147 at 0.920, 0.164 at 0.925, and 0.170 at 0.930.

Second, the results could be driven by patents with few successors or without predecessors. We therefore restrict the sample in two ways. We first require at least five or ten direct successors in both networks, that is, later patents linked to the focal patent within the forward window (Table~\ref{tab:min-successors}). These restrictions start from the common sample of patents for which both measures are defined and keep 27.8\% and 11.3\% of it, respectively. In both restricted samples, citation-based CD remains negatively and semantic CD positively associated with market value. We then require at least one predecessor in both networks, without a minimum number of successors (Table~\ref{tab:validation_robust_appendix_zero_pred}, Panel A). This excludes all patents without predecessors. The market-value associations again keep their signs. Patents without semantic predecessors have higher market values than other patents (Panel B). All other analyses keep them and report results for patents with at least one predecessor separately.

Third, in our baseline specification with Gemini at 0.920, the semantic network contains about four times as many links as the citation network, so the results could reflect the number of links rather than which patents they connect. Section~\ref{app:quantity} examines this by adding to the citation network either the semantic links or the same links with randomly reassigned predecessors. Only the semantic links produce a positive coefficient. The positive association thus depends on which patents the semantic links connect, not merely on their number.

Fourth, average associations need not carry over to the patents that each measure ranks as most disruptive. This matters especially because disruption concerns the upper tail of the distribution, the few inventions that displace existing technologies in a Schumpeterian sense. We therefore examine top-decile patents. As shown in Section~\ref{sec:measure-coverage}, citation-based and semantic CD place largely different patents in their top deciles. Following the economic reasoning above, these patents should have greater economic value on average than the remaining patents. We test this by comparing patents in the top decile of each measure with the remaining 90\%, using a common sample and defining the top decile within filing years and technology fields. Under semantic CD, top-decile patents have higher market values than the remaining patents. Under citation-based CD, they have lower market values. The difference between these top-decile contrasts is statistically significant (Table~\ref{tab:top_decile_economic}).

Table~\ref{tab:validation_robust_appendix} reports the market-value associations for EDM and for alternative specifications of citation-based and semantic CD. It also shows that the opposite signs of the two measures persist when we control for firm size, measured by the number of patents filed by the first-listed assignee in the same year.

\begin{table}[htbp]
\centering
\caption{Market-value associations under minimum successor requirements}
\label{tab:min-successors}
\begingroup
\footnotesize
\setstretch{1.0}
\setlength{\tabcolsep}{5pt}
\begin{tabular}{lrrr}
\toprule
Minimum successors in each network & None & $\geq 5$ & $\geq 10$ \\
\midrule
Citation-based CD & $-0.187^{***}$ & $-0.255^{***}$ & $-0.241^{***}$ \\
 & $(0.019)$ & $(0.028)$ & $(0.034)$ \\
Semantic CD & $0.156^{***}$ & $0.134^{***}$ & $0.104^{***}$ \\
 & $(0.026)$ & $(0.024)$ & $(0.023)$ \\
\midrule
Patents & 1,357,066 & 377,573 & 153,097 \\
Estimation sample retained & 100.0\% & 27.8\% & 11.3\% \\
\bottomrule
\end{tabular}
\par\medskip
\begin{minipage}{\textwidth}
\emph{Notes.} Each CD row reports a separate regression of log real market value on the indicated measure, standardized to mean zero and unit standard deviation within the exact estimation sample for that column. Both measures use identical patents within each column. All models include WIPO technology-field-by-filing-year fixed effects. Standard errors, in parentheses, are two-way clustered by first-listed assignee and filing year. Filing years are 1990--2013. Semantic CD uses Gemini with a similarity threshold of 0.920. Direct successors are patents linked to the focal patent in filing years $t+1$ through $t+5$, corresponding to $N_F+N_B$ in each network. The minimum must be met in both networks. Patents with no predecessors remain eligible if they meet these successor requirements. This check is separate from the predecessor restriction in Table~\ref{tab:validation_robust_appendix_zero_pred}. The networks and CD scores are unchanged. Estimation samples exclude missing market values or model variables and fixed-effect singletons. The minimum-count restrictions select patents with more observed successors and change both the sample composition and the standard deviations used for scaling across columns. Significance levels are $^{+}p<0.1$, $^{*}p<0.05$, $^{**}p<0.01$, and $^{***}p<0.001$.
\end{minipage}
\endgroup
\end{table}

\begin{table}[htbp]
\centering
\caption{Market value, CD, and empty predecessor sets}
\label{tab:validation_robust_appendix_zero_pred}
\begingroup
\footnotesize
\setstretch{1.0}
\setlength{\tabcolsep}{4pt}
\begin{tabular}{lrr}
\toprule
\multicolumn{3}{l}{\textbf{Panel A. Sensitivity to excluding empty predecessor sets}} \\
\addlinespace
 & \multicolumn{2}{c}{Market value} \\
\cmidrule(lr){2-3}
 & All defined & \shortstack{Predecessors\\in both} \\
\midrule
Citation-based CD & $-0.187^{***}$ & $-0.186^{***}$ \\
 & $(0.019)$ & $(0.018)$ \\
Semantic CD & $0.156^{***}$ & $0.098^{***}$ \\
 & $(0.026)$ & $(0.016)$ \\
\addlinespace
Semantic minus citation & $0.343^{***}$ & $0.284^{***}$ \\
 & $(0.040)$ & $(0.030)$ \\
\midrule
Patents & 1,357,066 & 1,235,719 \\
Sample retained & 100.0\% & 91.1\% \\
\midrule
\multicolumn{3}{l}{\textbf{Panel B. Patents with and without semantic predecessors}} \\
\addlinespace
 & \multicolumn{2}{c}{Market-value sample} \\
\cmidrule(lr){2-3}
Semantic predecessors & None & At least one \\
\midrule
Mean value (relative) & 1.37 & 1.00 \\
Median value (relative) & 1.58 & 1.00 \\
Patents & 109,445 & 1,247,621 \\
\bottomrule
\end{tabular}
\par\medskip
\begin{minipage}{\textwidth}
\emph{Notes.} Panel A uses identical patents for both measures within each column. The first column includes all patents for which citation-based CD, semantic CD (Gemini 0.920), market value, and the regression variables are available. The second column additionally requires at least one predecessor in each network. Exclusion uses predecessor counts, not whether CD equals one. Each measure is standardized to mean zero and unit standard deviation within its exact estimation sample. The dependent variable is log real market value, and all regressions include technology-field-by-filing-year fixed effects. Filing years are 1990--2013, and fixed-effect singletons are removed. Standard errors are two-way clustered by first-listed assignee and filing year. Direct differences use stacked regressions with measure-specific slopes and fixed effects. Restricting predecessors only in each measure's own network gives the same coefficient signs. No additional minimum-successor requirement is imposed. Significance levels are $^{+}p<0.1$, $^{*}p<0.05$, $^{**}p<0.01$, and $^{***}p<0.001$.
\par\smallskip
Panel B splits the patents of the first column by whether they have a semantic predecessor, irrespective of citation predecessors. Statistics are unadjusted. Means and medians use real market values in levels, each normalized to one for patents with semantic predecessors. Market values are available only for patents of publicly listed firms. The higher market value is not detectable within the same first-listed assignee. On an identical sample of 1,279,928 patents, the empty-semantic-predecessor coefficient in the log-value regression changes from $0.464$ ($p<0.001$) to $-0.008$ ($p=0.540$) when assignee fixed effects are added. Empty semantic predecessor sets imply semantic CD equals one when the score is defined. Economic relevance alone does not validate this classification as maximal disruption.
\end{minipage}
\endgroup
\end{table}

\begin{table}[htbp]
\centering
\caption{Market value of top-decile patents relative to the remaining patents}
\label{tab:top_decile_economic}
\begingroup
\footnotesize
\setstretch{1.0}
\setlength{\tabcolsep}{5pt}
\begin{tabular}{lc}
\toprule
 & Log real market value \\
\midrule
Citation-based CD & $-0.607^{***}$ \\
 & $(0.057)$ \\
Semantic CD & $0.431^{***}$ \\
 & $(0.066)$ \\
\addlinespace
Semantic minus citation contrast & $1.038^{***}$ \\
 & $(0.113)$ \\
Patents & 1,356,885 \\
\bottomrule
\end{tabular}
\par\medskip
\begin{minipage}{\textwidth}
\emph{Notes.} Coefficients compare the top 10\% of patents under each measure with the remaining 90\%. Citation-based CD and baseline semantic CD (Gemini, threshold 0.920) are evaluated on the same sample of patents filed in 1990--2013. Ranks are calculated within technology-field-by-filing-year cells containing at least 30 patents. Ties at the decile boundary are allocated fractionally so that the top group accounts for exactly 10\% of each cell, and the regressions use weighted binary group indicators. The regressions include technology-field-by-filing-year fixed effects. Standard errors, in parentheses, are two-way clustered by first-listed assignee and filing year. Direct tests use stacked regressions with measure-specific coefficients and fixed effects, accounting for dependence between estimates. Including all patents tied at the cutoff instead of allocating them fractionally preserves the sign and significance of the direct difference. Restricting the sample to patents with at least one predecessor in both networks also preserves the sign and significance of the direct difference. These estimates concern the top decile relative to the other 90\%, not a monotonic relationship over the full score distribution. Significance levels are $^{+}p<0.1$, $^{*}p<0.05$, $^{**}p<0.01$, and $^{***}p<0.001$.
\end{minipage}
\endgroup
\end{table}

\begin{table}[htbp]
\centering
\footnotesize
\caption{Market-value associations under alternative specifications}
\label{tab:validation_robust_appendix}
\begin{tabular}{l c r}
\toprule
 & \multicolumn{2}{c}{Log market value} \\
\cmidrule(lr){2-3}
Specification & CD (per SD) & Patents \\
\midrule
\multicolumn{3}{l}{\textit{Baseline measures}} \\
\quad Citation-based CD & $-0.194^{***}$ (0.021) & 1,609,859 \\
\quad Semantic CD (Gemini 0.920) & $0.147^{***}$ (0.024) & 1,366,685 \\
\quad EDM & $-0.033^{**}$ (0.012) & 799,041 \\
\addlinespace
\multicolumn{3}{l}{\textit{Alternative citation-based specifications}} \\
\quad Citation-based CD, 10-year window & $-0.196^{***}$ (0.024) & 1,202,468 \\
\quad Citation-based CD, 10-year window without $N_R$ & $-0.263^{***}$ (0.033) & 1,125,913 \\
\quad Citation-based CD without $N_R$ & $-0.247^{***}$ (0.030) & 1,381,861 \\
\quad Citation-based CD, dated by grant year & $-0.195^{***}$ (0.020) & 1,608,543 \\
\quad Citation-based CD (applicant-added) & $-0.195^{***}$ (0.019) & 729,281 \\
\addlinespace
\multicolumn{3}{l}{\textit{Semantic CD without $N_R$}} \\
\quad Semantic CD (Gemini 0.920) without $N_R$ & $0.264^{***}$ (0.040) & 1,243,096 \\
\addlinespace
\multicolumn{3}{l}{\textit{Controlling for firm size}} \\
\quad Citation-based CD & $-0.180^{***}$ (0.017) & 1,609,859 \\
\quad Semantic CD (Gemini 0.920) & $0.147^{***}$ (0.019) & 1,366,685 \\
\quad EDM & $-0.023^{*}$ (0.011) & 799,041 \\
\addlinespace
\multicolumn{3}{l}{\textit{At least five predecessor links}} \\
\quad Citation-based CD & $-0.205^{***}$ (0.022) & 1,609,226 \\
\quad Semantic CD (Gemini 0.920) & $0.178^{***}$ (0.029) & 1,363,823 \\
\addlinespace
\bottomrule
\end{tabular}
\par\vspace{0.4em}
\begin{minipage}{\linewidth}
\footnotesize \emph{Notes.} The outcome is log patent market value, regressed on CD standardized to mean zero and unit standard deviation across all focal patents with a defined score. Regressions include technology-field-by-filing-year fixed effects. Standard errors in parentheses are two-way clustered by first-listed assignee and filing year. Patents is the cell-specific sample. One specification calculates citation-based CD with patents dated by grant year instead of filing year. Significance levels are $^{+}p<0.1$, $^{*}p<0.05$, $^{**}p<0.01$, and $^{***}p<0.001$. Associations for all semantic CD specifications are shown in Figure~\ref{fig:threshold_sweep_all_families}. To control for firm size, we divide patents in each filing year into ten groups of roughly equal size by the number of patents filed by their first-listed assignee in that year and include an indicator for each group. Patents without an assignee form a separate group. With at least five predecessor links, a later patent counts as linked to both the focal patent and its predecessors only if it is linked to at least five predecessors \citep{bornmann2020}. Later patents linked to the focal patent and to one to four predecessors are excluded.
\end{minipage}
\end{table}

We also examine whether the age of cited references explains the opposite market-value associations. Patents that cite older, well-established prior art may receive lower citation-based CD scores because later patents tend to cite the same prior art. If such patents are also more valuable, reference age could produce the negative citation-based coefficient. However, the negative association does not become weaker when we control for the average age of the cited patents. The positive association of semantic CD is likewise virtually unchanged when we control for the average age of the semantic predecessors.

\FloatBarrier

\subsection{Additional and randomly reassigned links}\label{app:quantity}

The semantic network based on Gemini embeddings contains about four times as many links as the citation network at our baseline threshold of 0.920 (Table~\ref{tab:ipc_coclass}). Differences between citation-based and semantic CD could therefore reflect the number of links rather than the specific patent pairs that semantic links connect. This section separates the two. We add semantic links to the citation network and compare the result with adding the same links after randomly reassigning which patents they connect. The outcome is the market-value association from Section~\ref{sec:validation}.

We start from the citation network and add either half or all of the semantic links that are not already citation links. For each amount, we construct two versions. The first adds these links between the patent pairs linked by semantic similarity. The second keeps the focal patent of each added link but randomly reassigns its predecessor among the added links with the same focal filing year and technology field. This keeps the number of added links for each focal patent and for each predecessor, the field and filing-year composition, and the requirement that predecessors are older than focal patents. Only the pairing of focal patents and predecessors changes. Reassignments that would recreate one of the semantically linked pairs, duplicate an existing citation link, or link a patent to itself are redrawn.\footnote{The redraw does not fully converge. About 2.9\% of the reassigned links at the full amount remain unrepairable and are dropped. Consequently, the reassigned version contains slightly fewer links, and the final comparison does not hold every patent's link count exactly fixed.}

Under the citation network alone, the market-value coefficient is $-0.169$ log points per standard deviation of CD (Table~\ref{tab:quantity_pooled}). It is smaller in magnitude than in Figure~\ref{fig_validation} mainly because CD is standardized within the estimation sample here. Adding the semantically linked pairs raises it to $+0.021$ when half are added and to $+0.074$ when all are added. Adding the randomly reassigned links raises it only to $-0.039$ and $-0.007$, respectively. Both versions move the coefficient upward because additional links change predecessor sets and the classification of later patents. The reassigned links account for about two thirds of the increase obtained with the semantically linked pairs, but only the semantically linked pairs produce a positive coefficient.

\begin{table}[htbp]
\centering
\footnotesize
\caption{Market-value associations after adding original or randomly reassigned semantic links}
\label{tab:quantity_pooled}
\begin{tabular}{l c c}
\toprule
 & \multicolumn{2}{c}{Type of added links} \\
\cmidrule(lr){2-3}
Added semantic links & Semantically linked pairs & Randomly reassigned \\
\midrule
None (citation network only) & $-0.169^{***}$ & $-0.169^{***}$ \\
 & (0.018) & (0.018) \\
Half & 0.021 & $-0.039^{**}$ \\
 & (0.015) & (0.011) \\
All & $0.074^{**}$ & $-0.007$ \\
 & (0.020) & (0.010) \\
\bottomrule
\end{tabular}
\par\vspace{0.4em}
\begin{minipage}{\linewidth}\footnotesize \emph{Notes.} Regressions of log patent market value on standardized CD with technology-field-by-filing-year fixed effects. CD is standardized to mean zero and unit standard deviation within each estimation sample. All estimates use the focal patents of the citation-only network and the five-year forward window of the main analysis, which starts in the year after the focal filing year. Added links are the Gemini links at the 0.920 threshold that are not citation links. Randomly reassigned links keep their focal patent and receive the predecessor of another added link whose focal patent has the same filing year and technology field. Each estimation sample contains between 1,594,409 and 1,598,748 patents. Standard errors in parentheses are two-way clustered by first-listed assignee and filing year. Significance levels are $^{+}p<0.1$, $^{*}p<0.05$, $^{**}p<0.01$, and $^{***}p<0.001$.\end{minipage}
\end{table}

\begin{figure}[ht!]\caption{Adding semantic links and randomly reassigned links}\label{fig:quantity_quality}
\centering\captionsetup{justification=centering}
\includegraphics[width=0.95\linewidth,keepaspectratio]{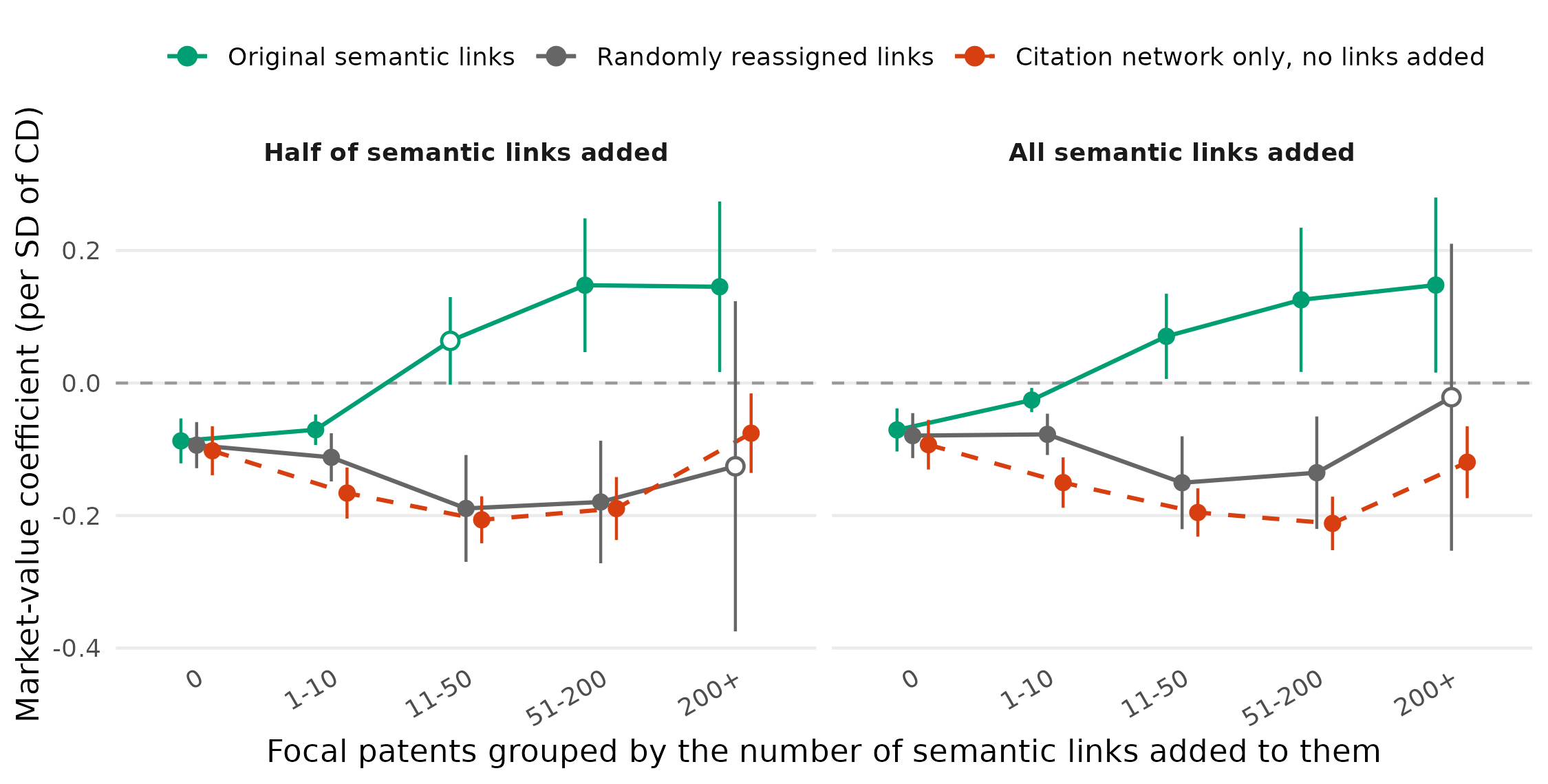}\par\vspace{0.5cm}
\begin{minipage}[b]{\textwidth}
\footnotesize
\emph{Notes.} The figure shows coefficients from regressions of log patent market value on standardized CD, with technology-field-by-filing-year fixed effects and standard errors two-way clustered by first-listed assignee and filing year, shown with 95\% confidence intervals. Filled points are statistically significant at the 5\% level, hollow points are not. CD is standardized to mean zero and unit standard deviation within its estimation sample. The successor window is the five-year forward window of the main analysis, starting in the year after the focal filing year. The horizontal axis groups focal patents by the number of semantic links that the two versions add to them. Within each group, all three series use the same patents, restricted to patents with defined scores under the citation-only, original-link, and reassigned-link versions. The dashed line shows these patents under the citation network alone, without added links. The leftmost group receives no added semantic links. The highest group pools patents receiving more than two hundred links. The sample covers USPTO patents filed 1990--2013.
\end{minipage}
\end{figure}

To see where the two versions differ, we group focal patents by the number of semantic links added to them as citing patents and compare both versions on the same patents within each group (Figure~\ref{fig:quantity_quality}). Within these groups, randomly reassigned links leave the coefficient negative and mostly close to its value under the citation network alone, whereas the semantically linked pairs turn it positive from about ten added links onward. The near-zero pooled coefficient of the randomly reassigned links therefore appears to reflect differences between these groups rather than changes within them. The difference is small for patents that receive no added links, at 0.006--0.009 log points per standard deviation of CD. These patents can still change because added links may connect their later patents to them or to their predecessors. Within each version, the difference is small for patents with few added links and largest for patents receiving 51 to 200 links, at 0.261 when all links are added and 0.327 when half are added. For patents receiving more than two hundred links, it is somewhat smaller. The estimates in these groups are imprecise.

\begin{figure}[ht!]\caption{Market value, new firms, and continuations-in-part with added semantic links}\label{fig:added_links}
\centering\captionsetup{justification=centering}
\includegraphics[width=1\linewidth,keepaspectratio]{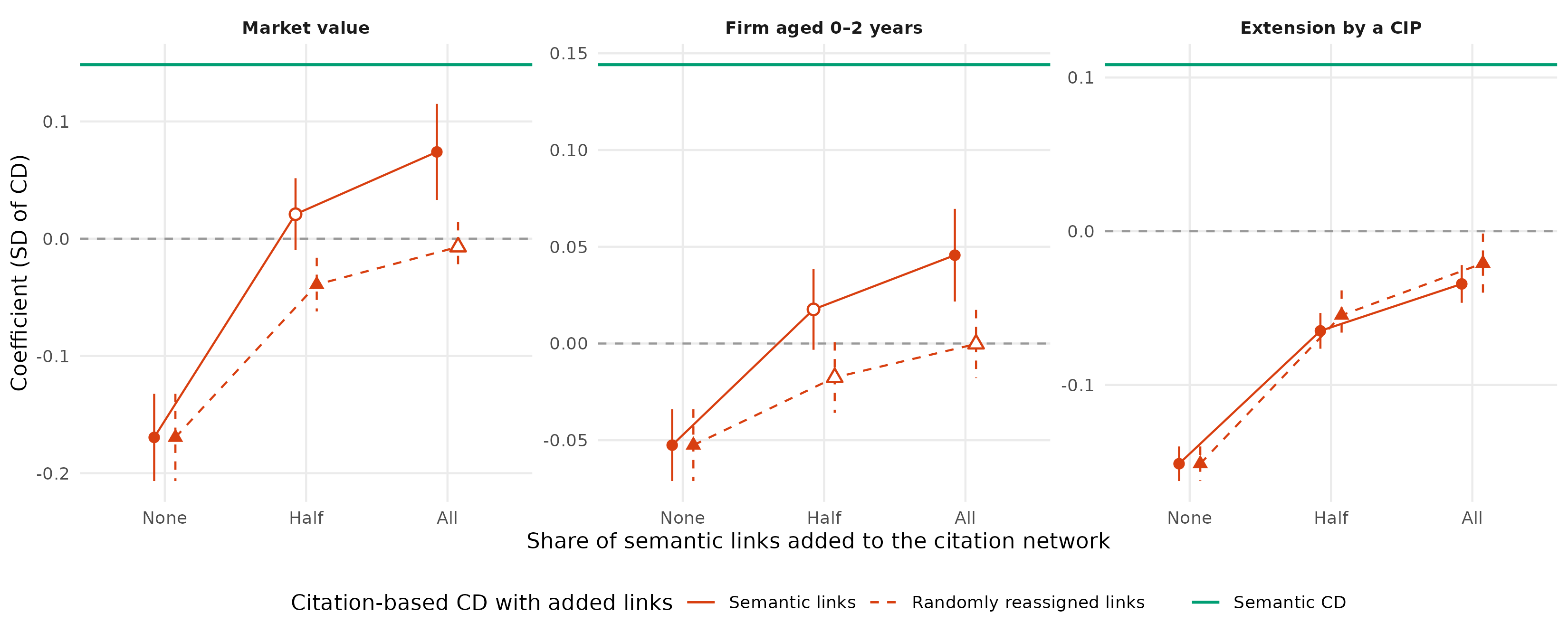}\par\vspace{0.5cm}
\begin{minipage}[b]{\textwidth}
\footnotesize
\emph{Notes.} The figure shows the estimates of Section~\ref{sec:validation} for market value, firms aged 0--2 years, and extension by a CIP under citation-based CD after adding half or all of the semantic links that are not already citation links to the citation network (solid lines) or the same number of randomly reassigned links (dashed lines). Randomly reassigned links keep the focal patent of each added link and draw its predecessor among the added links with the same focal filing year and technology field (Section~\ref{app:quantity}). The market-value panel repeats the estimates of Table~\ref{tab:quantity_pooled}. In the panel on continuations-in-part, citation-based CD excludes successors from the focal patent's own continuation family, as in Section~\ref{sec:validation}. The horizontal line shows the corresponding coefficient under semantic CD (Gemini, threshold 0.920). Specifications, fixed effects, standard errors, and the standardization of each measure follow the respective main-text figures, except that CD in the market-value panel is standardized within the estimation sample. Error bars show 95\% confidence intervals, and filled markers indicate statistical significance at the 5\% level.
\end{minipage}
\end{figure}

Figure~\ref{fig:added_links} repeats the exercise for new firms and continuations-in-part. For the youngest firms, the pattern is the same as for market value. Adding all semantic links makes the coefficient positive, whereas the randomly reassigned links move it only to about zero. By contrast, for extensions by a CIP, both versions move the coefficient toward zero by about as much, and it remains negative. Section~\ref{sec:validation} discusses a possible reason.

For market value and new firms, the exercise thus indicates that it matters which patents the semantic links connect, not merely how many links are added. It does not establish that each semantic link is technologically correct or fully separate link identity from link counts. It also differs from the main comparison, which replaces the citation network with a semantic network rather than adding links to it.

\FloatBarrier
\subsection{New firms}\label{app:new_firms}

\begin{figure}[ht!]\caption{Firm age and disruption under alternative specifications}\label{fig:firm_age_robust}
\centering\captionsetup{justification=centering}
\includegraphics[width=1\linewidth,keepaspectratio]{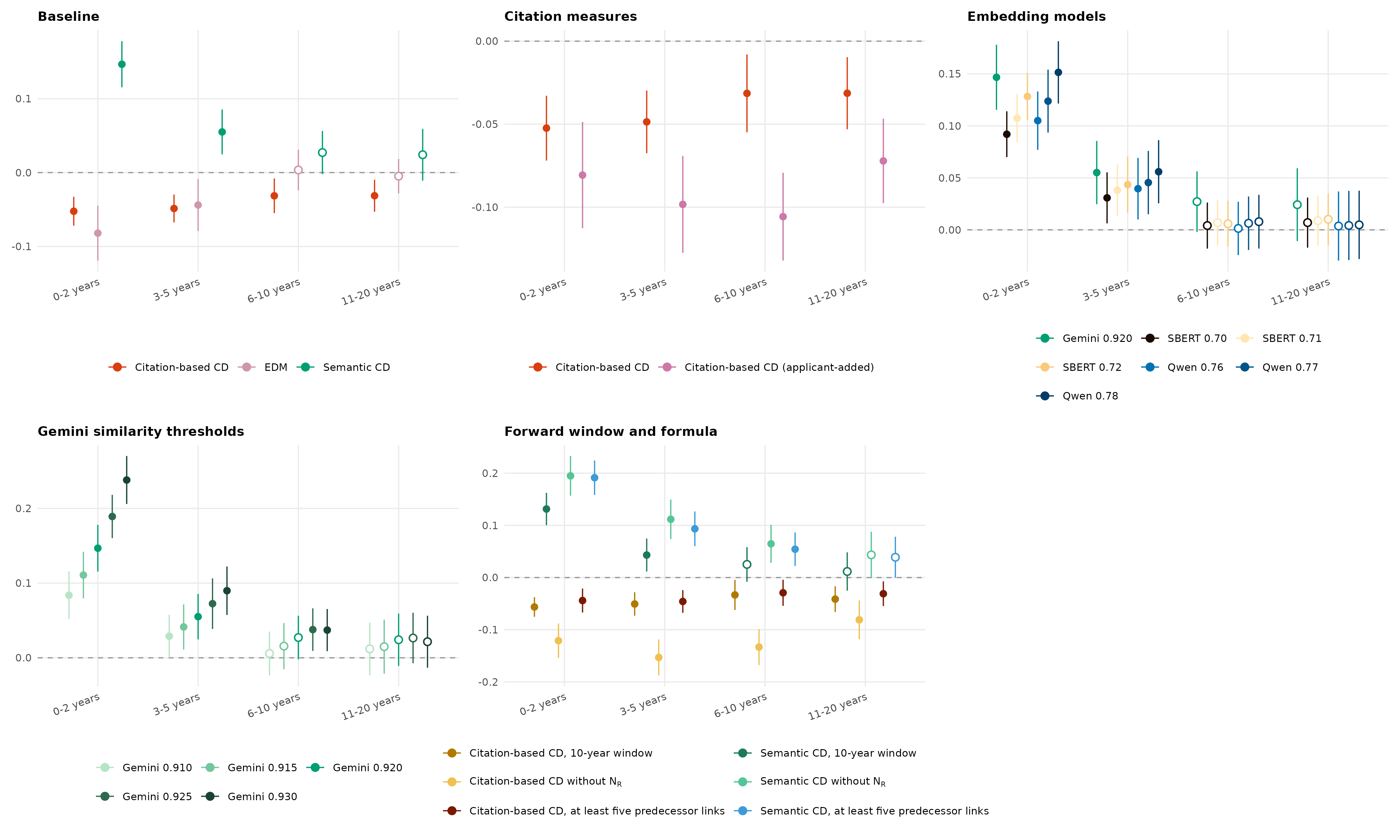}\par\vspace{0.5cm}
\begin{minipage}[b]{\textwidth}
\footnotesize
\emph{Notes.} The figure shows estimated differences in disruption by firm age from separate patent-level regressions, as in Figure~\ref{fig:firm_age}. For comparison, the first panel shows the baseline estimates for citation-based CD, EDM, and semantic CD. The other panels vary the citation measure, the embedding model, the Gemini threshold, and the forward window and CD formula (ten-year window, CD without $N_R$, at least five predecessor links). With at least five predecessor links, a later patent counts as linked to both the focal patent and its predecessors only if it is linked to at least five predecessors \citep{bornmann2020}. Each disruption measure is standardized to mean zero and unit standard deviation within its own estimation sample. All specifications control for log team size and include technology-field-by-filing-year fixed effects. Error bars indicate 95\% confidence intervals based on standard errors two-way clustered by the first-listed assignee and filing year. Filled points are statistically significant at the 5\% level, hollow points are not. The sample covers those firm-assigned patents filed 1990--2013 for which we have founding-year data. The ten-year window covers filing years 1990--2008, and the applicant-only series covers filing years 2002--2013.
\end{minipage}
\end{figure}

Figure~\ref{fig:firm_age_robust} reports the firm-age estimates of Section~\ref{sec:validation} under alternative measures and specifications.

Figure~\ref{fig:firm_age_fe_periods} reports the estimates for the youngest firms without fixed effects, with firm fixed effects, for patents with at least one predecessor, and separately for three filing periods.

\begin{figure}[ht!]\caption{Youngest firms under alternative specifications and samples}\label{fig:firm_age_fe_periods}
\centering\captionsetup{justification=centering}
\includegraphics[width=0.8\linewidth,keepaspectratio]{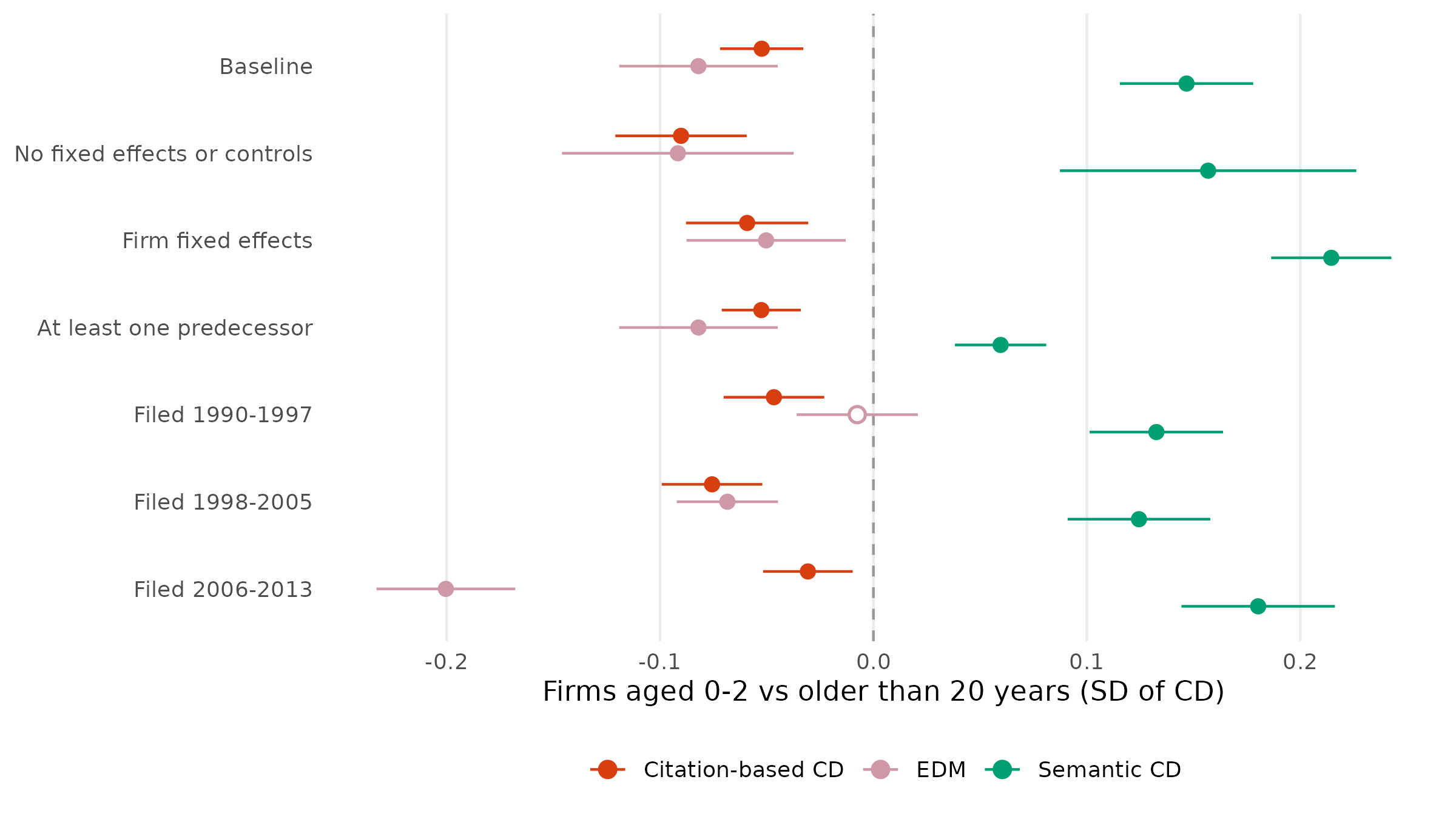}\par\vspace{0.5cm}
\begin{minipage}[b]{\textwidth}
\footnotesize
\emph{Notes.} The figure shows the difference in disruption between patents of firms aged 0 to 2 years and patents of firms older than 20 years from Equation~\eqref{eq:firm_age}, with 95\% confidence intervals. Baseline repeats the estimates of Figure~\ref{fig:firm_age}. The other rows drop all fixed effects and controls, add firm fixed effects, restrict the sample to patents with at least one predecessor in the respective network, or estimate the baseline separately for patents filed in three periods. For EDM, almost all patents with an EDM value have at least one predecessor in the citation network, and the restriction therefore hardly changes the EDM estimate. Each disruption measure is standardized to mean zero and unit standard deviation within its estimation sample. Standard errors are two-way clustered by first-listed assignee and filing year, and by first-listed assignee only within periods. EDM shows no significant difference for patents filed 1990--1997, when its released scores cover most patents and use the longest forward window. Filled points are statistically significant at the 5\% level, hollow points are not.
\end{minipage}
\end{figure}

\FloatBarrier
\subsection{Continuations-in-part}\label{app:cip}

Figure~\ref{fig:cip_robust} reports the coefficient on extension by a CIP under alternative samples, specifications, embedding models, and similarity thresholds. Panel A adds assignee fixed effects, restricts the sample to patents with at least one predecessor in the respective network, estimates the model separately for three filing periods, and calculates CD without $N_R$ or with at least five predecessor links \citep{bornmann2020}. Panel B varies the similarity threshold for Gemini and uses SBERT. Under semantic CD, all coefficients are positive and statistically significant, and under citation-based CD, all are negative. Patents extended only by CIPs also have a higher semantic CD than patents extended only by continuations or divisionals, by 0.02 standard deviations ($p=0.06$). The difference is larger and statistically significant when we compare patents of the same assignee (0.024, $p<0.01$) and not statistically significant for patents with at least one predecessor (0.013, $p=0.14$). Under citation-based CD, the difference has the opposite sign. Patents extended only by CIPs are lower by 0.08 standard deviations ($p<0.001$), and the difference remains statistically significant in both other comparisons.

\begin{figure}[ht!]\caption{Continuations-in-part and disruption under alternative specifications}\label{fig:cip_robust}
\centering\captionsetup{justification=centering}
\includegraphics[width=1\linewidth,keepaspectratio]{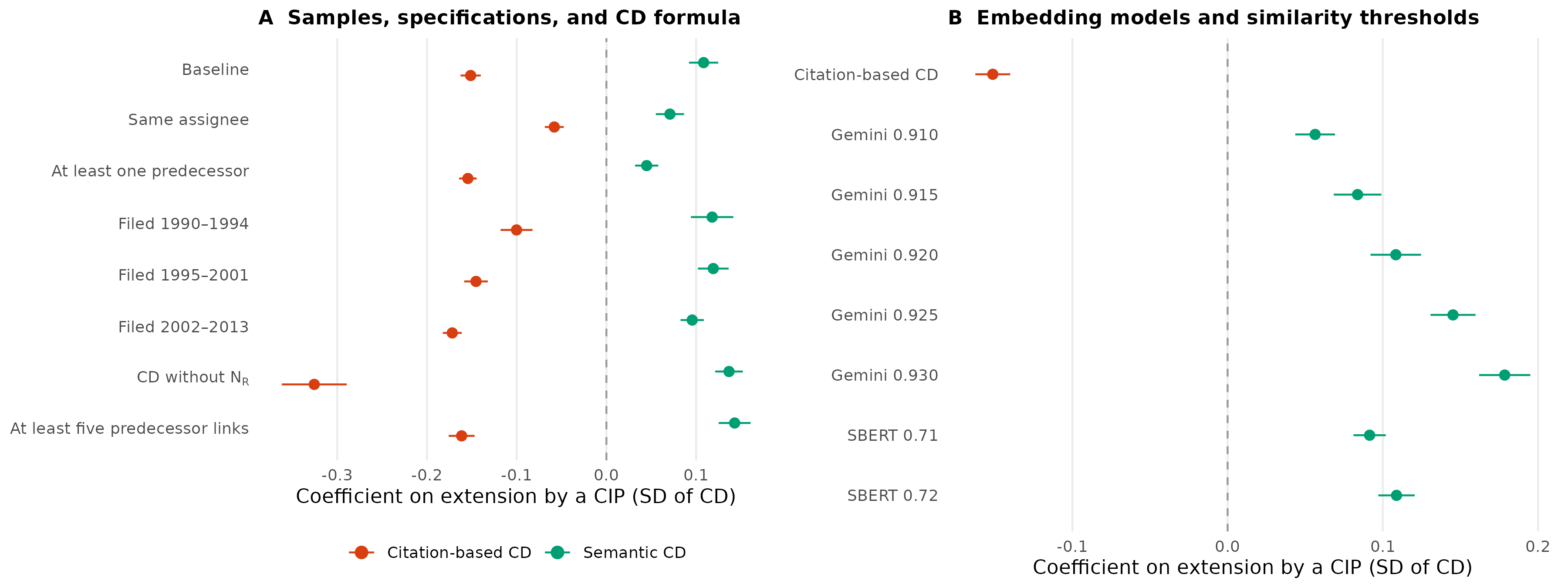}\par\vspace{0.5cm}
\begin{minipage}[b]{\textwidth}
\footnotesize
\emph{Notes.} The figure shows the coefficient on extension by at least one CIP from Equation~\eqref{eq:cip}, relative to first patents without later family members, with 95\% confidence intervals. Panel A adds first-listed assignee fixed effects, restricts the sample to first patents with at least one predecessor in the respective network, estimates the model separately for first patents filed 1990--1994, 1995--2001, and 2002--2013, and calculates CD without $N_R$ or with at least five predecessor links. With at least five predecessor links, a later patent counts as linked to both the focal patent and its predecessors only if it is linked to at least five predecessors \citep{bornmann2020}. Panel B recomputes semantic CD at alternative Gemini thresholds and with SBERT, with citation-based CD shown for reference. All measures exclude links between a patent and members of its own continuation family. Models include technology-field-by-filing-year fixed effects. Standard errors are two-way clustered by first-listed assignee and filing year, and by assignee in the period-specific models. Filled points are statistically significant at the 5\% level, hollow points are not.
\end{minipage}
\end{figure}

\FloatBarrier
\subsection{Relationship with the breakthrough index of Kelly et al.}\label{sec:kelly}

Section~\ref{sec:validation} compares semantic CD with the breakthrough index of \citet{kelly2021} for the baseline Gemini model. This subsection explains the conceptual difference in more detail, reports the underlying estimates, and extends the comparison across embedding models and thresholds. Because both measures are built from patent text, the comparison concerns their relationship rather than an independent plausibility check.

Conceptually, the two measures use text differently. For each focal patent, the Kelly index sums its textual similarity to all patents filed in the five years after it and compares this sum with the corresponding sum for the five years before it. Similarity enters continuously, and every patent in these windows counts, so the index does not define a set of predecessors or successors. Semantic CD instead links patents whose pairwise similarity exceeds a threshold and applies the CD logic to these links. It asks whether a successor linked to the focal patent is also linked to the focal patent's predecessors. A successor that is similar to the focal patent therefore always raises the forward component of the Kelly index. In semantic CD, the same successor raises the score only if it is linked to none of the predecessors, and lowers it if it is linked to both. Two patents with similar Kelly scores can therefore receive very different semantic CD values. The Kelly index thus combines a patent's novelty relative to earlier patents with its similarity to later patents. Semantic CD instead captures whether later patents relate to the focal patent rather than to its predecessors, following the logic of \citet{funk2017}. The two measures thus share an intuition but differ in construction. Only semantic CD separates inventions that displace their predecessors from inventions that are influential but reinforce existing approaches. A low correlation between the two measures therefore need not imply that either lacks meaningful information.

\begin{figure}[ht!]
\caption{Association with the Kelly breakthrough index across embedding models and similarity thresholds}
\label{fig:threshold_sweep_kelly}
\centering
\captionsetup{justification=centering}
\includegraphics[width=1\linewidth,keepaspectratio]{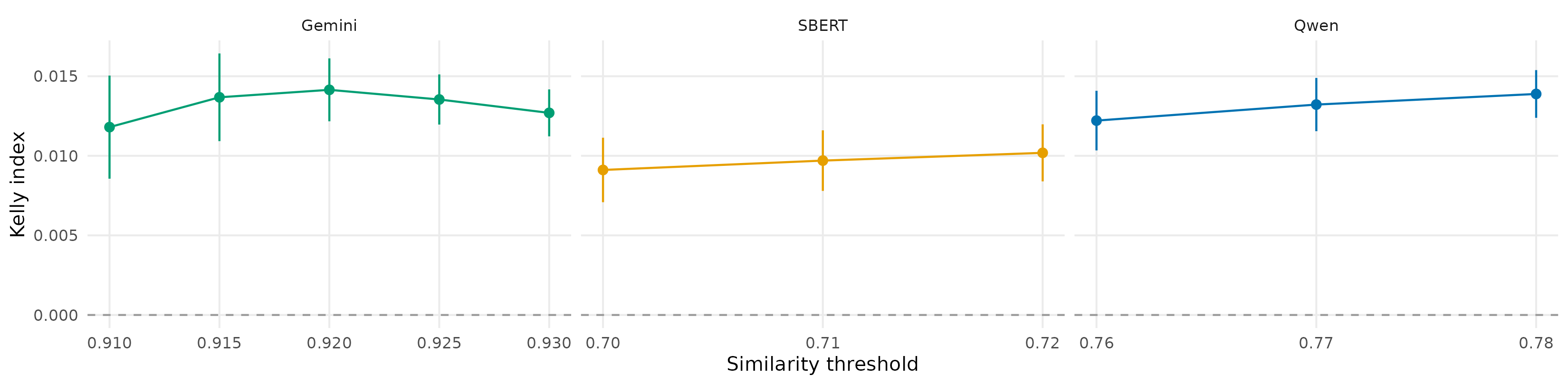}
\par\vspace{0.5cm}
\begin{minipage}[b]{\textwidth}
\footnotesize
\emph{Notes.} The figure shows coefficients with 95\% confidence intervals from separate regressions of the Kelly index, in its original units, on semantic CD. Semantic CD is standardized to mean zero and unit standard deviation across all focal patents with a defined score. Columns report the Gemini, SBERT, and Qwen embedding models using the thresholds of Table~\ref{tab:anchor_coverage}. Because both measures use patent text, the figure compares related constructs rather than providing independent evidence. Regressions include technology-field-by-filing-year fixed effects. Standard errors are two-way clustered by first-listed assignee and filing year. Filled points are statistically significant at the 5\% level, hollow points are not.
\end{minipage}
\end{figure}

We use the extended patent-level indicators released by \citet{kelly2021} and their five-year measure, matched by patent number. The Spearman rank correlation with the Kelly index is 0.09 for semantic CD and 0.10 for citation-based CD (Table~\ref{tab:valid_corr}). In common-sample market-value regressions, the semantic CD coefficient is 0.155 on its own and 0.147 when the Kelly index and citation-based CD are added (Table~\ref{tab:horserace}). Both estimates are significant at the 0.1\% level. The Kelly coefficient is 0.120 ($p=0.049$) on its own and falls to 0.092 ($p=0.113$) in the joint specification, in which citation-based CD enters negatively at $-0.186$ with $p<0.001$. Semantic CD thus carries information about market value beyond the Kelly index, whereas the Kelly index adds little once semantic CD is included. Figure~\ref{fig:threshold_sweep_kelly} shows that semantic CD is weakly but consistently positively associated with the Kelly index across all thresholds and embedding models. Table~\ref{tab:kelly_construct_appendix} reports the corresponding associations for citation-based CD and EDM.

\begin{table}[htbp]\caption{Market-value associations including the Kelly breakthrough index}\label{tab:horserace}
\centering\captionsetup{justification=centering}
\footnotesize
\begin{tabular}{lccccc}
\toprule
 & \multicolumn{5}{c}{\emph{Log patent market value}} \\
\cmidrule(lr){2-6}
 & (1) & (2) & (3) & (4) & (5) \\
\midrule
Citation-based CD & $-0.186^{***}$ & & & & $-0.186^{***}$ \\
 & (0.019) & & & & (0.019) \\
Semantic CD & & $0.155^{***}$ & & $0.147^{***}$ & $0.147^{***}$ \\
 & & (0.025) & & (0.025) & (0.025) \\
Kelly index & & & $0.120^{*}$ & $0.090$ & $0.092$ \\
 & & & (0.058) & (0.057) & (0.056) \\
\midrule
Patents & 1,314,742 & 1,314,742 & 1,314,742 & 1,314,742 & 1,314,742 \\
$R^2$ & 0.130 & 0.128 & 0.125 & 0.129 & 0.135 \\
\bottomrule
\end{tabular}\par\vspace{0.5cm}
\begin{minipage}[b]{\textwidth}
\footnotesize
\emph{Notes.} OLS regressions of log patent market value \citep{kogan2017} on standardized disruption and breakthrough measures. Each column reports a separate regression. Each disruption and breakthrough measure is standardized to mean zero and unit standard deviation within the common estimation sample. Models include technology-field-by-filing-year fixed effects. Standard errors in parentheses are two-way clustered by first-listed assignee and filing year. The common sample contains patents for which every displayed measure and market value are observed during 1990--2013. The Kelly index is the five-year log ratio of forward to backward textual similarity from the authors' extended release. Its forward horizon therefore matches the CD window. Citation-based CD uses the same successor window as semantic CD. Significance levels are $^{+}p<0.1$, $^{*}p<0.05$, $^{**}p<0.01$, and $^{***}p<0.001$.
\end{minipage}
\end{table}

\begin{table}[htbp]
\centering
\footnotesize
\caption{Association with the Kelly breakthrough index under alternative citation-based specifications}
\label{tab:kelly_construct_appendix}
\begin{tabular}{l c r}
\toprule
 & \multicolumn{2}{c}{Kelly index} \\
\cmidrule(lr){2-3}
Specification & CD (per SD) & Patents \\
\midrule
\multicolumn{3}{l}{\textit{Baseline measures}} \\
\quad Citation-based CD & $0.001^{*}$ (0.000) & 4,201,211 \\
\quad Semantic CD (Gemini 0.920) & $0.014^{***}$ (0.001) & 3,629,173 \\
\quad EDM & $0.005^{***}$ (0.001) & 2,058,433 \\
\addlinespace
\multicolumn{3}{l}{\textit{Alternative citation-based specifications}} \\
\quad Citation-based CD, 10-year window & $0.002^{*}$ (0.001) & 3,164,082 \\
\quad Citation-based CD, 10-year window without $N_R$ & $0.004^{***}$ (0.001) & 2,924,187 \\
\quad Citation-based CD without $N_R$ & $0.003^{***}$ (0.001) & 3,483,369 \\
\quad Citation-based CD, dated by grant year & $0.001^{**}$ (0.000) & 4,195,640 \\
\quad Citation-based CD (applicant-added) & $0.001^{**}$ (0.000) & 1,742,110 \\
\addlinespace
\bottomrule
\end{tabular}
\par\vspace{0.4em}
\begin{minipage}{\linewidth}
\footnotesize \emph{Notes.} Each cell reports a separate OLS regression of the Kelly index, in its original units, on the CD index with technology-field-by-filing-year fixed effects. The CD index is standardized to mean zero and unit standard deviation across all focal patents with a defined score. Standard errors in parentheses are two-way clustered by first-listed assignee and filing year. Patents is the cell-specific sample and varies with each specification's coverage. EDM is calculated from citation links and is therefore a citation-based measure. Citation-based CD (applicant-added) uses applicant-added citations only. One specification calculates citation-based CD with patents dated by grant year instead of filing year. Significance levels are $^{+}p<0.1$, $^{*}p<0.05$, $^{**}p<0.01$, and $^{***}p<0.001$. The Kelly index is a log ratio of forward to backward textual similarity and is therefore based on patent text, like semantic CD. See Section~\ref{sec:kelly}. Associations for all semantic CD specifications are shown in Figure~\ref{fig:threshold_sweep_kelly}.
\end{minipage}
\end{table}

\FloatBarrier
\begin{table}[htbp]
\begingroup

\centering
\caption{Differences between citation-based and semantic CD coefficients, economic plausibility}\label{tab:coefficient_gaps_econ}
\footnotesize
\setstretch{1.0}
\setlength{\tabcolsep}{3pt}
\begin{tabularx}{\linewidth}{@{}Xrrcr@{}}
\toprule
Comparison & $\hat\beta_C$ & $\hat\beta_S$ & Difference & Patents \\
\midrule
Market value & $-0.1868$ & $0.1561$ & $0.343^{***}$ (0.040) & 1,357,066 \\
Firm age 0--2 years (vs.\ over 20 years) & $-0.0586$ & $0.1460$ & $0.205^{***}$ (0.016) & 1,236,203 \\
Extension by a CIP (vs.\ no later family member) & $-0.1635$ & $0.1079$ & $0.271^{***}$ (0.009) & 2,933,484 \\
\bottomrule
\end{tabularx}
\par\medskip
\begin{minipage}{\linewidth}
\emph{Notes.} $\hat\beta_C$ and $\hat\beta_S$ are the citation-based and semantic CD coefficients, and the difference is semantic minus citation-based. Each comparison uses only observations with values for both measures, and each measure is standardized to mean zero and unit standard deviation within that sample. The last column reports the number of distinct patents in each comparison. Market-value coefficients are in log points per standard deviation of CD, and firm-age and CIP coefficients are in standard deviations of the respective score. The firm-age row compares firms founded at most two years before filing with firms older than 20 years. For firms aged 3--5, 6--10, and 11--20 years, the differences are 0.106, 0.060, and 0.057 ($p<0.05$). The CIP row compares first patents later extended by at least one CIP with first patents that have no later continuation, divisional, or CIP. Both measures exclude links within a patent's continuation family. For first patents extended only by continuations or divisionals, the difference is 0.142 ($p<0.001$). Standard errors of the differences are in parentheses. Significance levels are $^{+}p<0.1$, $^{*}p<0.05$, $^{**}p<0.01$, and $^{***}p<0.001$. The comparisons cover 1990--2013. Fixed effects and clustering follow the corresponding main specification.
\end{minipage}
\endgroup
\end{table}

\FloatBarrier
\section{R\&D organization}\label{app:revisit}

\begin{figure}[ht!]\caption{Results on R\&D organization for patents with predecessors}\label{fig:with_predecessors}
\centering\captionsetup{justification=centering}
\includegraphics[width=1\linewidth,keepaspectratio]{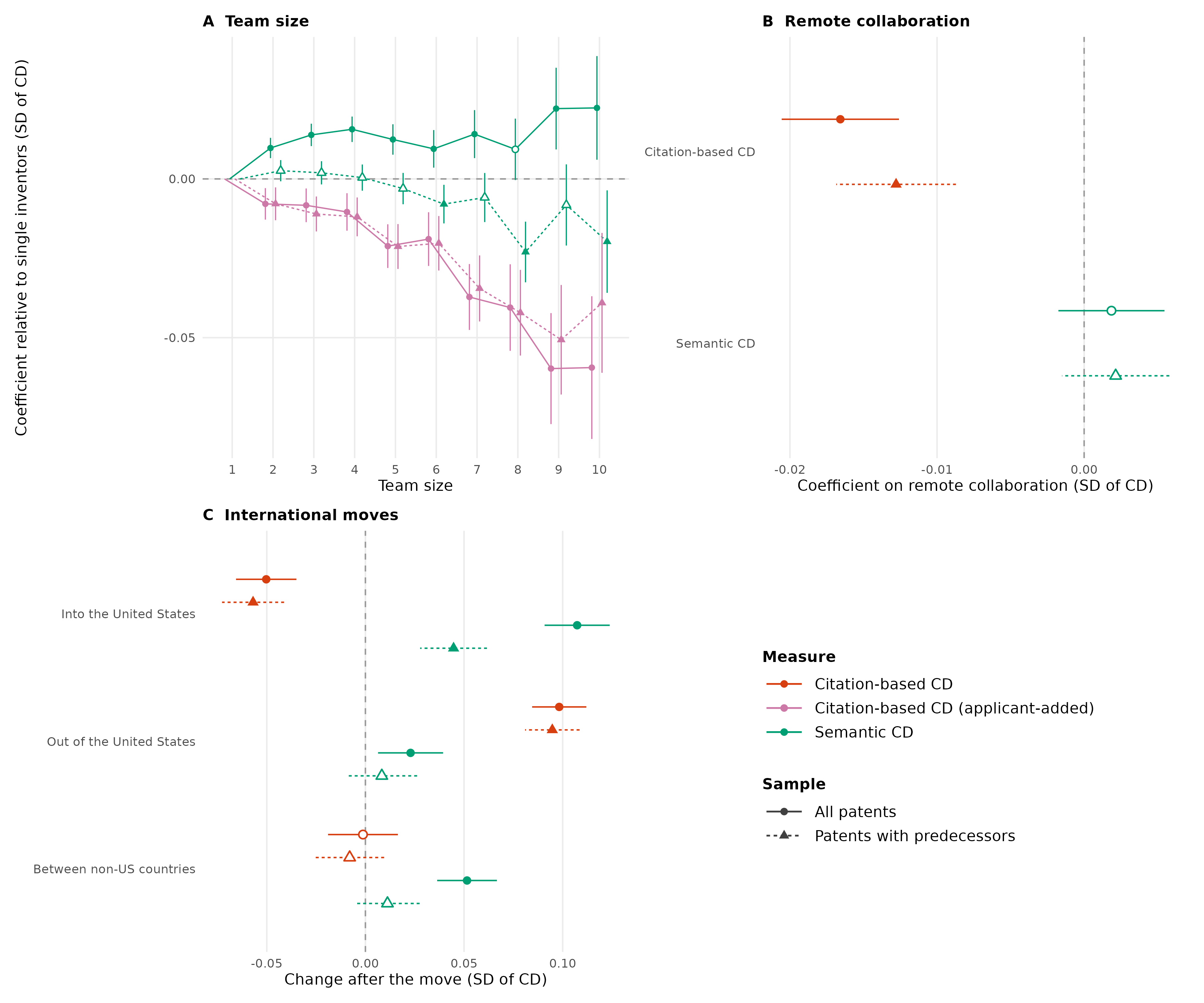}\par\vspace{0.5cm}
\begin{minipage}[b]{\textwidth}
\footnotesize
\emph{Notes.} The figure compares the results of Section~\ref{sec:revisit} for all patents (solid lines, circles) with those for patents that have at least one predecessor in the respective network (dashed lines, triangles). Panel A shows the team-size coefficients for applicant-only citation-based CD and semantic CD (Figure~\ref{team_size_main}), Panel B the remote-collaboration coefficients (Figure~\ref{dist_coarse_main}), and Panel C the changes after international moves (Figure~\ref{fig:mover_results_plot_main}). Specifications, fixed effects, and standard errors follow the respective figures in the main text. Each measure is standardized within its estimation sample. Semantic CD is based on Gemini with a similarity threshold of 0.920. EDM is not shown because the restriction removes only 75 of its patents and leaves its estimates essentially unchanged. Error bars indicate 95\% confidence intervals. Filled points are statistically significant at the 5\% level, hollow points are not. The sample covers USPTO patents filed 1990--2013.
\end{minipage}
\end{figure}

\begin{figure}[ht!]\caption{Team size and disruption under alternative specifications}\label{team_size_robust}
\centering\captionsetup{justification=centering}
\includegraphics[width=1\linewidth,keepaspectratio]{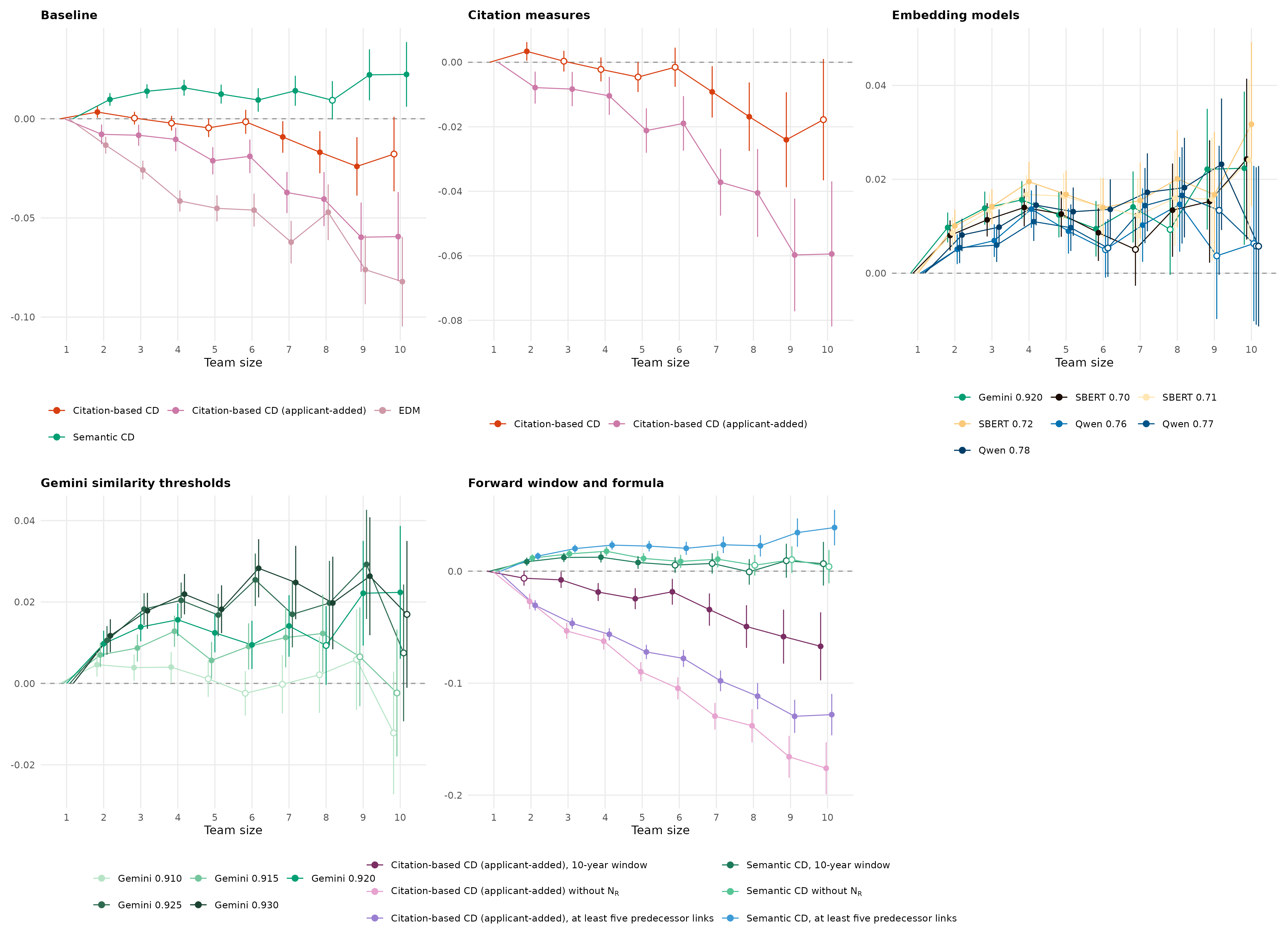}\par\vspace{0.5cm}
\begin{minipage}[b]{\textwidth}
\footnotesize
\emph{Notes.} The figure shows within-inventor coefficients on team-size categories relative to single-inventor patents, as in Figure~\ref{team_size_main}. For comparison, the first panel shows the baseline estimates for citation-based CD, applicant-only citation-based CD, EDM, and semantic CD. The other panels vary the citation measure, the embedding model, the Gemini threshold, and the forward window and CD formula (ten-year window, CD without $N_R$, at least five predecessor links, all with applicant-added citations), holding the other choices at their baseline values. With at least five predecessor links, a later patent counts as linked to both the focal patent and its predecessors only if it is linked to at least five predecessors \citep{bornmann2020}. Each disruption measure is standardized to mean zero and unit standard deviation within its estimation sample. Models include inventor and technology-field-by-filing-year fixed effects. Error bars show 95\% confidence intervals based on standard errors two-way clustered by inventor and patent. Filled points are statistically significant at the 5\% level, hollow points are not. Vertical scales differ across panels. The 0.910 network shows the weakest gradient, which coincides with lower IPC subclass agreement at that threshold (Table~\ref{tab:ipc_coclass}). The sample covers USPTO patents filed 1990--2013, and the applicant-only series covers filing years 2002--2013. The ten-year window ends with filing year 2008.
\end{minipage}
\end{figure}

\begin{figure}[ht!]\caption{Remote collaboration and disruption under alternative specifications}\label{fig:distance_robust}
\centering\captionsetup{justification=centering}
\includegraphics[width=1\linewidth,keepaspectratio]{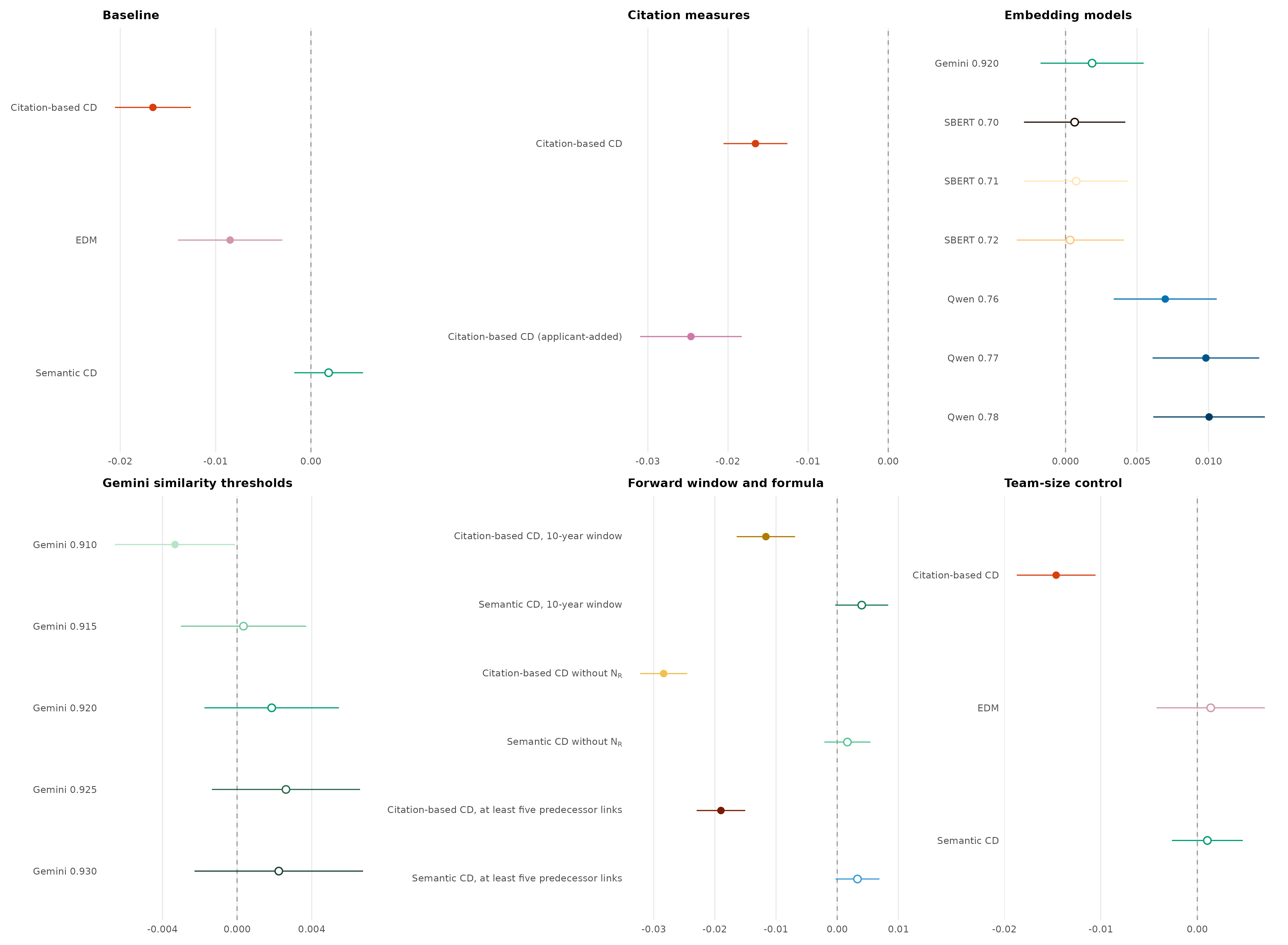}\par\vspace{0.5cm}
\begin{minipage}[b]{\textwidth}
\footnotesize
\emph{Notes.} The figure shows within-inventor coefficients on the remote-collaboration indicator, as in Figure~\ref{dist_coarse_main}. For comparison, the first panel shows the baseline estimates for citation-based CD, semantic CD, and EDM. The other panels vary the citation measure, the embedding model, the Gemini threshold, and the forward window and CD formula (ten-year window, CD without $N_R$, at least five predecessor links). With at least five predecessor links, a later patent counts as linked to both the focal patent and its predecessors only if it is linked to at least five predecessors \citep{bornmann2020}. The last panel adds log inventor count to the baseline specification, following \citet{frey2023}, with the same sample, fixed effects, and clustering. Each disruption measure is standardized to mean zero and unit standard deviation within its estimation sample. Models include inventor and technology-field-by-filing-year fixed effects. Standard errors are two-way clustered by inventor and patent. Error bars indicate 95\% confidence intervals. Filled points are statistically significant at the 5\% level, hollow points are not. The sample covers USPTO patents with at least two inventors filed 1990--2013. The ten-year window covers filing years 1990--2008.
\end{minipage}
\end{figure}

\begin{figure}[ht!]\caption{Collaboration distance and disruption by distance class}\label{fig:distance_bins}
\centering\captionsetup{justification=centering}
\includegraphics[width=1\linewidth,keepaspectratio]{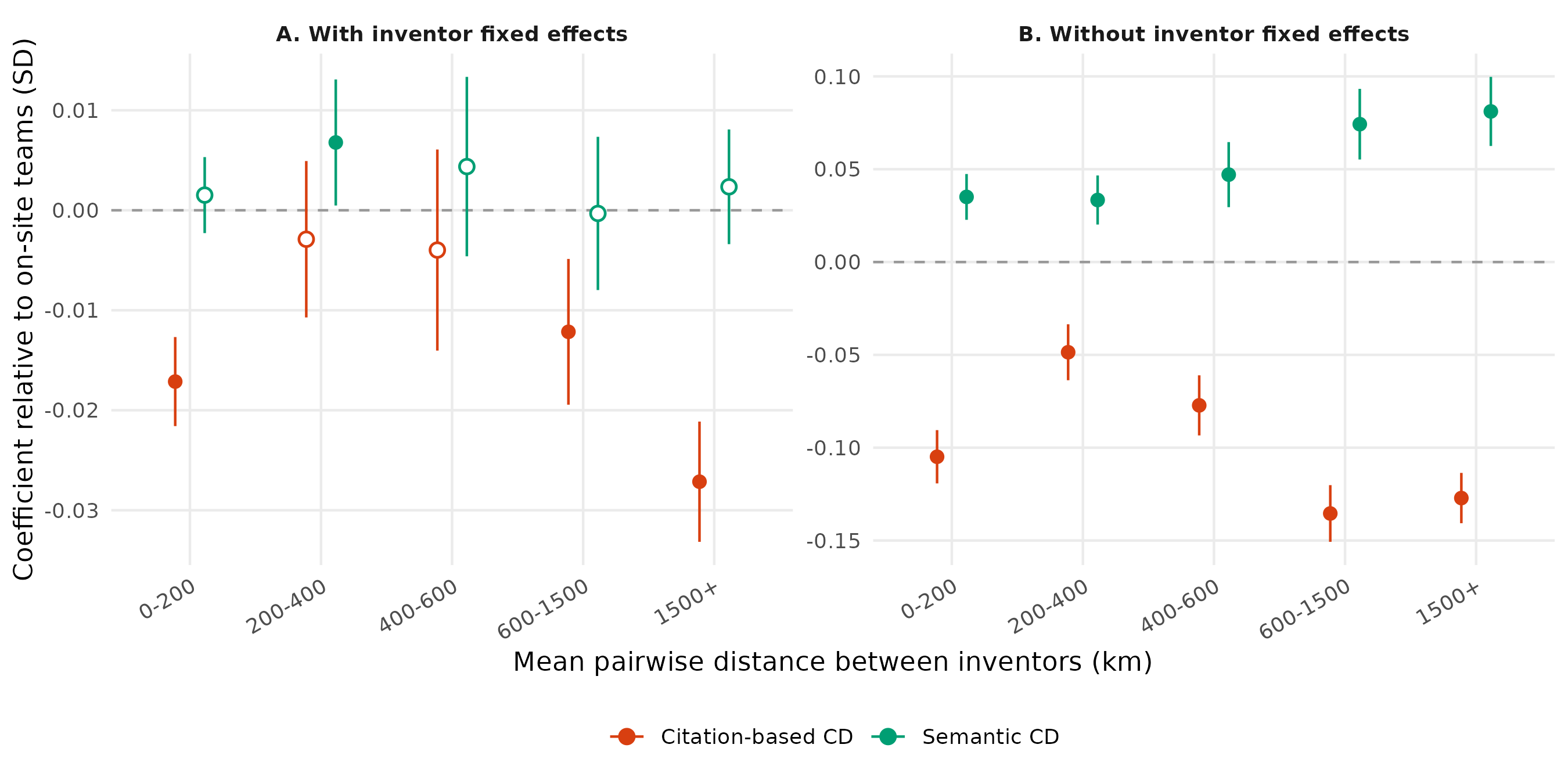}\par\vspace{0.5cm}
\begin{minipage}[b]{\textwidth}
\footnotesize
\emph{Notes.} The figure shows coefficients on distance classes relative to on-site teams, with 95\% confidence intervals. Filled points are statistically significant at the 5\% level, hollow points are not. Distance is the mean pairwise great-circle distance between inventor locations. The classes follow \citet{frey2023}, with the class above 600~km split at 1,500~km. Both measures are estimated on the same patents, and each measure is standardized to mean zero and unit standard deviation within its estimation sample. Panel A includes inventor and technology-field-by-filing-year fixed effects, with standard errors two-way clustered by inventor and patent. Panel B is estimated at the patent level with technology-field-by-filing-year fixed effects, with standard errors two-way clustered by the first-listed assignee and filing year. The sample covers USPTO patents with at least two inventors filed 1990--2013.
\end{minipage}
\end{figure}

\begin{figure}[ht!]\caption{Within-inventor disruption changes after cross-border moves under alternative specifications}\label{fig:mover_robust}
\centering\captionsetup{justification=centering}
\includegraphics[width=1\linewidth,keepaspectratio]{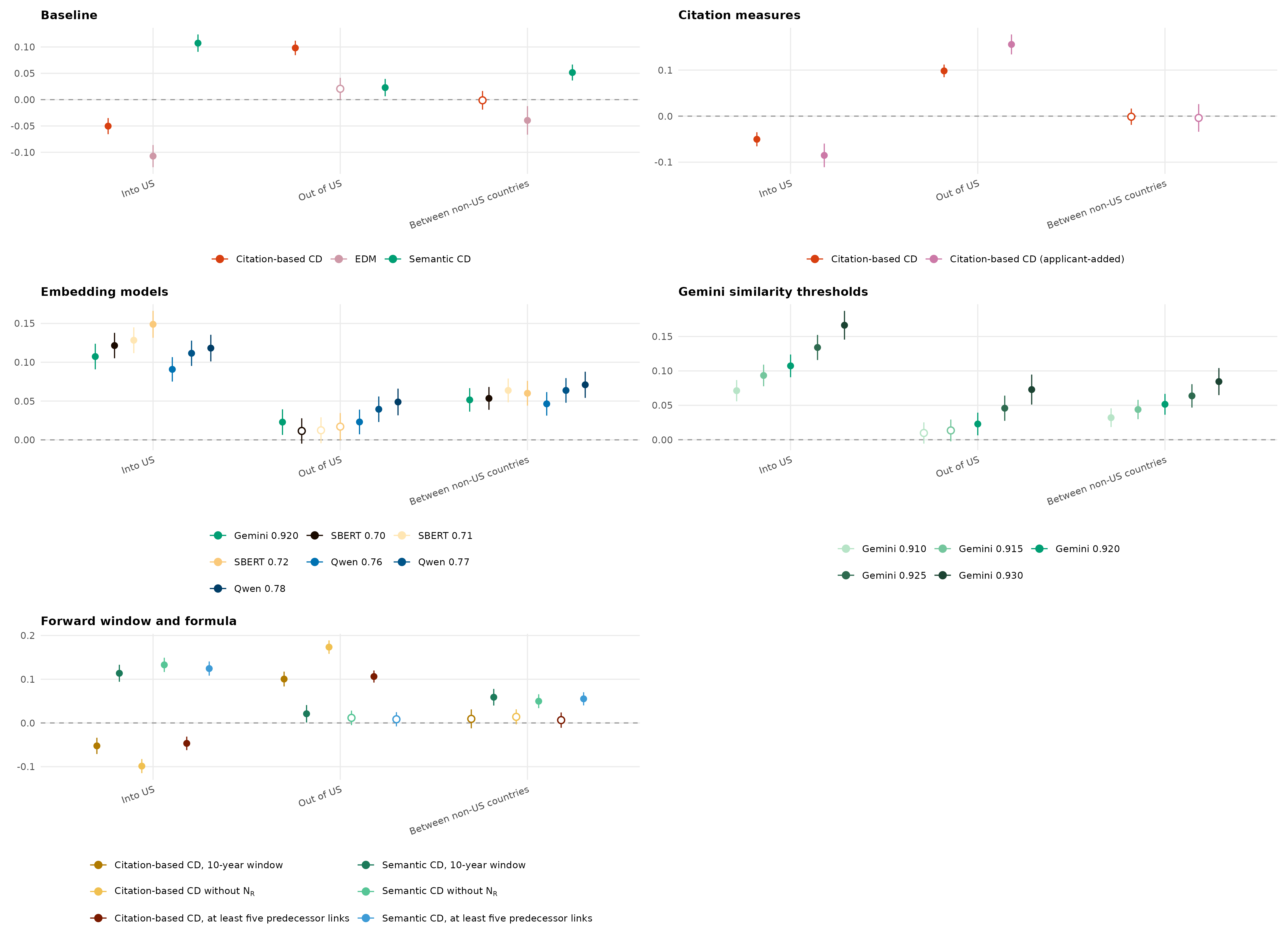}\par\vspace{0.5cm}
\begin{minipage}[b]{\textwidth}
\footnotesize
\emph{Notes.} The figure shows coefficients from inventor-patent-level regressions of disruption on post-move indicators interacted with move direction. For comparison, the first panel shows the baseline estimates from Figure~\ref{fig:mover_results_plot_main}. The other panels vary the citation measure (all or applicant-added citations), the embedding model, the Gemini threshold, and the forward window and CD formula (ten-year window, CD without $N_R$, at least five predecessor links). With at least five predecessor links, a later patent counts as linked to both the focal patent and its predecessors only if it is linked to at least five predecessors \citep{bornmann2020}. The sample includes patents filed within five years before and after the inventor's first observed cross-border move. Each disruption measure is standardized to mean zero and unit standard deviation within its estimation sample. Models include inventor and technology-field-by-filing-year fixed effects. Standard errors are two-way clustered by inventor and patent. Error bars indicate 95\% confidence intervals. Filled points are statistically significant at the 5\% level, hollow points are not. The sample covers USPTO patents filed 1990--2013. The ten-year window covers filing years 1990--2008.
\end{minipage}
\end{figure}

\begin{figure}[ht!]\caption{Within-inventor disruption changes after cross-border moves under alternative event windows}\label{fig:mover_window}
\centering\captionsetup{justification=centering}
\includegraphics[width=1\linewidth,keepaspectratio]{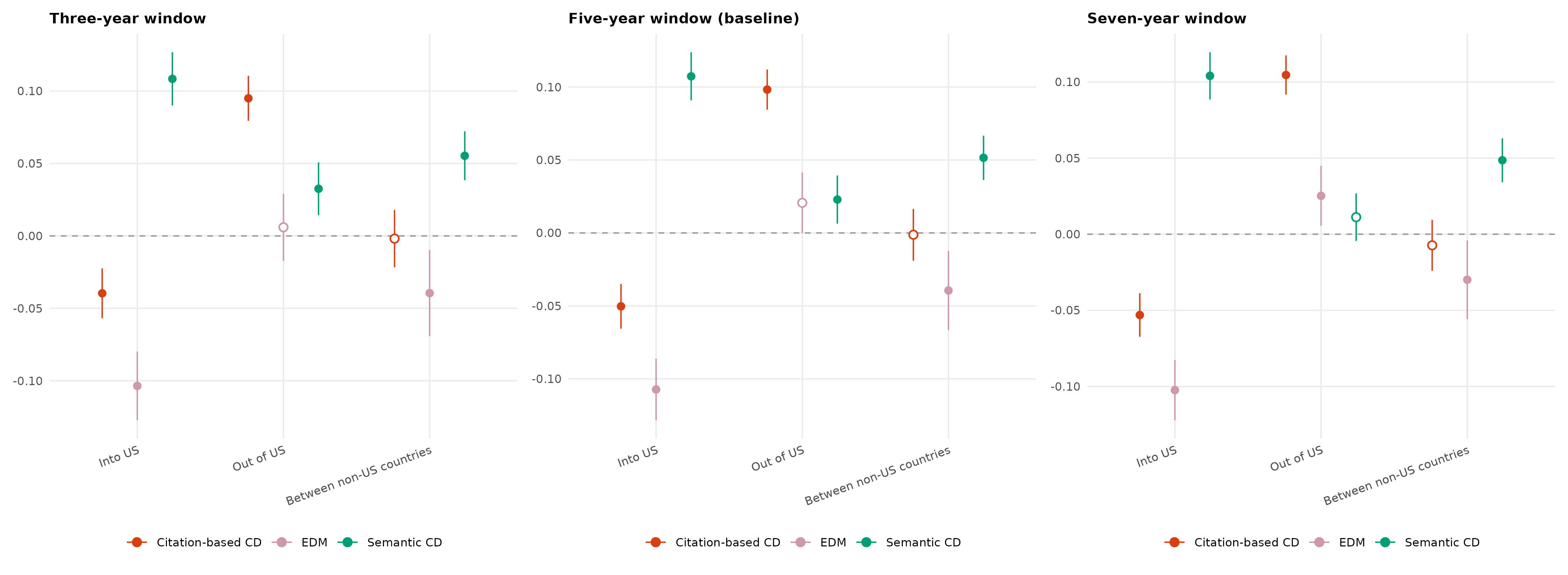}\par\vspace{0.5cm}
\begin{minipage}[b]{\textwidth}
\footnotesize
\emph{Notes.} The figure shows coefficients from inventor-patent-level regressions of disruption on post-move indicators interacted with move direction, as in Figure~\ref{fig:mover_results_plot_main}, for event windows of three, five, and seven years before and after the move. The five-year window is the baseline. Each disruption measure is standardized to mean zero and unit standard deviation within its estimation sample. Models include inventor and technology-field-by-filing-year fixed effects. Standard errors are two-way clustered by inventor and patent. Error bars indicate 95\% confidence intervals. Filled points are statistically significant at the 5\% level, hollow points are not. The sample covers USPTO patents filed 1990--2013.
\end{minipage}
\end{figure}

This appendix reports additional exhibits for Section~\ref{sec:revisit}. Figure~\ref{fig:with_predecessors} and Table~\ref{tab:common_sample_revisit} repeat the analyses for patents with predecessors and for observations for which both measures are defined, and Table~\ref{tab:coefficient_gaps_revisit} tests the differences between the coefficients. Figures~\ref{team_size_robust} and~\ref{fig:distance_robust} report alternative specifications for team size and remote collaboration. Table~\ref{tab:distance_binary} examines the probability of a positive disruption score, and Figure~\ref{fig:distance_bins} distinguishes distance classes. Figures~\ref{fig:mover_robust} and~\ref{fig:mover_window} report alternative specifications and event windows for moves.

\begin{table}[htbp]
\centering
\footnotesize
\caption{Results on R\&D organization on the common sample of jointly defined patents}
\label{tab:common_sample_revisit}
\begin{tabular}{lcccc}
\toprule
 & \multicolumn{2}{c}{Citation-based CD} & \multicolumn{2}{c}{Semantic CD} \\
\cmidrule(lr){2-3}\cmidrule(lr){4-5}
 & Full & Common & Full & Common \\
\midrule
\multicolumn{5}{l}{\textit{Panel A. Collaboration distance}} \\
Remote team & $-0.017^{***}$ & $-0.016^{***}$ & 0.002 & 0.002 \\
 & (0.002) & (0.002) & (0.002) & (0.002) \\
\addlinespace
\multicolumn{5}{l}{\textit{Panel B. Team size (relative to solo)}} \\
Team size $=2$ & $0.003^{*}$ & $0.003^{+}$ & $0.010^{***}$ & $0.010^{***}$ \\
 & (0.001) & (0.002) & (0.002) & (0.002) \\[3pt]
Team size $=5$ & $-0.005^{+}$ & $-0.005^{+}$ & $0.012^{***}$ & $0.013^{***}$ \\
 & (0.002) & (0.003) & (0.002) & (0.002) \\[3pt]
Team size $=10$ & $-0.018^{+}$ & $-0.013$ & $0.022^{**}$ & $0.023^{**}$ \\
 & (0.010) & (0.010) & (0.008) & (0.008) \\
\addlinespace
\multicolumn{5}{l}{\textit{Panel C. Cross-border moves (post $\times$ direction)}} \\
Post $\times$ Into US & $-0.050^{***}$ & $-0.054^{***}$ & $0.107^{***}$ & $0.107^{***}$ \\
 & (0.008) & (0.009) & (0.008) & (0.008) \\[3pt]
Post $\times$ Out of US & $0.098^{***}$ & $0.107^{***}$ & $0.023^{**}$ & $0.021^{*}$ \\
 & (0.007) & (0.008) & (0.008) & (0.008) \\[3pt]
Post $\times$ Foreign-Foreign & $-0.001$ & $-0.003$ & $0.052^{***}$ & $0.053^{***}$ \\
 & (0.009) & (0.010) & (0.008) & (0.008) \\
\bottomrule
\end{tabular}

\begin{minipage}{\linewidth}
\footnotesize
\vspace{4pt}
\emph{Notes.} Each panel reports the coefficient of interest under citation-based and semantic CD, estimated on the full sample of patents for which each measure is defined (Full) and on the common sample of patents for which both measures are jointly defined (Common). Each measure is standardized to mean zero and unit standard deviation within its own estimation sample, so coefficients are expressed in standard deviations. Panel A reports the remote-team coefficient, Panel B three representative team-size categories relative to solo inventors, and Panel C the within-inventor post-move change by direction. Fixed effects, clustering, and estimation samples are otherwise identical to the corresponding main-text specifications. The common-sample restriction binds almost entirely on the citation side, since semantically defined patents are nearly always citation-defined. Across all three findings the citation--semantic contrast is unchanged, so it does not arise from differing measure coverage. Significance levels are $^{+}p<0.1$, $^{*}p<0.05$, $^{**}p<0.01$, and $^{***}p<0.001$. The sample covers USPTO patents filed 1990--2013.
\end{minipage}
\end{table}

\begin{table}[htbp]
\begingroup

\centering
\caption{Differences between citation-based and semantic CD coefficients, R\&D organization}\label{tab:coefficient_gaps_revisit}
\footnotesize
\setstretch{1.0}
\setlength{\tabcolsep}{3pt}
\begin{tabularx}{\linewidth}{@{}Xrrcr@{}}
\toprule
Comparison & $\hat\beta_C$ & $\hat\beta_S$ & Difference & Patents \\
\midrule
Log team size, primary citation CD & $-0.0059$ & $0.0067$ & $0.013^{***}$ (0.002) & 3,461,857 \\
Log team size, applicant-only CD & $-0.0193$ & $0.0063$ & $0.026^{***}$ (0.003) & 1,507,386 \\
Remote collaboration & $-0.0166$ & $0.0022$ & $0.019^{***}$ (0.003) & 2,318,409 \\
Move into the US & $-0.0542$ & $0.1079$ & $0.162^{***}$ (0.012) & 470,620 \\
Move out of the US & $0.1076$ & $0.0212$ & $-0.086^{***}$ (0.012) & 470,620 \\
Move between non-US countries & $-0.0033$ & $0.0535$ & $0.057^{***}$ (0.013) & 470,620 \\
\bottomrule
\end{tabularx}
\par\medskip
\begin{minipage}{\linewidth}
\emph{Notes.} $\hat\beta_C$ and $\hat\beta_S$ are the citation-based and semantic CD coefficients, and the difference is semantic minus citation-based. Each comparison uses only observations with values for both measures, and each measure is standardized to mean zero and unit standard deviation within that sample. Observations that do not contribute to the estimation, such as those of inventors with a single patent, are removed before standardization, so the coefficients can differ slightly from those in Table~\ref{tab:common_sample_revisit}. The last column reports the number of distinct patents in each comparison. Coefficients are in standard deviations of the respective score. Team-size rows summarize the association using log inventor count for teams of one to ten. Separate joint tests of the nine category differences give $F=8.557$ for primary citation CD and $F=12.858$ for applicant-only CD. Standard errors of the differences are in parentheses. Significance levels are $^{+}p<0.1$, $^{*}p<0.05$, $^{**}p<0.01$, and $^{***}p<0.001$. Both joint tests are statistically significant at $p<0.001$. The applicant-only comparison covers 2002--2013 because the USPTO distinguishes applicant-added from examiner-added citations only for patents granted from 2002. The other comparisons cover 1990--2013. All three mover coefficients come from the same regression. Fixed effects and clustering follow the corresponding main specification.
\end{minipage}
\endgroup
\end{table}

\begin{table}[htbp]
\centering
\caption{Remote collaboration and the probability of a positive disruption score}
\label{tab:distance_binary}
\begingroup
\footnotesize
\setstretch{1.0}
\setlength{\tabcolsep}{4pt}
\begin{tabular}{lrrrr}
\toprule
 & \multicolumn{2}{c}{Measure-specific samples} & \multicolumn{2}{c}{Common sample} \\
\cmidrule(lr){2-3} \cmidrule(lr){4-5}
 & Citation-based CD & Semantic CD & Citation-based CD & Semantic CD \\
\midrule
\multicolumn{5}{l}{\textit{Without team-size control}} \\
Remote team & $-0.124$ & $0.109$ & $-0.213^{*}$ & $0.122$ \\
 & $(0.094)$ & $(0.078)$ & $(0.102)$ & $(0.079)$ \\
\addlinespace
\multicolumn{5}{l}{\textit{With log team size}} \\
Remote team & $-0.255^{**}$ & $0.045$ & $-0.323^{**}$ & $0.054$ \\
 & $(0.096)$ & $(0.080)$ & $(0.104)$ & $(0.081)$ \\
\midrule
Inventor-patent observations & 8,252,154 & 7,181,339 & 7,075,480 & 7,075,480 \\
Distinct patents & 2,712,045 & 2,350,272 & 2,318,409 & 2,318,409 \\
Distinct inventors & 1,154,791 & 1,020,508 & 1,007,450 & 1,007,450 \\
\bottomrule
\end{tabular}
\par\medskip
\begin{minipage}{\textwidth}
\emph{Notes.} Linear probability models replace the continuous disruption score with $\mathbbm{1}\{CD>0\}$, following the positive-CD criterion in \citet{frey2023}. Defined scores equal to zero are classified as zero, not excluded. Entries are coefficients on the remote-team indicator in percentage points. All models include inventor and technology-field-by-filing-year fixed effects. Standard errors in parentheses are two-way clustered by inventor and patent. Significance levels are $^{+}p<0.1$, $^{*}p<0.05$, $^{**}p<0.01$, and $^{***}p<0.001$. The sample covers USPTO patents filed in 1990--2013 with at least two inventors. Citation-based CD uses the baseline citation network, and semantic CD uses Gemini at 0.920. Measure-specific samples use all eligible observations for each measure. The common sample uses identical inventor-patent observations with both measures defined. Sample counts are unchanged by adding log team size. Patents without predecessors remain eligible. Semantic estimates are statistically indistinguishable from zero in all four specifications. Citation-based estimates are negative throughout but are not significant in the measure-specific sample without team-size control. EDM is not included because its nonnegative distance does not have the same disruption boundary at zero.
\end{minipage}
\endgroup
\end{table}

\FloatBarrier
\section{Citation practices}\label{app:mechanism}

\begin{figure}[ht!]\caption{Main results with capped reference lists}\label{fig:capped_lists}
\centering\captionsetup{justification=centering}
\includegraphics[width=1\linewidth,keepaspectratio]{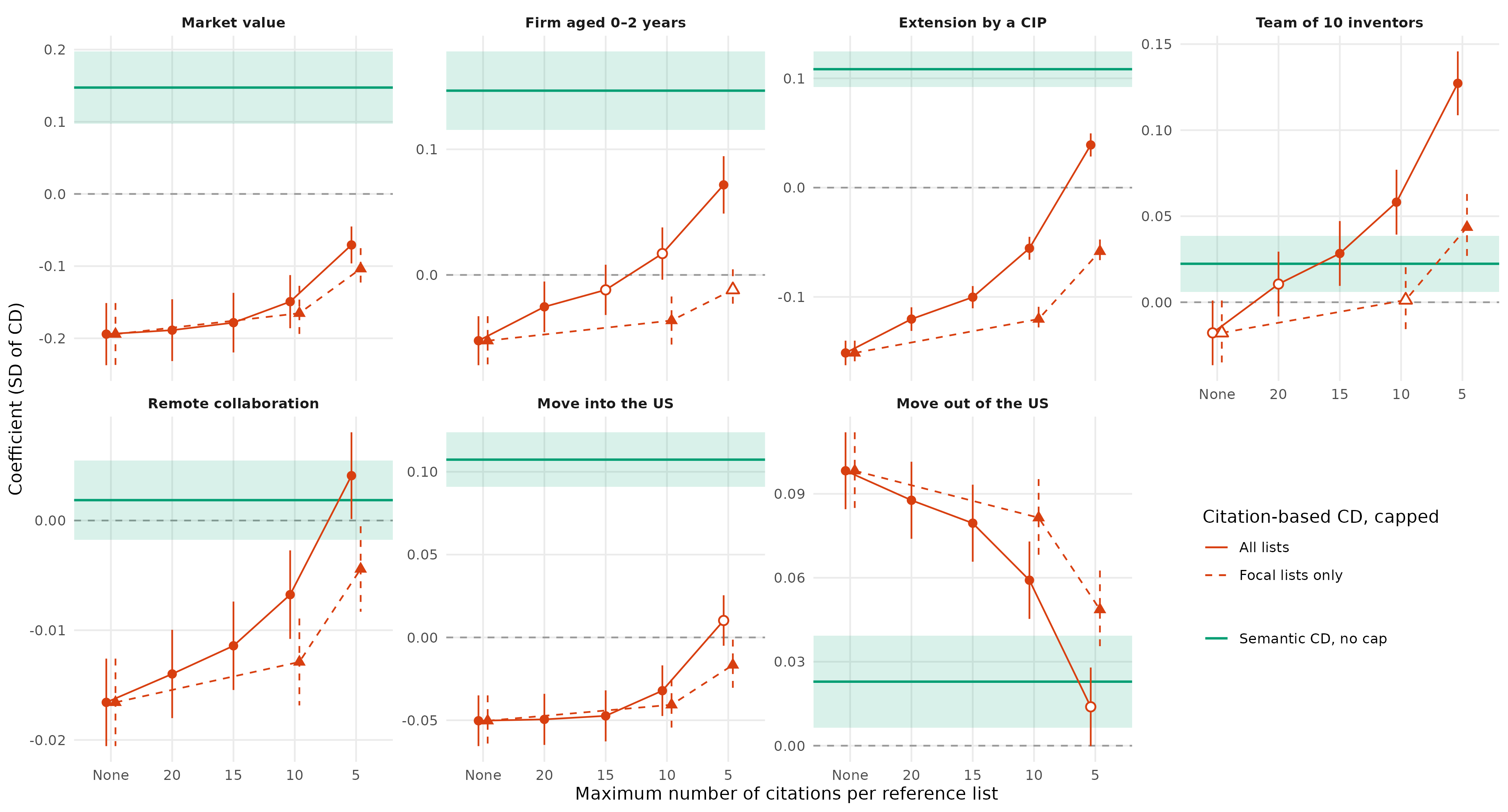}\par\vspace{0.5cm}
\begin{minipage}[b]{\textwidth}
\footnotesize
\emph{Notes.} The figure shows the main results of Sections~\ref{sec:validation} and~\ref{sec:revisit} under citation-based CD when reference lists are capped at the indicated maximum number of citations, with 95\% confidence intervals. Citations above the cap are removed at random. For the cap of 5 citations, we repeat the random removal 20 times and reestimate each regression. Every coefficient keeps its sign in all 20 repetitions, with a standard deviation below 0.006. Solid lines cap the reference lists of all patents, dashed lines only those of focal patents. In the panel on continuations-in-part, citation-based CD excludes successors from the focal patent's own continuation family, as in Section~\ref{sec:validation}. The horizontal line shows the corresponding coefficient under semantic CD (Gemini, threshold 0.920), and the shaded band its 95\% confidence interval. Specifications, fixed effects, standard errors, and the standardization of each measure follow the respective main-text figures. Filled points are statistically significant at the 5\% level, hollow points are not. The sample covers USPTO patents filed 1990--2013.
\end{minipage}
\end{figure}

This appendix reports additional exhibits for Section~\ref{sec:mechanism}. Figure~\ref{fig:capped_lists} recomputes citation-based CD on reference lists capped at the same length, and Table~\ref{tab:lawfirm_fe} adds fixed effects for the first-listed law firm.

\begin{table}[ht!]
\centering
\caption{Organization of R\&D and disruption with law-firm fixed effects}
\label{tab:lawfirm_fe}
\begingroup
\footnotesize
\setstretch{1.0}
\setlength{\tabcolsep}{4pt}
\begin{tabular}{lrrrr}
\toprule
 & \multicolumn{2}{c}{Citation-based CD} & \multicolumn{2}{c}{Semantic CD} \\
\cmidrule(lr){2-3} \cmidrule(lr){4-5}
 & (1) & (2) & (3) & (4) \\
\midrule
Team of ten inventors (vs.\ single inventor) & $-0.004$ & $-0.008$ & $0.028^{**}$ & $0.026^{**}$ \\
 & $(0.009)$ & $(0.009)$ & $(0.010)$ & $(0.010)$ \\
\addlinespace
Remote collaboration (vs.\ co-located) & $-0.007^{***}$ & $-0.008^{***}$ & $0.002$ & $0.001$ \\
 & $(0.002)$ & $(0.002)$ & $(0.002)$ & $(0.002)$ \\
\addlinespace
Move into the United States & $-0.026^{***}$ & $-0.021^{**}$ & $0.084^{***}$ & $0.069^{***}$ \\
 & $(0.008)$ & $(0.008)$ & $(0.010)$ & $(0.010)$ \\
\addlinespace
Move out of the United States & $0.079^{***}$ & $0.080^{***}$ & $0.039^{***}$ & $0.039^{***}$ \\
 & $(0.007)$ & $(0.007)$ & $(0.010)$ & $(0.010)$ \\
\addlinespace
Move between non-US countries & $0.001$ & $0.005$ & $0.046^{***}$ & $0.041^{***}$ \\
 & $(0.009)$ & $(0.009)$ & $(0.009)$ & $(0.009)$ \\
\midrule
Law-firm fixed effects & Yes & Yes & Yes & Yes \\
Examiner fixed effects & No & Yes & No & Yes \\
Observations, team size & 7,047,212 & 7,041,348 & 6,102,566 & 6,097,319 \\
Observations, remote collaboration & 6,131,498 & 6,130,216 & 5,314,945 & 5,313,734 \\
Observations, moves & 497,324 & 492,560 & 428,552 & 423,997 \\
\bottomrule
\end{tabular}
\par\medskip
\begin{minipage}{\textwidth}
\emph{Notes.} The table repeats the analyses of Section~\ref{sec:revisit} with fixed effects for the first-listed law firm, so that comparisons are made within law firms. Each block of rows comes from a separate regression with the fixed effects of the respective subsection. The remote-collaboration models also control for log team size. Standard errors, in parentheses, are two-way clustered by inventor and patent. Disruption measures are standardized to mean zero and unit standard deviation within the sample. The sample covers patents filed 1990--2013 and granted from 2002 onward. Law firms are identified by the first-listed attorney organization, or by the attorney's name if no organization is listed. They cover 92\% of patents. Significance levels are $^{+}p<0.1$, $^{*}p<0.05$, $^{**}p<0.01$, and $^{***}p<0.001$.
\end{minipage}
\endgroup
\end{table}

\FloatBarrier
\end{document}